\documentclass[a4paper,11pt]{article}

\usepackage{jheppub} 
\usepackage[utf8]{inputenc}

\usepackage{amsthm}
\newtheorem{proposition}{Proposition}[section]

\usepackage{paralist}
\usepackage{physics}
\usepackage{tensor}
\usepackage{placeins}

\usepackage{tikz}
\usetikzlibrary{positioning,math,decorations.markings,nfold}
\usepackage{tikz-cd}

\tikzset{gauge/.style={circle,draw,inner sep=3pt}}

\newcommand{\Hom}{\operatorname{Hom}}
\newcommand{\Ker}{\operatorname{Ker}}
\newcommand{\coker}{\operatorname{coker}}
\newcommand{\Tors}{\operatorname{Tors}}
\newcommand{\rk}{\operatorname{rk}}
\newcommand{\SU}{\operatorname{SU}}
\newcommand{\rU}{\operatorname{U}}
\newcommand{\proj}{\operatorname{proj}}
\newcommand{\Cone}{\operatorname{Cone}}

\newcommand{\bZ}{\mathbb{Z}}
\newcommand{\bR}{\mathbb{R}}
\newcommand{\bC}{\mathbb{C}}
\newcommand{\bH}{\mathbb{H}}
\newcommand{\cL}{\mathcal{L}}
\newcommand{\cM}{\mathcal{M}}
\newcommand{\cF}{\mathcal{F}}
\newcommand{\cE}{\mathcal{E}}
\newcommand{\cI}{\mathcal{I}}
\newcommand{\cS}{\mathcal{S}}
\newcommand{\fg}{\mathfrak{g}}
\newcommand{\sT}{\mathsf{T}}

\newcommand{\ssslash}{\mathop{/\mkern-6mu/\mkern-6mu/}}

\renewcommand{\arraystretch}{1.4}

\title{Global structure of abelian Coulomb branches from the hyperk\"ahler metric}
\abstract{We study the global structure of Coulomb branches of 3d $\mathcal N=4$ abelian gauge theories using their one-loop exact hyperk\"ahler metric. We compute the foliation into symplectic leaves and show that both leaf closures and transverse slices are abelian Coulomb branches. For abelian quiver gauge theories, this provides a proof of the decay-and-fission and quiver subtraction algorithms. Matching the metric across mirror symmetry fixes the global form of the mirror gauge group. For an isolated singularity, we compute the local fundamental group and, when the quaternionic dimension is at least two, show that it is the Pontryagin dual of the electric one-form symmetry. We show that abelian Coulomb branches with an isolated singularity are cyclic quotients of a flat space or of one of Namikawa's toric hyperkähler varieties.}

\author[1]{Quentin Lamouret}
\affiliation[1]{Université Paris-Saclay, CNRS, CEA, Institut de physique théorique, 91191, Gif-sur-Yvette, France}
\emailAdd{quentin.lamouret@ipht.fr}

\begin{document} 

\maketitle

\section{Introduction}

Theories with eight supercharges in three dimensions have a moduli space of vacua whose two main branches, the Higgs branch $\cM_H$ and the Coulomb branch $\cM_C$, are hyperk\"ahler spaces with singularities \cite{AlvarezGaume:1981hm,seibergWitten1996}. After a choice of complex structure, they are symplectic singularities in the sense of Beauville \cite{Beauville:1999,Bellamy:2023,Weekes:2020}. Coulomb branches play a central role in the interplay between physics and mathematics: 3d mirror symmetry exchanges them with Higgs branches \cite{Intriligator:1996ex,deBoer:1996ck,deBoer:1996mp}, they include moduli spaces of monopoles \cite{Hanany:1996ie,Tong_1999}, they describe Higgs branches of higher-dimensional theories through magnetic quivers \cite{Cabrera:2019izd}, and they now have a rigorous algebraic definition \cite{Nakajima:2015txa,Braverman:2016wma}.

Most tools used to study Coulomb branches, such as the monopole formula \cite{Cremonesi:2013lqa}, abelianization \cite{Bullimore:2015lsa} or the BFN construction \cite{Braverman:2016wma}, describe them as complex Poisson varieties. Physically, however, the Coulomb branch is first of all the target space of the low-energy sigma model, and comes equipped with a hyperk\"ahler metric \cite{Seiberg_1996,seibergWitten1996}. For abelian gauge theories this metric is one-loop exact and known in closed form \cite{seibergWitten1996,Intriligator:1996ex}: it is the metric of a toric hyperk\"ahler variety \cite{Bielawski:2000,Hausel:2002,Proudfoot:2006}. The aim of this paper is to read off the global structure of abelian Coulomb branches directly from this metric, and to interpret it in field theory.

Symplectic singularities can be decomposed in two complementary ways. First, they are stratified into finitely many symplectic leaves \cite{Kaledin:2006}. The partially ordered set of leaves, together with the transverse slices between them, forms the Hasse diagram, which describes the pattern of partial Higgsing, or of phases, of the theory \cite{Bourget:2019aer,Grimminger:2020dmg}. The elementary slices are isolated symplectic singularities. Second, an isolated symplectic singularity has a finite local fundamental group \cite{Namikawa:2013,Braun:2020}, and is the quotient of its universal cover by this group. Isolated symplectic singularities with trivial local fundamental group are therefore the basic building blocks. Finding them is a question raised by Beauville \cite{Beauville:1999}, which has been the object of recent works in the mathematics and theoretical physics communities \cite{Bellamy:2021,Namikawa:2023,Berry:2025,Bourget:2024asp,Bourget_2026}.

\paragraph{Summary of results.}
\begin{itemize}
\item \emph{Mirror symmetry and global forms.} For a torus gauge group, we check mirror symmetry at the level of the hyperk\"ahler metric (Section~\ref{sec:mirror}). The periodicities of the dual photons are reproduced only if the mirror gauge group is taken with its full, possibly disconnected, global form, which reflects the exchange of electric and magnetic one-form symmetries. 
In Appendix~\ref{app:general_mirror_symmetry} we extend this to arbitrary compact abelian gauge groups: starting with the construction from \cite{Grimminger:2025fgj}, we show that it computes an $\operatorname{Ext}$ group and explain how it can be computed in an alternative way using an injective resolution. This describes the mirror theory in terms of two fibered products of abelian Lie groups, containing refined data labeling vortex lines and Wilson lines of the theory and exchanged under mirror symmetry. We show that this construction exchanges the Higgs and Coulomb branches, thus providing evidence that it indeed yields the mirror theory. To the best of the author's knowledge, the fibered-product description and its interpretation in terms of line operators are new.
\item \emph{Leaves and slices.} The symplectic leaves of $\cM_C$ are labeled by the flats $F$ of the matroid of charges whose transverse theory $\sT^\perp_F$ is good in the sense of \cite{Gaiotto:2008ak}, a condition checked by integer linear algebra. Leaf closures, and tangent cones of transverse slices, are Coulomb branches of the abelian theories $\sT^\parallel_F$ and $\sT^\perp_F$, with their induced metrics (Section~\ref{sec:foliation}). The algebro-geometric counterpart of the stratification can be found in \cite{Proudfoot:2007}, and the leaves of general Coulomb branches are described algebraically in \cite{Webster:2026}. To the author's  knowledge, the metric derivation is new, and the criterion identifying the leaves provides a direct proof of the algorithm of \cite{Grimminger:2025fgj}. For abelian quiver gauge theories we obtain a derivation of decay and fission \cite{Bourget:2023dkj,Bourget:2024mgn} and of quiver subtraction \cite{Cabrera:2018ann}.
\item \emph{Local fundamental groups.} We compute the fundamental group of the regular locus of any abelian Coulomb branch, generalizing \cite{Nagaoka:2022}, who treats unimodular charge matrices. For an isolated singularity of quaternionic dimension $r\geq2$, $\pi_1^{\rm loc}(\cM_C)\simeq\widehat{\cE}$ is the Pontryagin dual of the electric one-form symmetry. $\cE$ is a cyclic group and gauging it produces the universal cover. This contains the simple connectedness of the varieties $Y(A,0)$ of \cite{Namikawa:2023} as the case $\cE=1$.
\item \emph{Classification.} We show that every abelian Coulomb branch with an isolated symplectic singularity is a cyclic quotient of a flat $\bH^r$ or of one of Namikawa's $Y(A,0)$. In particular, Namikawa's examples \cite{Namikawa:2023} exhaust the list of  abelian Coulomb branches with an isolated symplectic singularity and trivial local fundamental group. 
\end{itemize}

\paragraph{Outline.} Section~\ref{sec:Cb} reviews abelian gauge theories, their generalized symmetries and their one-loop Coulomb branch metric, and derives the mirror of theories with a connected abelian gauge group (Section~\ref{sec:mirror}). Section~\ref{sec:foliation} derives the decomposition into leaves and slices, and applies it to quiver gauge theories. Section~\ref{sec:ISS_localP1} computes local fundamental groups and classifies abelian Coulomb branches with an isolated singularity. Appendix~\ref{app:general_mirror_symmetry} treats mirror symmetry for arbitrary compact abelian gauge groups, and Appendix~\ref{app:complex_structures} collects the description of the Coulomb branch as a complex Poisson variety.

\paragraph{Acknowledgement.}

The author would like to thank Antoine Bourget for his guidance during the completion of this work and for many interesting discussions. The work of QL is supported by École Normale Supérieure - PSL through a CDSN doctoral grant.

\paragraph{AI statement.} Generative AI systems (Claude Opus 5.5 and GPT-6 Astra) were used to help formalize certain calculations, especially those contained in the appendices, and to proofread this manuscript. All calculations were either performed or checked by hand by the author, who takes full responsibility for any possible mistakes.

\section{The Coulomb branch and its mirror}
\label{sec:Cb}

Let us start by reviewing the relevant features of 3d $\mathcal N=4$ gauge theories. We end this section by identifying the global form of the mirror to a theory with a connected gauge group.

\subsection{\texorpdfstring{3d $\mathcal N=4$ gauge theories}{3d N=4 gauge theories}}

The 3d $\mathcal N=4$ supersymmetry algebra contains an $R$-symmetry group $\SU(2)_C\times \SU(2)_H$. A supersymmetric gauge theory with this algebra is fully determined by representation-theoretic data, up to continuous parameters like gauge coupling, masses and Fayet--Iliopoulos parameters.
Its multiplets are:
\begin{itemize}
\item the vector multiplet, determined by a gauge group $G$ and whose bosonic fields are a gauge field and a triplet of real adjoint scalar fields transforming as $(3,1)$ under the $R$-symmetry; 
\item the hypermultiplet, determined by a  complex symplectic representation $\mathcal{R}$ of $G$. For the purposes of this paper, the representation $\mathcal{R}$ has the form $M\oplus \overline{M}$. In this case, the bosonic components of the hypermultiplets are a doublet of $M$-valued complex scalars, transforming as $(1,2)$ under the $R$-symmetry.
\end{itemize}

There are also twisted vector- and hypermultiplets, defined as above but with $\SU(2)_C$ and $\SU(2)_H$ exchanged. However, a 3d $\mathcal N=4$ gauge theory is defined to contain only hypermultiplets and vector multiplets, not their twisted versions.

These gauge theories typically admit a large moduli space of vacua, parametrized by the vacuum expectation values of scalar fields. The moduli space admits two distinguished branches: 
\begin{itemize}
	\item The Higgs branch $\mathcal M_H$ is parametrized by the scalar fields of hypermultiplets. To preserve supersymmetry, the VEVs need to satisfy F- and D-term equations. Different VEVs are then identified by the action of the gauge group. This semi-classical construction, called the hyperkähler quotient, turns out to be exact, as supersymmetry forbids any kind of quantum correction \cite{Argyres:1996eh,seibergWitten1996,Intriligator:1996ex}. At a generic point of the Higgs branch, the low energy effective theory is a non-linear sigma-model with target space $\mathcal M_H$.
	\item The Coulomb branch $\mathcal M_C$ is parametrized by the scalar fields of vector multiplets and dual photons. To preserve supersymmetry, the VEVs need to take values in a Cartan subalgebra, modulo the action of the Weyl group. At a generic point of the Coulomb branch, the low energy effective theory is a twisted non-linear sigma-model with target space $\mathcal M_C$. The metric on the Coulomb branch is less protected by supersymmetry: it can receive one-loop corrections and instanton corrections \cite{seibergWitten1996,Dorey_1997,Dorey_1998}. The former can be computed exactly. The latter are more difficult to deal with but are absent in abelian gauge theories, so for these theories, the $1$-loop metric is exact \cite{seibergWitten1996,Intriligator:1996ex}.
\end{itemize}

Supersymmetry imposes that both the Coulomb and Higgs branches are hyperkähler spaces with singularities \cite{AlvarezGaume:1981hm}.

The choice of an $\mathcal N= 2$ subalgebra induces a choice of complex structures on the Higgs and Coulomb branches. Their algebras of holomorphic functions are also chiral rings of half-BPS operators. For the Higgs branch, this ring contains gauge invariant polynomials in the complex hypermultiplet scalars. For the Coulomb branch, the chiral ring contains dressed monopole operators \cite{Cremonesi:2013lqa,Bullimore:2015lsa,Borokhov:2002cg}.

Two kinds of relevant deformations can be obtained by turning on mass parameters, valued in\footnote{Here $\mathfrak f$ is the flavor symmetry Lie algebra, see below for more details.} $\mathfrak f\otimes \bR^3$ and transforming as a triplet under $\SU(2)_C$, and Fayet--Iliopoulos parameters, valued in $\fg^*\otimes \bR^3$ and transforming as a triplet under $\SU(2)_H$. 

Masses are expectation values of background vector multiplets for the flavor symmetry, and FI parameters of background twisted vector multiplets for the topological symmetry. Generic masses make all hypermultiplets massive and lift the Higgs branch, while they deform the Coulomb branch. Generic FI parameters Higgs the gauge group, which lifts the Coulomb branch, and deform the Higgs branch. In a fixed complex structure, the complex components $(\vec m_\bC,\vec\zeta_\bC)$ deform the complex structure of the corresponding branch, and the real components $(\vec m_\bR,\vec \zeta_\bR)$ (partially) resolve it. Mirror symmetry exchanges the two kinds of parameters.

\subsection{The Coulomb branch metric of abelian theories}

\paragraph{Abelian gauge theories and the classical Coulomb branch metric.} 

A 3d $\mathcal N=4$ abelian gauge theory is defined by the data $\mathsf{T} = (G,\rho)$ where $G$ is a compact abelian Lie group and $\rho$ is a morphism $G\to \rU(1)^N$ specifying the action of the gauge group on the $N$ hypermultiplets in the theory.

Unless stated otherwise, we assume that
\begin{itemize}
	\item $G$ is connected,
	\item $\Ker(\rho)$ is finite,
	\item there are no neutral hypermultiplets, i.e. the $N$ morphisms $G\to \rU(1)$ obtained by projecting onto one factor of $\rU(1)^N$ are non-trivial.
\end{itemize} 

$G$ is then a torus of dimension $r$. Let $\mathfrak g$ be the Lie algebra of $G$ and
\begin{equation}
\Lambda_G = \Hom(\rU(1),G)\, , \qquad \Lambda_G^* = \Hom(G, \rU(1)) \simeq \Hom(\Lambda_G,\bZ)
\end{equation}
the cocharacter and character lattices\footnote{Physically, they are the lattices of magnetic and electric charges, respectively.}. They are lattices of rank $r$, canonically dual to each other. We have canonical isomorphisms $\fg  \simeq \Lambda_G \otimes \mathbb R$, $G\simeq \fg /2\pi\Lambda_G$ and $\pi_1(G) \simeq \Lambda_G$. The dual torus 
\begin{equation}
G^\vee = \Hom(\Lambda_G,\rU(1)) \simeq \mathfrak g^*/2\pi\Lambda_G^*
\end{equation}
will play an important role later.

We identify the character and cocharacter lattices of $\rU(1)^N$ with $\bZ^N$. The hypermultiplet scalars are valued in $\mathbb H^N \simeq \bC^N \oplus (\bC^N)^*$. Their charges are encoded in the induced map $\rho_*:\Lambda_G\to \bZ^N$ between cocharacter lattices.  If we choose a basis of $\Lambda_G$, $\rho_*$ becomes an $N\times r$ matrix $Q$. Its transpose  is the induced map $\rho^*:\bZ^N\to \Lambda_G^*$ between character lattices.

We take indices $a,b,c=1,\ldots,r$ for the gauge group and $i,j,k=1,\ldots,N$ for the hypermultiplets. Denote the scalars in the vector multiplet by $\vec \phi^a$, valued in $\fg\otimes \bR^3$, and $(q_i,\tilde q_i)$ for the hypermultiplet scalars.
The bosonic classical action for a 3d $\mathcal N=4$ abelian gauge theory is:
\begin{equation}\label{eq:full_classical_action}
\begin{split}
S^0_{\mathrm{bos}} = \int\Big( & 
-\frac{\kappa_{ab}}{4g^2}F^a_{\mu\nu} F^{b\mu\nu} + \frac{\kappa_{ab}}{2g^2} \partial_\mu \vec \phi^a\cdot \partial^\mu \vec \phi^b \\
&+
\sum_{i=1}^N \qty(\qty|D_\mu q_i|^2 + \qty|D_\mu \tilde{q}_i|^2) \\
& - \sum_{i=1}^N\qty|\tensor{Q}{^i_a} \vec \phi^a + \vec{m}^i|^2 \qty(\qty|q_i|^2 + \qty|\tilde{q}_i|^2 ) \\
& - 2 g^2(\kappa^{-1})^{ab} (\vec \mu_a - \vec \zeta_a)\cdot (\vec \mu_b - \vec \zeta_b) \Big)\mathrm{vol}  \, ,
\end{split}
\end{equation}
where $\kappa_{ab}$ is  a scalar product on $\mathfrak g$, $\vec \mu_a = \tensor{Q}{^i_a} \vec \mu_i$ is the moment map of the gauge group and $\vec \mu_i = \qty(\Re(q_i \tilde q_i),\Im(q_i \tilde q_i),\frac{1}{2}(|q_i|^2 - |\tilde{q}_i|^2))$.

The Fayet–Iliopoulos parameters $\vec \zeta_a$ are valued in $\fg^* \otimes \mathbb R^3$ and transform as a triplet under $\SU(2)_H$. The mass terms $\vec m^i$ are valued in $(\mathbb R^N / \Im(Q))\otimes \bR^3 = \mathfrak f \otimes \bR^3$ (the component along $\Im(Q)$ can be compensated by a shift in the scalars $\vec \phi$) and transform as a triplet under $\SU(2)_C$.

Monopoles give rise to local operators, labeled by their magnetic charge $m\in \Lambda_G$. When inserted in the path integral, they restrict the space of configurations to those where the gauge field satisfies:
\begin{equation}
\frac{1}{2\pi}\int_S F = m \, ,
\end{equation}
where $S$ is a small sphere surrounding the operator insertion.

On the Coulomb branch, these monopole operators can acquire a VEV. Combined with other scalars into a BPS operator, they appear in the Coulomb branch chiral ring. To make these operators easier to work with, we can  dualize the $\mathfrak g$-valued gauge field $A_\mu$ into a compact scalar~$\psi$, taking values in the dual torus $G^\vee$. The monopole operator\footnote{This operator is not BPS. The BPS monopole operator is, schematically, $e^{m^a (\phi^3_a + i\psi_a)}$. To get an operator defined everywhere in the moduli space, one needs to dress it by appropriate factors of   $\phi^1 + i \phi^2$, see Appendix~\ref{app:complex_structures} for more details.} of charge $m$ is then of the form $\exp(i m^a \psi_a)$.

We can then write down the classical Coulomb branch action by replacing the gauge field in \eqref{eq:full_classical_action} by the dual photon and fixing the hypermultiplet scalars $(q,\tilde q)$ to zero. The result is
\begin{equation}\label{eq:class_action}
S_{\mathrm{vec}}^0 = \frac{1}{2}\int \left(\frac{\kappa_{ab}}{g^2} \partial_\mu \vec \phi^a\cdot \partial^\mu \vec \phi^b + \frac{g^2 (\kappa^{-1})^{ab}}{4\pi^2} \partial_\mu \psi_a \partial^\mu \psi_b\right)\mathrm{vol} \, .
\end{equation}
We can read off the classical Coulomb branch metric\footnote{To fix notations, the IR effective action is a twisted non-linear sigma model with bosonic action $S=  \frac12 \int g_{ij}\partial X^i \partial X^j$ where $X^i$ are coordinates on the Coulomb branch and $g_{ij}$ is the Coulomb branch metric.}. $\mathcal M_C$ is $(\mathfrak g\otimes \bR^3) \times G^\vee \simeq (\mathbb R^3 \times \mathbb S^1)^r$ with a flat hyperkähler metric.

This classical metric is independent of the masses of hypermultiplets but, as we will see below, the $1$-loop metric does depend on them.

\paragraph{Generalized symmetries.}

The theory $\sT = (G,\rho)$ admits $0$- and $1$-form symmetries \cite{Gaiotto:2014kfa,Nawata:2023rdx,Bhardwaj:2023zix}. These symmetries are called electric when they act on mesonic operators or Wilson lines, magnetic when they act on monopole operators and vortex lines. 
\begin{itemize}
	\item The electric $0$-form symmetry, or flavor symmetry, is\footnote{This is only the manifest flavor torus; hypermultiplets with identical charges and equal masses enhance it to a non-abelian group, already present in the UV \cite{Intriligator:1996ex}.} $\mathcal F = \rU(1)^N / \Im(\rho)$.  It acts on the Higgs branch chiral ring. 
	\item The electric $1$-form symmetry is $\mathcal E = \Ker(\rho)$. It acts on the Wilson lines that cannot be screened by matter fields. It is generated by line operators of Gukov--Witten type, labeled by $\eta \in \Ker(\rho)$ hence invisible to the hypermultiplets. The line operators charged under $\cE$ are Wilson lines.
	\item The magnetic $0$-form symmetry, or topological symmetry, is\footnote{As for the flavor symmetry, this is only the manifest topological symmetry torus. It can get enhanced to a non-abelian group of the same rank at the IR fixed point \cite{Intriligator:1996ex,Gaiotto:2008ak}.} $\mathcal I = \widehat{\pi_1(G)}=G^\vee$, where the hat denotes Pontryagin duality. It acts on monopole operators and therefore on the Coulomb branch.
	\item If $G$ is not connected, there is also a magnetic $1$-form symmetry $\cM = \widehat{\pi_0(G)}$, generated by Wilson lines $W_\chi$ with $\chi \in \widehat{\pi_0(G)}$ a locally-constant character on $G$. $\cM$ acts on vortex lines for the discrete part of the gauge group.
\end{itemize}
We summarize the Pontryagin duals of these four symmetry groups in Table \ref{tab:symmetries}. The two columns are exchanged under mirror symmetry (see Appendix \ref{app:general_mirror_symmetry}).

\begin{table}[h]
\centering
\begin{tabular}{p{.15\textwidth}p{.2\textwidth}p{.2\textwidth}}\hline 
& Electric & Magnetic \\ \hline
$0$-form  & $\hat{\cF} = \Ker(\rho^*) $ & $\hat{\cI}= \pi_1(G)$\\
$1$-form & $\hat{\cE} = \coker(\rho^*)$ & $\hat{\cM} = \pi_0(G)$\\\hline
\end{tabular}
\caption{Pontryagin duals of the abelian symmetry groups of 3d $\mathcal N=4$ abelian gauge theories.}
\label{tab:symmetries}
\end{table}

\paragraph{The exact Coulomb branch metric.}

The topological symmetry $\cI$ is a torus of rank $r$. It acts on the Coulomb branch. Supersymmetry forces this action to be compatible with the hyperkähler structure on $\cM_C$. For a hyperkähler manifold of dimension $4r$ that admits  a triholomorphic action of $\rU(1)^r$, it is known \cite{pedersen_hyper-kahler_1988,Lindstrom:1983rt,hitchin_hyperkahler_1987,Bielawski:2000} that, locally where the action is free, the metric can be written
\begin{equation}\label{eq:hypertoric_metric}
\dd s^2 = \Phi_{ab} \dd \vec x^{a} \cdot \dd \vec x^b + \frac{1}{4\pi^2} (\Phi^{-1})^{ab}\Theta_a\Theta_b
\end{equation}
using coordinates $(\vec x^a,\psi_a)_{a=1,\ldots,r}$ with $\psi_a\simeq \psi_a + 2\pi n_a$, $n_a$ integers and with $\Theta_a = \dd \psi_a + \vec \omega_{ab}(x)\cdot \dd \vec x^b$. $\omega^p_{ab}$ and $\Phi_{ab}$ satisfy generalized Bogomolny equations:
\begin{subequations}\label{eq:Bogomolny}
\begin{align}
\pdv{\Phi_{bc}}{x^a_p}&=\pdv{\Phi_{ac}}{x^b_p} \,,\\
\pdv{\omega_{cb}^q}{x^a_p} - \pdv{\omega^p_{ca}}{x^b_q}&= 2\pi \epsilon_{pqr} \pdv{\Phi_{bc}}{x^a_r}\,.
\end{align}
\end{subequations}
Here the indices $p,q,r=1,\ldots,3$ label the components of the $\SU(2)_C$-triplet scalar fields in the vector multiplet.
One can perform a simultaneous $\vec x$-dependent translation of the periodic variable, with the Dirac term behaving as a gauge field under a gauge transformation.\footnote{The gauge transformation is $\psi_a \to \psi_a + f_a(\vec x),\,\vec\omega_{ab} \cdot\dd \vec  x^b \to \vec\omega_{ab} \cdot \dd \vec x^b -  \dd f_a$.}

In the case $r=1$, this is the Gibbons--Hawking metric \cite{Gibbons:1979zt}.

The classical Coulomb branch action \eqref{eq:class_action} written in terms of the dual photon already has the form \eqref{eq:hypertoric_metric} with 
\begin{equation}
\Phi_{ab} = \frac{ \kappa_{ab}}{g^2}\,.
\end{equation}

A one-loop calculation integrating out massive hypermultiplets shows that the metric on the Coulomb branch is given by \eqref{eq:hypertoric_metric} with:
\begin{equation}
\Phi_{ab} = \frac{\kappa_{ab}}{g^2} + \frac{1}{4\pi}\sum_i \frac{Q^i_aQ^i_b}{\norm{\tensor{Q}{^i_c} \vec \phi^c + \vec m^i}}
\end{equation}
where $ \frac{\kappa_{ab}}{g^2}$ is the kinetic term for the gauge field in the UV Lagrangian (e.g. $ \kappa_{ab} = \delta_{ab}$), the $\vec m^i$ are mass parameters and $\norm{-}$ is the standard Euclidean norm on $\mathbb R^3$. 
The connection appearing in the dual-photon term can be computed explicitly by solving \eqref{eq:Bogomolny}. We reproduce it below \eqref{eq:Cb_connection} after introducing the notations used in the rest of the paper.

Most of the interesting physics occurs in the IR limit, so we need to see how the metric transforms under renormalization.
Let us take a reference scale $\mu$ and define $\mu$-dependent dimensionless quantities $\vec x =\vec \phi/\mu$, $\overline{\kappa}_{ab} = \mu\kappa_{ab}/g^2$, $\overline{\vec{m}} = \vec m/\mu$ and $\overline{\Phi}_{ab} = \mu\Phi_{ab}$. The dimensionless Coulomb branch metric is then \eqref{eq:hypertoric_metric} with 
\begin{equation}\label{eq:Cb_general_metric}
\overline{\Phi}_{ab} = \overline{\kappa}_{ab} + \frac{1}{4\pi}\sum_i \frac{\tensor{Q}{^i_a}Q^i_b}{\norm{\tensor{Q}{^i_c} \vec x^c + \overline{\vec{m}}^i}} \,.
\end{equation}

Set masses $\vec{m}^i$ to zero and consider the IR limit $\mu \to 0$. As $\overline{\kappa}_{ab}\to 0$, the Coulomb branch metric reduces to \eqref{eq:hypertoric_metric} with 

\begin{equation}\label{eq:Cb_IR_metric}\overline{\Phi}^{\mathrm{IR}}_{ab} = \frac{1}{4\pi}\sum_i \frac{\tensor{Q}{^i_a}Q^i_b}{\norm{\tensor{Q}{^i_c} \vec x^c}} \,.
\end{equation}

One can then reintroduce masses, deforming the theory away from the SCFT point.

In general, there may be vector multiplets not coupled to any hypermultiplet, i.e. living in the kernel of the matrix $Q$ of dimension $k$. In this case, to get a non-degenerate kinetic term, these vector multiplets need to be canonically normalized. We take a decomposition $\vec x = \vec x_{\mathrm{free}} + \vec x_{\mathrm{int}} \in \mathbb R^3\otimes (\Ker Q \oplus (\Ker Q)^{\perp})$, and define the canonically normalized part as $\vec x_{\mathrm{free, can}} = \sqrt{\overline{\kappa}} \vec x_{\mathrm{free}}$. The corresponding dual photons are normalized by $\psi_{\mathrm{free, can}} = \sqrt{\overline{\kappa}^{-1}} \psi_{\mathrm{free}}$, so they decompactify in the IR limit. These vector multiplets become free twisted hypermultiplets\footnote{The cross-terms are proportional to $\sqrt{\mu}$ and therefore drop out in the IR limit: the vector multiplets which act trivially on hypermultiplets fully decouple.}. The IR limit of the Coulomb branch is then the product of $\mathbb H^k$ with its flat metric and the Coulomb branch of the interacting SCFT \eqref{eq:Cb_IR_metric}.

The IR behavior of 3d $\mathcal N=4$ theories depends heavily on the conformal dimension $\Delta(m) = \frac{1}{2}\sum_i |Q^i(m)|$. In the terminology of \cite{Gaiotto:2008ak}, an abelian gauge theory can fail to be good in several ways:
\begin{itemize}
	\item a vector multiplet with no charged matter will contribute monopole operators with $\Delta(m) = 0$, making the theory bad. This is harmless, as the responsible fields decouple in the IR, contributing a free twisted hypermultiplet, with an accidental R-symmetry;
	\item a vector multiplet coupled to only a hypermultiplet of charge $1$ contributes a monopole operator with $\Delta(m) = \frac{1}{2}$, making the theory ugly. There is a well-known IR duality between this system and a free twisted hypermultiplet \cite{Intriligator:1996ex,Borokhov:2002cg}.
\end{itemize}
The first case is ruled out by our assumptions, so we will only deal with good and ugly theories. We will see that the only phenomenon preventing them from being good is the second case above.

Henceforth, we shall consider only theories where every vector multiplet is coupled non-trivially with matter: the kernel of $\rho$ is a finite subgroup. These theories are all good or ugly. We consider their Coulomb branches after flowing to the IR fixed point, then possibly turning on mass deformations. We write everything in terms of the dimensionless quantities, dropping the bars from the notation. The metric is then: 

\begin{subequations}\label{eq:Cb_metric}
\begin{align}
\dd s^2_{\mathcal M_C} &= \Phi_{ab}\dd \vec x^a \cdot \dd \vec x^b + \frac{1}{4\pi^2}(\Phi^{-1})^{ab} (\dd \psi_a + \vec\Omega_{ac}\cdot \dd \vec x^c) (\dd \psi_b + \vec\Omega_{bd}\cdot \dd \vec x^d)\\
\Phi_{ab} &= \frac{1}{4\pi}\sum_i \frac{\tensor{Q}{^i_a}Q^i_b}{\norm{\tensor{Q}{^i_c} \vec x^c+\vec m^i}} \label{eq:Cb_metric_matrix}\\
\vec\Omega_{ab} &= \sum_i \tensor{Q}{^i_a}\tensor{Q}{^i_b}\vec\omega_D(\tensor{Q}{^i_c} \vec x^c+\vec m^i) \label{eq:Cb_connection}
\end{align}
\end{subequations}

where $\vec\omega_D$ is the connection for a Dirac monopole.\footnote{$\vec{\omega}_D$ is normalized by $\dd\big(\vec\omega(\vec x)\cdot\dd\vec x\big) = \star_{\bR^3}\,\dd\frac{1}{2\lvert\vec x\rvert}$. In spherical coordinates $\vec x = r(\sin\theta\cos\phi,\sin\theta\sin\phi,\cos\theta)$, one can take $\vec\omega_D(\vec x)\cdot \dd \vec x =  \frac{1}{2}\cos\theta \dd\phi$. After gauge transformations, one can extend the connection to the north (resp. south) half-axis with $\frac{1}{2}(\cos\theta-1) \dd\phi$ (resp. $\frac{1}{2}(\cos\theta+1) \dd\phi$).}

\paragraph{Example.} The simplest case is SQED, where $G = \rU(1)$. To satisfy our standing assumptions, we need $N\geq 1$ hypermultiplets of non-zero charges $q_i$. With masses set to zero, we see that \eqref{eq:Cb_metric} only depends on $h = \sum_i |q_i|$. It is well known \cite{seibergWitten1996,Gibbons:1979zt} that this is the metric of the Kleinian $A_{h-1}$ singularity $\bC^2 / \bZ_h$ if $h\geq 2$ and the flat metric on $\bC^2$ if $h=1$. The number of independent mass parameters, equal to the rank of the flavor symmetry group, is equal to $N-1$. Turning on masses gives resolution/deformation of the $A_{h-1}$ singularity. In the case where all hypers have charge $\pm 1$ (so $h=N$), the Coulomb branch with generic masses is a smooth ALE space.

\subsection{Mirror symmetry for torus theories}\label{sec:mirror}

An abelian gauge theory with $N$ hypermultiplets is defined by a pair $\mathsf{T} = (G,\rho)$ where $G$ is a compact abelian Lie group and $\rho$ a morphism $G\to \rU(1)^N$. The mirror of this theory is another abelian gauge theory $\mathsf{T}^!= (G^!,\rho^!)$ with $N$ hypermultiplets. 3d mirror symmetry is the statement that the two theories flow to the same IR fixed point, but with the $R$-symmetry factors $\SU(2)_H\times \SU(2)_C$ exchanged. The Higgs and Coulomb branches are exchanged, as well as the masses and FI parameters. At the infrared SCFT point~\cite{deBoer:1996ck,Kapustin:1999ha} 
\begin{equation}\label{eq:mirror_symmetry}
\mathcal M_C(\mathsf{T}) = \mathcal M_H(\mathsf{T}^!)\,,\qquad\mathcal M_H(\mathsf{T}) = \mathcal M_C(\mathsf{T}^!) 
\end{equation}

The mirror theory $\mathsf{T}^!$ is also an abelian gauge theory. While its field content is well known, its precise global form in full generality is more subtle, as it depends on the discrete $1$-form symmetries of $\mathsf{T}$, both electric and magnetic \cite{Nawata:2023rdx,Bhardwaj:2023zix,Grimminger:2024doq,Grimminger:2025fgj,Witten:2003ya}.

In this section, we prove the first part of \eqref{eq:mirror_symmetry}, at the level of the metric, in the case where $G$ is a torus. 
In this case, there is no magnetic $1$-form symmetry, while the electric $1$-form symmetry is based on
 the discrete kernel of $\rho$. In Appendix \ref{app:general_mirror_symmetry}, we show that this implies the full \eqref{eq:mirror_symmetry} in the general case.

\paragraph{The cokernel construction.} 

With the previous notations and the standing assumption that $\rho_*$ is injective, the exact sequence
\begin{equation}
0 \to \Lambda_G\overset{\rho_*}{\longrightarrow} \mathbb Z^N \longrightarrow \operatorname{coker}(\rho_*)\to 0
\end{equation}
dualizes to an exact sequence
\begin{equation}\label{eq:cokernel_construction}
1 \to G^! \overset{\rho^!}{\longrightarrow} \rU(1)^N \longrightarrow G^\vee \to 1 \,,
\end{equation}
where the mirror gauge group is $G^!= \Hom(\operatorname{coker}(\rho_*),\rU(1))$ and the mirror representation map $\rho^!$ is the Pontryagin dual of the projection map onto $\operatorname{coker}(\rho_*)$. $\coker(\rho_*)$ is a finitely generated abelian group and its free part has rank $N-r$. Correspondingly, $G^!$ is a compact abelian Lie group of dimension $N-r$. If $\coker(\rho_*)$ has a non-trivial torsion part, $G^!$ is disconnected. In fact, $\widehat{\pi_0(G^!)}$, $\Tors(\coker(\rho_*))$ and $\Ker(\rho)$ are all isomorphic (see Appendix \ref{app:general_mirror_symmetry}), so the magnetic $1$-form symmetry of $\sT^!$ is the electric $1$-form symmetry of $\sT$.

We have the following isomorphism:
\begin{subequations}
\begin{align}
\mathfrak g^! &\simeq \Ker((\dd \rho)^*) \\
\Lambda_{G^!} &\simeq \Ker(\rho^*)=\mathfrak g^! \cap \mathbb Z^N  
\end{align}
\end{subequations}

We choose a basis of $\Lambda_{G^!}$ and denote by $P$ the matrix of $(\rho^!)_*$. It satisfies $P^T Q = 0$ and $\Ker(P^T)$ is the saturation of $ \operatorname{im}(Q)$.

\paragraph{The Higgs branch metric of the mirror theory.}

The Higgs branch of the mirror theory is the hyperkähler quotient  $\mathbb H^N \ssslash G^! = \vec \mu^{-1}(\vec \zeta) / G^{!}$ \cite{hitchin_hyperkahler_1987,Bielawski:2000,Hausel:2002}, with $\vec \mu$ the three moment maps for the triholomorphic action of $G^!$ and $\vec \zeta \in (\mathfrak g^!)^* \otimes \bR^3$ the triplet of FI parameters. To compute its metric, we choose appropriate coordinates $(\vec y^i, \varphi_i)$  (valued in $\mathbb R^N \otimes \mathbb R^3$ and $\mathbb R^N/2\pi\mathbb Z^N$ respectively) on $\mathbb H^N$ in which the flat metric is:
\begin{equation}\label{eq:flat_metric}
\dd s^2_{\mathbb H^N} = \frac{1}{4\pi} \sum_i \frac{1}{\norm{\vec y^i}} \dd \vec y^i \cdot \dd \vec y^i + \frac{1}{\pi} \sum_i \norm{\vec y^i} (\dd \varphi_i + \vec \omega_D(\vec y^i)\cdot \dd \vec y^i)^2
\end{equation} 
where $G^!$ acts trivially on $\vec y^i$ and by translation using $\rho^!$ on $\varphi^i$. The coordinates $\vec y^i$ are the moment maps of the $i$-th $\rU(1)$ action. This metric is of the form \eqref{eq:Cb_metric}, with $\Phi_{ij} = \frac{\delta_{ij}}{4\pi\norm{\vec y^i}}$. There is a coordinate singularity at $\vec y^i= 0$, where the $i$-th $\rU(1)$ action degenerates, but the space is smooth there. The moment maps for the action of $G^!$ are:
\begin{equation}
\vec \mu_\alpha(\vec y) = P_{i\alpha} \vec y^i 
\end{equation}

We can parametrize the level set $\vec \mu^{-1} (\vec \zeta)$ by $\vec y^i = \tensor{Q}{^i_a} \vec x^a + \vec m^i$, with $P_{i\alpha}\vec m^i=\vec \zeta_{\alpha}$. This recovers the relation between the masses and FI parameters across the mirror \cite{Intriligator:1996ex,deBoer:1996ck}. As expected, the masses are only defined modulo $\Im(Q)$. The metric on the level set becomes
\begin{equation}
\dd s^2_{\vec \mu^{-1} (\vec \zeta)} = 
  \Phi_{ab}\dd \vec x^a \cdot \dd \vec x^b + \frac{1}{\pi} \sum_i \norm{\tensor{Q}{^i_a} \vec x^a + \vec m^i} (\dd \varphi_i +\vec \omega_D(\tensor{Q}{^i_a} \vec x^a +\vec m^i)\cdot \tensor{Q}{^i_b}  \dd\vec x^b)^2 
\end{equation}
with $\Phi_{ab}$ as in \eqref{eq:Cb_metric_matrix}.

One can then perform the quotient by $G^!$. As $\varphi$ lives in $\rU(1)^N$, we can use the following coordinates on the orbit space $\rU(1)^N / G^! \simeq G^\vee$: 
\begin{equation}
\psi_a = \tensor{Q}{^i_a} \varphi_i
\end{equation}
The metric on the quotient space is defined by a minimization problem: at a point $(\vec x^a,\psi_a)$ in $\mathbb H^N\ssslash_{\vec \zeta} G^!$, the norm of a tangent vector $(\var \vec x^a,\var \psi_a)$ is the length of the shortest tangent vector $(\var \vec x^a,\var \varphi^i)$ in $\vec \mu^{-1} (\vec \zeta)$ such that $\var \psi_a = \tensor{Q}{^i_a}\var  \varphi_i$. We compute it with a Lagrange multiplier by finding the critical value of:
\begin{equation}
F(\var \varphi,\xi) =  \frac{1}{\pi}\sum_i \norm{\tensor{Q}{^i_a} \vec x^a + m^i} (\var \varphi^i +\vec \omega_D(\tensor{Q}{^i_a} \vec x^a + m^i)\cdot \tensor{Q}{^i_a}  \var\vec x^a)^2 + 2\xi^a (\var \psi_a- \tensor{Q}{^i_a}\var  \varphi_i)
\end{equation}
or in matrix notation, with $\vec\omega=\operatorname{diag}(\vec\omega_D(\vec y^i))$ and $M=\frac{1}{\pi}\operatorname{diag}(\norm{\vec y^i})$:
\begin{equation}
F(\var\varphi,\xi) = (\var\varphi + \vec\omega \cdot Q\var\vec  x)^T M (\var\varphi + \vec\omega \cdot Q\var\vec  x) + 2 \xi (\var\psi - Q^T\var\varphi)
\end{equation}
The critical point is given by $\var\psi = Q^T\var\varphi$ and $ M (\var\varphi + \vec\omega \cdot Q\var x) =Q \xi$. An easy calculation then gives the critical value:
\begin{equation}
F_{\mathrm{crit}} = (\var\psi + Q^T\vec\omega Q\var \vec x)^T (Q^T M^{-1}Q)^{-1} (\var\psi + Q^T\vec\omega Q\var \vec x)
\end{equation}

As $Q^T M^{-1}Q = 4\pi^2 \Phi$, we recognize the Coulomb branch metric \eqref{eq:Cb_metric}. This calculation provides an isometry over a dense open subset, which extends to the full moduli space by metric completion. One can also check that the three Kähler forms agree, so this is actually an isomorphism of hyperkähler spaces. It is also equivariant, provided we identify $G^\vee$, the topological symmetry group of $\sT$, with $\rU(1)^N / \rho^!(G^!)$, the flavor symmetry group of $\sT^!$.

The subtle part of this calculation is the periodicity of the angular variables. The variable $\varphi$ takes values in $\mathbb R^N/ 2\pi\mathbb Z^N$.  After performing the quotient by $G^!$, we have an identification $\varphi \simeq \varphi + \lambda$, whenever $ \exp(i\lambda)$ lies in the image of $\rho^!:G^!\to\rU(1)^N$. We defined the coordinates on the quotient by $\psi = (\dd \rho)^*\varphi$. The periodicity condition becomes 
\begin{equation}\label{eq:psi_periodicity}
\psi \simeq \psi + (\dd \rho)^*(\lambda) \,, \qquad \text{with} \, e^{i\lambda} \in \rho^!(G^!) \,.
\end{equation}

Consider the following commutative diagram, with exact rows and columns.
\begin{equation}\label{eq:cd_small}
\begin{tikzcd}
&  &  & 0 \ar[d] \\
&  &  & \Lambda_G^* \ar[d,"2\pi\times-"]\\
&  & \bR^N \ar[r,"(\dd \rho)^*"]\ar[d,"x\mapsto e^{ix}"] & \fg^* \ar[r]\ar[d,"\exp"]& 0 \\
1 \ar[r]& G^!\ar[r,"\rho^!"'] & \rU(1)^N \ar[r,"\rho^\vee"']\ar[d]& G^\vee \ar[r]\ar[d] & 1\\
& & 1 & 1 
\end{tikzcd}
\end{equation}
The middle row is exact as we assumed that $\Ker(\rho)$ is finite and the bottom row is \eqref{eq:cokernel_construction}. The columns are generalizations of the exact sequence $0 \to \bZ\to \bR \to \rU(1)\to 1$. Diagram chasing in \eqref{eq:cd_small} shows that \eqref{eq:psi_periodicity} is equivalent to $\psi \simeq \psi + 2\pi m $ with $m\in\Lambda^*_G$.

The discrete part of $G^!$ is essential here. If we only quotiented by the identity component $(G^!)_0$, whose image in $\rU(1)^N$ is $\exp(\Ker(\dd\rho)^*)$, the identifications would be $\psi\simeq\psi+2\pi m$ with $m\in\Im\rho^*$ only.
The lattice $\Im\rho^*$ is the character lattice of $G/\Ker(\rho)$, so we would be computing the mirror of the theory $\sT/\cE=(G/\Ker\rho,\tilde\rho)$, whose Coulomb branch is a $|\Ker\rho|$-fold cover of $\cM_C(\sT)$. The component group $\pi_0(G^!)\simeq\widehat{\Ker\rho}$ of the mirror gauge group is exactly what yields the correct periodicities of the dual photons. It also enforces the required exchange of electric and magnetic 1-form symmetries.

\paragraph{Example.} Looking back at the case of SQED, the mirror construction gives many realizations of $\bC^2/\bZ_h$ as hyperkähler quotient $\bH^N \ssslash_0 G^!$ with $G^!$ abelian of dimension $N-1$. In general, $\pi_0(G^!) = \bZ_{\delta}$, with $ \delta= \operatorname{GCD}(q_i)$. The extremal cases are: 
\begin{itemize}
	\item with $1$ hyper of charge $q$, the mirror theory has a finite gauge group $G^!= \bZ_q$ and its Higgs branch is given by an ordinary quotient $\bC^2/\bZ_q$;
	\item with $N$ hypers of charge $1$, the Higgs branch of the mirror theory recovers Kronheimer's construction \cite{Gibbons:1979zt,Kronheimer:1989} of the $A_{N-1}$ singularity and, with deformation parameters turned on, of the associated ALE spaces.
\end{itemize}

\section{Foliations, leaves and slices}
\label{sec:foliation}

In this section, we take all masses to zero. The Coulomb branch admits a foliation \cite{Kaledin:2006}: a partition
\begin{equation}
\cM_C = \bigsqcup \cL
\end{equation}
where the symplectic leaves $\cL$ are smooth hyperkähler manifolds and their closures $\overline\cL$ are complex Poisson varieties (for any choice of complex structure on $\cM_C$). The symplectic leaves can be ordered by inclusion of their closures: $\cL \preceq \cL'$ when $\cL\subset \overline{\cL'}$. The largest leaf is the smooth locus of $\cM_C$.

Formally around a point $p$ in a leaf $\cL$, the Coulomb branch factorizes as
\begin{equation}\label{eq:leaf_slice_splitting}
(\cM_C)_p \simeq \cL_p \times \cS_o
\end{equation} 
where the transverse slice $\cS$ has the same structure of a singular hyperkähler space\footnote{For a general symplectic singularity, \eqref{eq:leaf_slice_splitting} holds for formal completions \cite{Kaledin:2006}. For hypertoric varieties, hence for abelian Coulomb branches, it holds on an analytic neighborhood (see \cite[Lemmas 2.4--2.5]{Proudfoot:2007} and \cite[Theorem 1.4(iv)]{Mayrand:2018}). We will see below that, as a metric statement, it only holds on the tangent cone.}.

Physically \cite{Bourget:2019aer,Grimminger:2020dmg}, the leaves are the phases of the gauge theory: the IR theories of vacua belonging to different leaves contain different massless fields. As one moves from one leaf to another, the theory undergoes a phase transition. At a point $p\in \cL \subset \cM_C$, the IR theory contains an interacting theory $\sT_p^{\perp}$ and a collection of free decoupled twisted hypermultiplets (the IR limit of decoupled free vector multiplets). When moving from one leaf to a larger one, some hypermultiplets become massive and some vector multiplets decouple from $\sT_p^{\perp}$. Therefore, the remaining interacting theory parametrizes the directions transverse to the leaf $\cL$, i.e. the transverse slice: 
\begin{equation}\label{eq:slice_is_tangent_CB}
\cS \simeq \cM_C(\sT_p^{\perp})
\end{equation}

The foliation of $\cM_C$ into symplectic leaves is often stated in the language of complex algebraic geometry, after choosing a complex structure. Indeed, this is where the theory of singular manifolds is best understood. However, none of the results actually depend on the choice of complex structure. Only in the next subsection do we work in a fixed complex structure, to deal with the condition that leaves are Poisson subvarieties.

We will then go back to the study of the Coulomb branch metric and derive \eqref{eq:leaf_slice_splitting} and \eqref{eq:slice_is_tangent_CB} directly.

\subsection{Symplectic leaves and the Poisson structure}
\label{sec:minimal_leaf}

Fix a complex structure, say $I_3$, and combine the other two to form a holomorphic symplectic form $\Omega_{\bC} = \omega_1 + i\omega_2$. On the smooth locus, the Poisson tensor $P$ is the inverse of $\Omega_\bC$. It extends to the full Coulomb branch $\cM_C$ and is used to equip the algebra $\bC[\cM_C]$ with a Poisson bracket\footnote{The Poisson bracket and Poisson tensor are related by $\{f,g\} = \langle P,\dd f\wedge \dd g\rangle$, for $f,g\in \bC[\cM_C]$.}. As a map $T^*\cM_C\to T \cM_C$, its range is spanned by Hamiltonian vector fields. Requiring that the closure of symplectic leaves $\overline{\cL}$ be Poisson subvarieties means that Hamiltonian vector fields at a point $p\in\cL$ are tangent to $\cL$. If this were not the case, one could follow a Hamiltonian flow and move away from the leaf. No phase transition would occur, so different leaves would correspond to the same phase of the gauge theory.

Using the splitting \eqref{eq:leaf_slice_splitting}, one can see that this condition is equivalent to the condition that the Poisson tensor of the transverse slice $\cS$ vanishes at the origin $o$. Equivalently, the origin $\{o \}$ is a symplectic leaf of $\cS$.

With \eqref{eq:leaf_slice_splitting} in mind, it will be useful to have a criterion for when the origin of a Coulomb branch is a symplectic leaf. Physically, this occurs when the IR theory at $o$ contains only an interacting theory: no massless multiplet decouples along the RG flow. In the terminology of \cite{Gaiotto:2008ak}, this is a \emph{good} theory. 

We can use the mirror description from Section~\ref{sec:mirror} to get a practical criterion distinguishing good and ugly theories. The Coulomb branch of our theory $\sT = (G,\rho)$ is the Higgs branch of its mirror $\sT^!= (G^!,\rho^!)$. With the masses in $\sT$ set to zero, we have:
\begin{equation}
\cM_C(\sT) = \bC^{2N} {\ssslash}_0 \, G^!
\end{equation}

Alternatively, it is the GIT quotient of the level set $\mu^{-1}_{\bC}(\{0\})$ by the complexified group $G_\bC^!$. If we grade the ring of polynomial functions on $\bC^{2N}$ by giving linear functions degree $1$, we see that the Poisson bracket and the moment map are homogeneous of  degree $-2$  and $2$ respectively. Applying the GIT quotient construction, we see that the ring $\bC\qty[ \cM_H(\sT^!)]=\bC\qty[ \cM_C(\sT)]$ is graded, the Poisson bracket has degree $-2$ and every function of positive degree vanishes at the origin. 

The Poisson tensor at the origin is non-vanishing if, and only if, there are  two homogeneous functions $f,g \in  \bC\qty[ \cM_C(\sT)]$ that vanish at $o$ and such that their Poisson bracket $\{ f,g\}$ does not vanish at $o$. This forces  $f$ and $g$ to be of degree $1$, and therefore to be linear functions on $\bC^{2N}$ invariant under $G^!$. Using the cokernel construction \eqref{eq:cokernel_construction} of $G^!$, we see that such invariant linear functions exist if, and only if, there are elements $e_{(i)}$ of the canonical basis of $\bZ^N$ that belong to the image of $\rho_*$. Indeed, $G^!$ is the Pontryagin dual of $\coker(\rho_*)$ and the character defining its action on the $i$-th hypermultiplet is evaluation at $[e_{(i)}]$. Thus, the $i$-th hypermultiplet is uncharged if and only if $[e_{(i)}]= 0$ in $\coker(\rho_*)$. We define:
\begin{equation}
B(\sT) = \{ i \in \{ 1,\ldots,N\} \, |\, e_{(i)} \in \Im(\rho_*)\}
\end{equation}
and we have the criterion
\begin{equation}\label{eq:good_criterion}
\sT \text{ is good }\quad \Longleftrightarrow \quad B(\sT)=\emptyset
\end{equation}

If $\Ker(Q) = 0$, then $\Delta(m)  =\frac 12\sum_i |Q^i(m)|\geq \frac12$ for $m\neq 0$ with equality iff $Q^i(m)=\pm\delta_{ij}$, i.e. iff $Q(m)=\pm e_{(j)}$ for some $j$. Thus \eqref{eq:good_criterion} is equivalent to the criterion from \cite{Gaiotto:2008ak}.

For an ugly theory, the mirror description shows that the Coulomb branch factorizes as: 
\begin{equation}
\cM_C(\sT) \simeq \bH^{b} \times \cM_C(\sT^{\mathrm{core}})
\end{equation}
where $b = \# B(\sT)$ and $\sT^{\mathrm{core}}$ is the theory obtained by removing the $b$ copies of $\operatorname{SQED}_1$ which decouple in the IR. One can check that both theories have the same mirror gauge group $G^!$, so in the mirror, we are just removing the $b$ hypermultiplets which are not charged under $G^!$. We will see below that $\sT^\mathrm{core}$ is good.

We summarize the possible IR behaviors in Table \ref{tab:IR}.

\begin{table}[h]
\centering
\renewcommand{\arraystretch}{1.5}
\begin{tabular}{lll} \hline 
& condition on the charge matrix $Q$ & Coulomb branch \\\hline\hline 
IR free & $Q$ invertible ($r=N,\det Q=\pm 1$) & $\cM_C = \bH^r$ \\
ugly  & $e_{(i)}  \in \Im(Q)$ for some $i$ &\hspace*{-10pt}\renewcommand{\arraystretch}{.75}\begin{tabular}{l}
$\cM_C = \bH^b \times \cM_C'$ \\
 $\mathcal L_{\min} = \bH^b $ \end{tabular}\\
good  &$e_{(i)}  \notin \Im(Q)$ for all $i$ &  $\mathcal L_{\min} = \{o\} $ \\ \hline
\end{tabular}
\caption{IR behaviors of abelian 3d $\mathcal N=4$ gauge theories. As in the rest of the paper, we assume that all hypermultiplets are charged under part of the gauge group and that for every vector multiplet there is some hypermultiplet charged under it. A change of basis shows that the IR free case is simply $r$ copies of the $\text{SQED}_1\leftrightarrow \text{free hyper}$ duality.}
\label{tab:IR}
\end{table}

\subsection{Flats, or the combinatorics of massless hypers}
\label{sec:flats}

The first step toward identifying the symplectic leaves and slices is to study how and where hypermultiplets can become massless. This yields a finer stratification of the Coulomb branch, with strata indexed by \emph{flats}. In the context of hypertoric varieties, this was studied in \cite{Proudfoot:2007}. See also \cite{Bielawski:2000}. We recover their results using the metric and provide a physical interpretation. We also identify how the strata recombine into symplectic leaves.

Let $E= \{1,\ldots,N\}$ be the set of hypermultiplets\footnote{That this set is called $E$ is a foreshadowing of the case of quiver gauge theories, where it is the set of edges of the quiver.}. A subset of hypermultiplets $S\subset E$ is massless on the locus:
\begin{align}
X_S &=  \left\{ \vec x\in \fg \otimes \bR^3 \, \middle|\,  Q^i(\vec x) =0, \forall i \in S  \right\} = \fg_S \otimes \bR^3 \, ,\\
\fg_S & = \bigcap_{i\in S} \Ker Q^i \label{eq:gs}
\end{align}	
$\fg_S$ is the Lie algebra of the connected subgroup $G_S$ of $G$ which is not coupled to the hypermultiplets in $S$. Let $r_S$ be its rank.  We can turn on a VEV in $X_S$ without making the hypers in $S$ massive. 

However, there is not a one-to-one correspondence between the subsets $S\subset E$ and the subspaces $X_S \subset \fg \otimes \bR^3$. Indeed, on $X_S$, the set of massless hypers is:
\begin{equation}
\overline{S} = \left\{ i \in E \, \middle|\,  Q^i(\fg_S) = 0 \right\} \, .
\end{equation}
It is easy to see that $X_{\overline{S}} = X_S$ and $\fg_{\overline{S}} = \fg_S$, so that $S\mapsto \overline{S}$ is a closure operator. Therefore, there is a one-to-one correspondence between the subspaces $X_S$ and the subsets $S\subset E$ which satisfy $\overline{S}= S$. These objects are called \emph{flats}\footnote{This terminology comes from the theory of matroids, see \cite{Proudfoot:2006}.}. 

We can partition the points of  $\fg \otimes \bR^3$ according to which hypermultiplets are massless. Let 
\begin{equation}
X_S^\circ = \left\{ \vec x \in \fg \otimes \bR^3 \,\middle|\, Q^i(\vec x) = 0\Leftrightarrow i\in S\right\} \, .
\end{equation}
It is a dense open subspace of $X_S$ and
\begin{equation}\label{eq:strata}
\fg \otimes \bR^3 = \bigsqcup_{S \in \{\mathrm{flats}\}} X_S^{\circ} \, .
\end{equation}

The hyperkähler moment map of the topological symmetry $\mathcal I$ is a projection $\pi: \cM_C \to \fg \otimes \bR^3$. Pulling back \eqref{eq:strata}, we get a stratification of $\cM_C$. However, it is typically strictly finer than the stratification into symplectic leaves. This is because the closures $\pi^{-1}(X_S)$ are not necessarily Poisson.

As we will show explicitly in the next subsection, the transverse geometry to a flat $X_S$ is the Coulomb branch of the low-energy theory at a point of $X^\circ_S$. At such a vacuum, the hypermultiplets not in $S$ are massive and do not appear in the IR effective theory. The vector multiplets in $\mathfrak g_S$ do not couple to the remaining massless hypers and therefore also drop out. The effective theory is therefore 
\begin{equation}
\sT^{\perp}_S = (G/G_S,\rho^\perp_S) \, ,
\end{equation}
 where $\rho^\perp_S$ is the map induced on the quotient by $\proj^S\circ \rho$ and $\proj^S: \rU(1)^N\to \rU(1)^S$ is the natural projection.

We can associate another theory $\sT^{\parallel}_S$ to the flat $S$, roughly speaking the complement to $\sT^{\perp}_S$. We will show that $\pi^{-1}(X_S)$ is isometric to the Coulomb branch of $\sT^{\parallel}_S$. Its gauge group is $G_S$ and it contains the hypers not in $S$: 
\begin{equation}
\sT^{\parallel}_S = (G_S, \rho_S^\parallel)\, , \qquad  \rho_S^\parallel=\proj^{E- S}\circ\rho |_{G_S}\, .
\end{equation}

Note that for both theories, the gauge group is a torus, its action on the hypermultiplets has a finite kernel and there are no neutral hypers. For $\sT_S^\parallel$, this relies on the fact that $\overline{S}=S$. The respective lattices of cocharacters are 
\begin{equation}
\begin{split}
\Lambda_{G/G_S} = \Lambda_G / \Lambda_{G_S} \,; \\
\Lambda_{G_S} = \Ker Q_S \subset \Lambda_G \,.
\end{split}
\end{equation}

\subsection{Induced metrics on strata and transverse slices}
\label{sec:induced_metrics}

Fix a flat $S$ and a point $p_0 \in \pi^{-1}(X_S^\circ)$. Let us show:
\begin{enumerate}[(i)]
\item The stratum $\pi^{-1}(X_S^\circ)$ is a smooth submanifold of $\cM_C$, a torus fibration over $X_S^\circ$ with fiber $G_S^\vee$, and its induced metric is the Coulomb branch metric of the parallel theory $\sT^\parallel_S$.
\item The tangent cone of $\cM_C$ at $p_0$ is $\mathbb H^{r_S} \times \cM_C(\sT_S^{\perp})$.
\end{enumerate}
In the algebro-geometric setting, these are Proposition 2.1 and Lemmas 2.4 and 2.5 in  \cite{Proudfoot:2007}.

First, let us find appropriate coordinates. We start by picking a splitting $\Lambda_G \simeq \Lambda_{G_S} \oplus \Lambda_{G/G_S}$. Such a splitting exists, but is not canonical\footnote{The inclusion $\Lambda_{G_S}\hookrightarrow \Lambda_G$ is canonical, but not $\Lambda_{G/G_S}\hookrightarrow \Lambda_G$.}. There is an induced splitting of the character lattice $\Lambda^*_G \simeq \Lambda^*_{G_S} \oplus \Lambda^*_{G/G_S}$. Accordingly, we can choose coordinates by splitting 
\begin{gather}
\vec x= \vec y + \vec z , \qquad( \vec y \in \fg_S \otimes \bR^3, \,\, \vec z\in \fg/\fg_S \otimes \bR^3)\\
\psi = \psi_\parallel + \psi_{\perp}, \qquad ( \psi_\parallel \in \fg_S^*/ 2\pi\Lambda_{G_S}^* ,\,\, \psi_\perp \in (\fg/\fg_S)^* /2\pi \Lambda_{G/G_S}^*)
\end{gather}
$\vec y$  (resp. $\vec z$)  are  the coordinates along (resp. transverse to) $X_S$. $\psi = \psi_\parallel + \psi_{\perp}$ is the corresponding splitting of the dual photons. $\vec z$ and $\psi_{\parallel}$ are canonical. $\vec y$ and $\psi_{\perp}$ depend on the splitting, and parametrize respectively the base $X_S$ of the stratum and the collapsing torus. 

In these coordinates, the matrix \eqref{eq:Cb_metric_matrix} can be written in blocks:
\begin{equation}
\Phi = \begin{pmatrix}
A(\vec x) & C(\vec x) \\
C^T(\vec x) & D(\vec x) + H(\vec z)
\end{pmatrix}
\end{equation}
where $H$ contains the contribution of the hypermultiplets in $S$ and $A,C,D$ those of the hypermultiplets not in $S$. Only $C$ and $D$ depend on the choice of a splitting. Looking closely at Equation \eqref{eq:Cb_metric_matrix}, we see that $H(\vec z)$ is the matrix for the transverse theory $\sT_S^\perp$, while, at $\vec z = 0$, $A(\vec y)$ is the matrix for the parallel theory $\sT^\parallel_S$.

Near the point $ \pi(p_0) = \vec x_0 = \vec y_0 \in X_S^\circ$, $A,C,D$ are smooth. On the other hand, $H$ is homogeneous of degree $-1$ in $\vec z$ so it diverges at $\vec y_0$. One can compute the inverse of $\Phi$ and take the limit $\vec z \to 0$ to find 
\begin{equation}
\Phi^{-1} \underset{\vec z \to 0}{=} \begin{pmatrix}
A^{-1} (\vec y) & 0 \\ 0 & 0 
\end{pmatrix} + \mathcal{O}(\vec z)
\end{equation}
On $X_S^\circ$, the circles parametrized by $\psi_\perp$ shrink to zero size. Only the circles parametrized by $\psi_\parallel$ maintain a finite radius. The connection $\Theta_\parallel=\dd\psi_\parallel + \vec \Omega_{\parallel\parallel} \cdot \dd \vec y$ only contains contributions from hypermultiplets $i\notin S$, and it is the connection appearing in the Coulomb branch metric of $\sT_S^\parallel$.  This is enough to show that $\pi^{-1}(X_S^\circ)$ is isometric to an open dense subset of the Coulomb branch $\cM_C (\sT_S^\parallel)$ of the parallel theory.

Now, consider the subspace $\vec x = \vec y_0 + \epsilon \vec z, \psi = \psi_{\parallel,0} +  \psi_{\perp}$ parametrized  by $(\vec z,\psi_\perp)$. Formally, this gives us a map $\iota_\epsilon$ from the dense open subset of the Coulomb branch of the transverse theory $\cM_C(\sT^\perp_S)$ to the Coulomb branch $\cM_C(\sT)$ of the full theory.  As 
\begin{equation}
\frac{1}{\epsilon} \begin{pmatrix}
0 & \epsilon
\end{pmatrix}\Phi\begin{pmatrix}
0 \\  \epsilon
\end{pmatrix} \underset{\epsilon \to 0}\to H(\vec z)\, ,\qquad
\frac{1}{\epsilon} \begin{pmatrix}
0 & 1
\end{pmatrix}\Phi^{-1}\begin{pmatrix}
0 \\  1
\end{pmatrix} \underset{\epsilon \to 0}\to H^{-1}(\vec z)\, ,
\end{equation}
we see we can rescale and pull back the metric so that in the limit $\epsilon \to 0$ 
\begin{equation}\label{eq:resc_pb_metric}
\begin{split}
\frac{1}{\epsilon}\iota_\epsilon^* \dd s^2_{\cM_C(\sT) } = \frac{1}{\epsilon}\Big[&
H_{\alpha\beta}(\epsilon \vec z)  \epsilon^2 \dd \vec z^\alpha \dd \vec z^\beta + \\
& \frac{1}{4\pi^2}(H(\epsilon \vec z)^{-1})^{\alpha\beta} (\dd \psi_{\perp,\alpha} + \vec\Omega_{\alpha \gamma}(\epsilon \vec z) \cdot \epsilon \dd \vec z^\gamma) (\dd \psi_{\perp,\beta} + \vec\Omega_{\beta \delta}(\epsilon \vec z) \cdot  \epsilon \dd \vec z^\delta) \Big] + \mathcal O(\epsilon)
\end{split}
\end{equation}

In the connection $\vec\Omega$ (given by \eqref{eq:Cb_connection}), the massive terms $i\notin S$ are smooth, while the terms $i\in S$ are homogeneous of degree $-1$. In \eqref{eq:resc_pb_metric}, they yield terms of order $\mathcal O(\epsilon)$ and $\mathcal O(1)$ respectively. In the limit, we therefore recover a Coulomb branch metric
\begin{equation}
\frac{1}{\epsilon}\iota_\epsilon^* \dd s^2_{\cM_C(\sT) }\underset{\epsilon \to 0}{\to} \dd s^2_{\cM_C(\sT^{\perp}_S)}\,  ,
\end{equation}
and the tangent cone to the transverse slice to $\pi^{-1}(X_S^{\circ})$ is isometric to $\cM_C(\sT^{\perp}_S)$.

To get the full tangent cone, we consider $\vec x = \vec y_0 + \sqrt{\epsilon}\vec y + \epsilon \vec z, \psi = \psi_{\parallel,0} +\sqrt{\epsilon}\psi_{\parallel} +  \psi_{\perp}$ as a map from a dense open subset of $\mathbb H^{r_S} \times \cM_C(\sT^\perp_S)$ to $\cM_C(\sT)$. The rescaled pulled-back metric converges to 
\begin{equation}
\frac{1}{\epsilon} \iota_\epsilon^* \dd s^2_{\cM_C(\sT)} \underset{\epsilon \to 0}\to \dd \vec y \cdot (A(p_0) \dd \vec y)+ \frac{1}{4\pi^2} \dd \psi_{\parallel} A^{-1}(p_0) \dd \psi_{\parallel} + \dd s^2_{\cM_C(\sT^{\perp}_S)}
\end{equation}
The first two terms define a flat metric on $\mathbb H^{r_S}$.

Note that we recover the splitting \eqref{eq:leaf_slice_splitting} only in the limit $\epsilon \to 0$. As a metric statement, the factorization holds for the tangent cone, but not for any neighborhood of $p_0$. Complex analytically, it holds for the germ and on a neighborhood of $p_0$ \cite[Lemmas 2.4--2.5]{Proudfoot:2007}. Our calculation identifies the expected metric tangent cone $\bH^{r_S}\times\cM_C(\sT_S^\perp)$ by convergence of the
rescaled metric on its dense smooth locus. A fully rigorous proof of convergence of the completed metric spaces would additionally require uniform estimates near the collapsing torus fibers, which we do not pursue here.

\subsection{The Hasse diagram of symplectic leaves}
\label{sec:Hasse_diagram}

We can now put all the pieces together and compute the Hasse diagram. Starting with any flat $S$, we identify which fields, decoupled in the IR theory, are nonetheless present in the transverse theory $\sT^\perp_S$. We then change flat to find one where all decoupled fields are moved to the parallel theory $\sT_S^\parallel$. For this flat, the transverse theory is good and therefore the closure $\pi^{-1}(X_S)$ is Poisson: this is the closure of a symplectic leaf. Let us see how this works in detail.

Let $S$ be a flat and define: 
\begin{equation}
B_S = B(\rho_S^{\perp}) = \left\{ i \in S \,\middle|\, e_{(i)} \in \operatorname{Im}(\rho_S^{\perp})_*\right\}\,.
\end{equation}
This is the set of hypermultiplets which decouple from the effective theory in the IR. We remove them, and call what is left the core $\operatorname{c}(S) = S - B_S$ of $S$.

Going from $S$ to $\operatorname{c}(S)$, we have taken the $ \# B_S$ hypermultiplets which decouple from the IR theory $\sT_S^{\perp}$ and moved them to the parallel theory $\sT^\parallel_S$, together with the same number of vector multiplets.
To see this, note that for each $i\in B_S$ there exists  $m_{(i)}\in \Lambda_G$, unique modulo $\Lambda_{G_S}$, such that $(\rho^{\perp}_S)_*(m_{(i)})= e_{(i)}$. In terms of the charge matrix, this is $Q^j_a m_{(i)}^a = \delta^j_i$ for any $j\in S$. In particular, if $j\in \operatorname{c}(S)$, we have $Q^j_a m_{(i)}^a = 0$. This means that $m_{(i)}$ belongs to $\Lambda_{G_{c(S)}}$, the cocharacter lattice of the parallel theory $\sT^\parallel_{\operatorname{c}(S)}$. We also see that the $(Q^i)_{i \in B_S}$ are linearly independent modulo $W_{\operatorname{c}(S)} = \operatorname{Span}(Q^i)_{i\in \operatorname{c}(S)} \subset \fg^*$. Therefore $ \dim(W_S)=\dim(W_{\operatorname{c}(S)}) + \# B_S $ and
\begin{equation}
\rk(\fg_{\operatorname{c}(S)}) = \rk(\fg_S) + \# B_S \, .
\end{equation}

To show that $\operatorname{c}(S)$ is a flat, we take a hypermultiplet $j\notin \operatorname{c}(S)$ and show that its charge $Q^j$ does not belong to $W_{\operatorname{c}(S)}$. If $j\notin S$, then $Q^j \notin W_S\supset W_{\operatorname{c}(S)}$, as $S$ is a flat. If $j\in B_S$, then $m_{(j)}$ is an element of $\Lambda_{G_{c(S)}}\subset \fg_{\mathrm{c}(S)}$ with $Q^j(m_{(j)})\neq 0$, so $Q^j\notin W_{\mathrm{c}(S)}$. Thus $\operatorname{c}(S)$ is a flat.

This process stops in one step, as $B_{\mathrm{c}(S)} = \emptyset$. Indeed, if $i\in B_{\mathrm{c}(S)} \subset \mathrm{c}(S)$, there is $m \in \Lambda_G$ such that $Q^j_a m^a = \delta^j_i$ for any $j\in \operatorname{c}(S)$, then $m'=  m- \sum_{j\in B_S} Q^j(m) m_{(j)}$ satisfies $Q^j_a (m')^a = \delta^j_i$ for any $j\in S$. Hence $i \in B_S$, which is a contradiction.

There is a one-to-one correspondence between symplectic leaves and  flats $F$ satisfying $\operatorname{c}(F) = F$. If $F$ is such a flat, the corresponding leaf is:
\begin{equation}
\mathcal L_F = \bigcup_{\begin{smallmatrix} S\, \mathrm{flat} \\ \operatorname{c}(S) = F\end{smallmatrix}} \pi^{-1}(X_S^{\circ})
\end{equation}

To see that $\mathcal L_F$ is a single leaf, fix a flat $S$ with core $F=\operatorname{c}(S)$. The hypermultiplets of $B_S$ are exactly the copies of $\mathrm{SQED}_1$ hidden in $\sT^\perp_S$, and removing them as in Section~\ref{sec:minimal_leaf} gives $(\sT^\perp_S)^{\rm core}=\sT^\perp_{F}$. Indeed, the cocharacters $m_{(i)}$, $i\in B_S$, span $\Lambda_{G_F}/\Lambda_{G_S}$. Therefore
\begin{equation}
\cM_C(\sT^\perp_S)\simeq\bH^{\#B_S}\times\cM_C(\sT^\perp_F)\,,
\end{equation}
and by Section~\ref{sec:induced_metrics}, the tangent cone of $\cM_C$ at any point of $\pi^{-1}(X_S^\circ)$ is $\bH^{r_S+\#B_S}\times\cM_C(\sT^\perp_F)=\bH^{r_F}\times\cM_C(\sT^\perp_F)$. It depends on $S$ only through its core: all the strata with the same core look the same in the transverse directions, and the extra $\bH^{\#B_S}$ is tangent to the leaf. Since $\sT^\perp_F$ is good, the Poisson tensor of the slice vanishes along $\mathcal L_F$ (Section~\ref{sec:minimal_leaf}), so $\mathcal L_F$ is the leaf through any of its points. 

More precisely, we use the Poisson structure of Appendix~\ref{app:complex_structures}. Since $B_F=\emptyset$, $\pi^{-1}(X_F)$ is a Poisson subvariety of $\cM_C$, isomorphic as a Poisson variety to $\cM_C(\sT^\parallel_F)$. The Hamiltonian flows of $\cM_C$ preserve it and act on it as those of $\cM_C(\sT^\parallel_F)$. The latter is symplectic on its regular locus, which is connected since $\cM_C(\sT^\parallel_F)$ is irreducible. Since Hamiltonian flows also preserve the singular locus, the regular locus of $\pi^{-1}(X_F)$ is a single symplectic leaf of $\cM_C$. It coincides with $\mathcal L_F$. Indeed, a point of $\pi^{-1}(X_S^\circ)$, with $S\supseteq F$, is a regular point of $\cM_C(\sT^\parallel_F)$ iff the transverse theory of $\sT^\parallel_F$ there, with gauge group $G_F/G_S$ and hypermultiplets $S\setminus F$, is IR free. If $\operatorname{c}(S)=F$, this holds because the $m_{(i)}$, $i\in B_S=S\setminus F$, form a basis of $\Lambda_{G_F}/\Lambda_{G_S}$ dual to these charges. Conversely, if it is IR free, every $i\in S\setminus F$ belongs to $B_S$, and no $i\in F$ does since $B_F=\emptyset$; hence $\operatorname{c}(S)=F$.

Physically, all the vacua in $\mathcal L_F$ flow to the same interacting SCFT $\sT^\perp_F$, and differ only by free twisted hypermultiplets.

These leaves have the following properties:
\begin{enumerate}[(i)]
	\item $\mathcal L_F$ has quaternionic dimension $r_F$.
	\item They are ordered by reverse inclusion of $F$: 
	\begin{equation}
	\overline{\mathcal L_F} \subset \overline{\mathcal L_{F'}} \Longleftrightarrow F\supset F'
	\end{equation}
	\item The closure $\overline{\mathcal L_F}$ is isometric to the Coulomb branch $\cM_C(\sT^\parallel_F)$.
	\item The tangent cone to the transverse slice to $\mathcal L_F$ in $\cM_C$ is the Coulomb branch $\cM_C(\sT^{\perp}_F)$.
\end{enumerate}

This gives a practical way to compute the Hasse diagram of symplectic leaves, involving only the linear algebra of the charge matrix $Q$ over the integers:
\begin{enumerate}
	\item Identify the flats $S$: for each subset $S\subset E$ of hypermultiplets, compute its closure $\overline{S}$. The set of closures is precisely the set of flats.  
	\item For each flat $S$, compute $B_S$ using integer linear algebra. The leaves correspond to the flats with $B_S = \emptyset$.
\end{enumerate}

Note that this algorithm works even for ugly theories. In this case, the origin of the Coulomb branch, corresponding to the flat $S=E$, is not a leaf. Instead, it belongs to the minimal leaf $\cL_{\min} \simeq \mathbb H^{\#B_E}$, corresponding to $\operatorname{c}(E)$.

This algorithm is equivalent to the one detailed in \cite{Grimminger:2025fgj}. We obtain it in a more direct way, and provide a proof of it at the level of the metric. For general gauge groups, the leaves are described in terms of flats and transverse Coulomb branches in \cite{Webster:2026}.

\paragraph{Example.} Consider $G=\rU(1)^3$ with $N=5$ hypermultiplets and charge matrix
\begin{equation}
Q=\begin{pmatrix} 2&0&2\\0&2&2\\1&1&2\\1&-1&0\\1&1&1\end{pmatrix}.
\end{equation}
No column of $Q$ is a unit vector, yet the theory is ugly: $m=(1,1,-1)$ satisfies $Qm=e_{(5)}$, so $B(\sT)=\{5\}$. In the basis $f_1=(0,-1,1)$, $f_2=(-1,0,1)$, $f_3=m$ of $\Lambda_G$, the charge matrix becomes block diagonal
\begin{equation}
Q = \left(\begin{array}{c|c} Q^{\mathrm{core}} & 0  \\\hline 0 & 1\end{array}\right) \, ,\qquad Q^{\mathrm{core}}=\begin{pmatrix}2&0\\0&2\\1&1\\1&-1\end{pmatrix},
\end{equation}
so the theory factorizes as  $\sT=\mathrm{SQED}_1\times\sT^{\rm core}$. The theory has $12$ flats. The algorithm gives four leaves, corresponding to the flats $\emptyset$, $\{1\}$, $\{2\}$ and $\{1,2,3,4\}$, of quaternionic dimensions $3,2,2,1$:
\begin{itemize}
\item for $S=\{1\}$ (resp.\ $\{2\}$), $\sT^\perp_S$ is $\rU(1)$ with one hypermultiplet of charge $2$, which is good: the slice to the leaf is $A_1=\bC^2/\bZ_2$;
\item for $S=\{3\}$ or $\{4\}$, $\sT^\perp_S=\mathrm{SQED}_1$ is ugly, $\operatorname{c}(S)=\emptyset$: these strata belong to the top leaf;
\item $\operatorname{c}(E)=\{1,2,3,4\}$ and the minimal leaf is $\bH$, the Coulomb branch of the decoupled $\mathrm{SQED}_1$;
\item $\overline{\mathcal L_{\{1\}}}=\cM_C(\sT^\parallel_{\{1\}})\simeq\bH\times\bC^2/\bZ_4$: in $\sT^{\rm core}$, $G_{\{1\}}$ is the $\rU(1)$ with cocharacter $(0,1)$, acting on hypermultiplets $2,3,4$ with charges $2,1,-1$. The slice from the minimal leaf to $\overline{\mathcal L_{\{1\}}}$ is therefore $A_3$, and the same holds for $\{2\}$ (charges $2,1,1$).
\end{itemize}
The Hasse diagram is the diamond
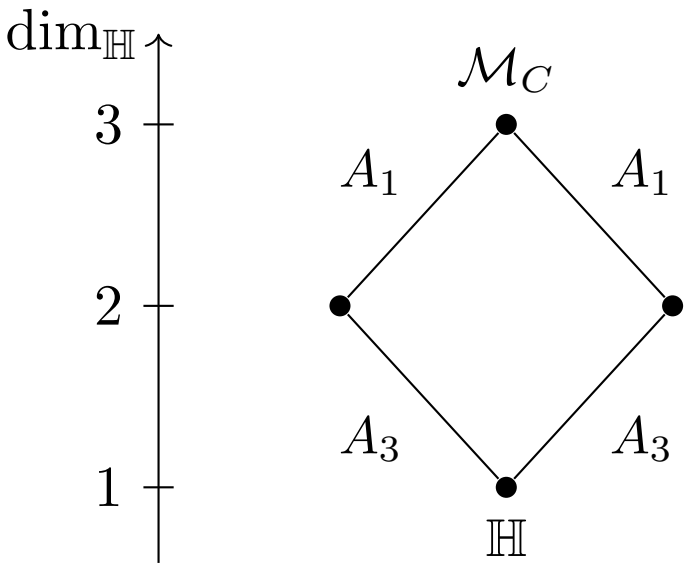
\begin{center}
\begin{tikzpicture}[dot/.style={circle,fill,inner sep=1.4pt}]
\node[dot,label=below:{\small $\bH$}] (b) at (0,0) {};
\node[dot] (l) at (-1.1,1.2) {};
\node[dot] (r) at (1.1,1.2) {};
\node[dot,label=above:{\small $\cM_C$}] (t) at (0,2.4) {};
\draw (b) -- node[below left,font=\small] {$A_3$} (l);
\draw (b) -- node[below right,font=\small] {$A_3$} (r);
\draw (l) -- node[above left,font=\small] {$A_1$} (t);
\draw (r) -- node[above right,font=\small] {$A_1$} (t);
\draw[->] (-2.3,-.5) -- node[pos=1,left] {$\dim_\bH$} (-2.3,3);
\foreach \n/\mylabel in {0/$1$,1.2/$2$,2.4/$3$}
	\draw (-2.4,\n) -- node[pos=0,left] {\mylabel} (-2.2,\n);
\end{tikzpicture}
\end{center}
The theory also has an electric 1-form symmetry $\cE=\bZ_2$, generated by $(-1,-1,1)\in\rU(1)^3$.

\subsection{Quiver gauge theories}

We now turn to quiver gauge theories. This is a subset of gauge theories, for which the representation theoretic data $(G,\rho)$ is built from a combinatorial object: a quiver. Operations on the field theory or its moduli space can then be encoded in simple operations on the quiver. In particular, the Hasse diagram of symplectic leaves of the Coulomb branch can be computed combinatorially, by the \emph{decay and fission algorithm} \cite{Bourget:2023dkj,Bourget:2024mgn} (see also \cite{Grimminger:2020dmg,Grimminger:2024doq,Bourget_2026}). Let us see how this works for abelian quiver gauge theories \cite{Bourget:2024asp}.

\paragraph{Abelian quiver gauge theories.} In the following, we consider unframed unitary quivers, possibly with non-simply laced edges. To get an abelian gauge theory, we set the ranks of all nodes to $1$. In this case, loops would simply contribute neutral hypermultiplets, so we do not consider them. 

A quiver $\Gamma = (V,E)$ is a finite set $V$ of gauge nodes and a set $E$ of edges, attached to the nodes by source and target maps $s,t:E\rightrightarrows V$. Each edge $i\in E$ is also labeled by two integers $(\ell_i,-k_i)$, with $\ell_i,k_i\geq 1$.  We require the quiver to be symmetrizable \cite{Bourget:2024asp,Nakajima:2019olw}: there exists a family of non-zero integers $d=(d_a) \in \bZ^V$ such that $\ell_i d_{s(i)} = k_i d_{t(i)}$ for every edge $i \in E$. One can assume $d$ to be primitive, with positive entries.

Although this hypothesis is somewhat restrictive from the perspective of abelian 3d $\mathcal N=4$ gauge theories, it is motivated by applications to the \emph{magnetic quiver program} \cite{Cabrera:2019izd,Bourget:2023dkj}, in which three-dimensional Coulomb branches describe moduli spaces of higher-dimensional supersymmetric field theories. The decay and fission algorithm was originally developed in this context.

From this, we build a 3d $\mathcal N=4$ abelian gauge theory: each node carries a factor $\rU(1)$ and each edge a hypermultiplet. The source and target maps specify a matrix:
\begin{equation}
Q_\Gamma:\bZ^V\to \bZ^E \, , \qquad \tensor{(Q_\Gamma)}{^i_a} = \ell_i \delta_{a,s(i)} - k_i \delta_{a,t(i)}\, (\forall i\in E,a\in V)
\end{equation}
and correspondingly a map $\overline{\rho}_\Gamma: \rU(1)^V\to \rU(1)^E$.
Because of symmetrizability, this charge matrix will have a kernel, whose dimension is the number of connected components of $\Gamma$. To construct a theory that does not contain decoupled vector multiplets, we remove the connected part of the kernel of $Q_{\Gamma}$ from the gauge group: 
\begin{equation}
G_{\Gamma} = \prod_{V} \rU(1) / \Ker(\overline{\rho}_\Gamma)_0
\end{equation}
The gauge theory associated with the quiver $\Gamma$ is then $\sT_{\Gamma} = (G_{\Gamma},\rho_\Gamma)$ with $\rho_\Gamma$ the map induced by $\overline{\rho}_\Gamma$ on the quotient. Its lattice of magnetic charges is $\bZ^V / \Ker(Q_\Gamma)$, where $\Ker Q_\Gamma$ is generated by one primitive vector for each connected component of $\Gamma$. We write $\mathcal M_C(\Gamma)$ for the Coulomb branch of this theory. 

As we are only interested in the Coulomb branch and have set mass parameters to zero, there is no difference between $n$ hypermultiplets of charge $q$ and one hypermultiplet of charge $nq$. The Higgs branch, flavor $0$-form symmetry, electric $1$-form symmetry, mass deformations and mirror of the two theories will be different, but their Coulomb branches are identical. Therefore, the quiver data can be repackaged in an adjacency matrix $A:\bZ^V\to \bZ^V$ defined by\footnote{For this to work, we need all the edges between two nodes to carry parallel charges. This is enforced by symmetrizability.}:
\begin{equation}
A_{ab} = \sum_{\begin{smallmatrix}  s(i)=a\\t(i)=b\end{smallmatrix}} k_i + \sum_{\begin{smallmatrix} s(i)=b \\ t(i)=a\end{smallmatrix}} \ell_i
\end{equation}

As the quiver is symmetrizable, there is a diagonal matrix $D= \operatorname{diag}(d_a)$ with non-vanishing diagonal coefficients such that the product $AD$ is symmetric.

For simplicity, we assume that $\Gamma$ is connected. For a general disconnected quiver $\Gamma$, the theory $\sT_\Gamma$ (resp. the Coulomb branch $\cM_C(\Gamma)$) is the product of the theories $\sT_{\Gamma_k}$ (resp. the Coulomb branches $\cM_C(\sT_{\Gamma_k})$) of the connected components of $\Gamma$. With $\Gamma$ connected, the kernel of $Q_\Gamma$ is one-dimensional, generated by $d$ (with $d$ primitive).

\paragraph{Decay and fission.} 
The decay and fission algorithm computes the partially ordered set $\{\cL\}$ of symplectic leaves of $\cM_C(\Gamma)$ and, for any leaf $\cL$, identifies the transverse slice to $\cL$ in $\cM_C(\Gamma)$ as a product of Coulomb branches of quiver gauge theories. These quivers are obtained from $\Gamma$ by removing nodes and splitting it into several pieces, and are called \emph{fission products}.\footnote{A decay product is a fission product containing only one subset $V' \subset V$.}

A fission product is a family of subquivers $\Gamma_n = (V_n,E_n)$ where $E_n$ is the set of edges whose source and target lie in $V_n$ and the $V_n$ are pairwise disjoint.  Equivalently, the adjacency matrix of $\Gamma_n$ is the matrix obtained by extracting the rows and columns of $A$ corresponding to vertices in $V_n$. We require all the $\Gamma_n$ to be connected and contain at least one edge. The fission product is fully determined by the family $\lambda=  \{ V_n\}$.

Fission products form a partially ordered set. Let $\lambda = \{ V_n\}$ and $\lambda' = \{ V'_m\}$ be two fission products. We say that $\lambda \preceq \lambda'$ when for any $m$ there exists $n$ such that $V'_m \subset V_n$. The smallest fission product is $\lambda_{\min} = \{ V\}$, the largest is $\lambda_{\max} = \{\}$.

The decay and fission algorithm follows from the results of Section~\ref{sec:Hasse_diagram} and the following observations:
\begin{enumerate}[(i)]
	\item There is a one-to-one correspondence between flats $S$ of $\sT_\Gamma$ and fission products $\lambda = \{\Gamma_n\}$, compatible with the ordering.
	\item The transverse theory $\sT^\perp_S$ to a flat $S$ is the product of the quiver gauge theories $\sT_{\Gamma_n}$.
\end{enumerate}
To get the poset of symplectic leaves, what remains is then to find a practical way to determine which fission products $\{ \Gamma_n\}$ are good. This can be done directly using the techniques of Section~\ref{sec:minimal_leaf}, but we will explain below a quiver-based criterion.

Recall from Section~\ref{sec:flats} that flats are subsets $S$ of hypermultiplets such that the charge of a hypermultiplet $i$ vanishes on $\fg_S$ (defined in \eqref{eq:gs}) if and only if $i\in S$. 

In the quiver language, $S$ is a set of edges. Consider the graph $(V,S)$ and let $\{ V_n\}_{n=1,\ldots,k}$ be its connected components containing at least one edge and $V_0$ the set of nodes not connected to any edge in $S$. It is not hard to check that
\begin{equation}
\fg_S = \qty(\bR^{V_0} \oplus \bigoplus_n \bR\, \mathbf{1}_{V_n}d)/ \bR \,d
\end{equation}

where $\mathbf{1}_{V_n}$ is the indicator function of $V_n$. $\fg_S$ has dimension $\# V_0 + k-1$. The charge of an edge vanishes on $\fg_S$ if, and only if, its target and source nodes belong to the same $V_n$. Therefore $S$ is a flat if and only if it is the set of edges of a fission product $\lambda = \{V_n\}$.

The gauge Lie algebra of the transverse theory $\sT_S^\perp$ is 
\begin{equation}
\fg/\fg_S = \frac{\bR^{V} / \bR \, d}{(\bR^{V_0} \oplus \bigoplus_n \bR\, \mathbf{1}_{V_n}d)/ \bR \,d} = \bigoplus_n \bR^{V_n} / \bR \,  \mathbf{1}_{V_n} d \, ,
\end{equation}
and the cocharacter lattice is
\begin{equation}
\Lambda_{G/G_S}= \Lambda_G / \Lambda_{G_S} \simeq \bigoplus_n \bZ^{V_n} / \bZ d_n
\end{equation}
with $d_n$ primitive, collinear to $d\mathbf{1}_{V_n}$.

We can then see that $\sT_S^\perp$ is simply the product of the $\sT(\Gamma_n)$ quiver gauge theories, as the restriction $(Q_\Gamma)|_{\bZ^{V_n}}^{\bZ^{E_n}}$ is simply $Q_{\Gamma_n}$. Note that for this to work, one should rescale $\mathbf{1}_{V_n} d$ so that it is primitive.

By \eqref{eq:good_criterion}, $\sT_\Gamma$ is ugly iff $e_{(i)}\in\Im Q_\Gamma$ for some edge $i$. Equivalently, some bare monopole has dimension $\frac12$, where \cite{Gaiotto:2008ak,Cremonesi:2013lqa}
\begin{equation}
\Delta(m)=\frac12\sum_{i\in E}\big|\ell_i m_{s(i)}-k_i m_{t(i)}\big|\,,\qquad m\in\bZ^V.
\end{equation}
Solving $Q_\Gamma m=e_{(i)}$ edge by edge gives a combinatorial criterion. If $\Gamma\setminus\{i\}$ is connected, the equations for $j\neq i$ force $m\propto d$, hence $Q^i(m)=0$: there is no solution. If $i$ is a bridge\footnote{In graph theory, a bridge is an edge whose deletion increases the graph's number of connected components.}, let $\Gamma_1\ni s(i)$ and $\Gamma_2\ni t(i)$ be the two components of $\Gamma\setminus\{i\}$, and $d^{(1)},d^{(2)}$ the primitive vectors proportional to $d|_{\Gamma_1}$ and $d|_{\Gamma_2}$. Then $m=a\,d^{(1)}+b\,d^{(2)}$ with $a,b\in\bZ$, and $Q^i(m)=a\,\ell_id^{(1)}_{s(i)}-b\,k_id^{(2)}_{t(i)}$. Hence
\begin{equation}\label{eq:bridge_condition}
\sT_\Gamma\ \text{is good}\iff\gcd\big(\ell_i\,d^{(1)}_{s(i)},\,k_i\,d^{(2)}_{t(i)}\big)\neq1\ \text{ for every bridge } i.
\end{equation}

This condition does not change if we merge edges: if two nodes $a,b$ are connected by $K\geq 2$ edges, with parallel charges as per the symmetrizability condition, then these edges are not bridges. If we merge them into a single edge, it could be a bridge, but the GCD in \eqref{eq:bridge_condition} is not one, so this bridge will not prevent the quiver from being good.

For simply-laced quivers ($\ell_i=k_i=d_a=1$), $\Gamma$ is good iff it has no bridge, i.e.\ iff it is 2-edge-connected. This is stronger than the node-by-node goodness condition $N_f \geq 2 N_c$ \cite[Sec.~2.4.3]{Gaiotto:2008ak} : in the quiver containing two triangles joined by one edge, all nodes have degree $\geq2$, but it is ugly, with Coulomb branch $\bH\times \overline{\mathcal O}_{\min}(\mathfrak{sl}_3)\times \overline{\mathcal O}_{\min}(\mathfrak{sl}_3)$. Together with the decay and fission description of flats, the leaves of $\cM_C(\Gamma)$ are the fission products all of whose pieces $\Gamma_n$ are good. 

\paragraph{Quiver contraction.} 

The decay and fission algorithm computes the Hasse diagram and the geometry of transverse slices $\cS_{\cL/\cM_C}$ to a leaf $\cL$ inside the full Coulomb branch. Another algorithm, called quiver contraction (or quiver subtraction) \cite{Cabrera:2018ann}, computes the geometry of the leaves themselves. By combining the two algorithms, one can compute the geometry of an arbitrary slice $\cS_{\cL/\overline{\cL'}}$, transverse to a leaf $\cL$ inside the closure of a larger leaf $\cL'$.

We can also give a proof of quiver subtraction for abelian quiver gauge theories, by showing that $\sT^\parallel_S$ is also a quiver gauge theory.

We consider a quiver gauge theory as before and fix a flat $S$, corresponding to a fission product $\lambda= \{ V_n\}$. We want to compute a quiver $\Gamma/\lambda$ such that $\sT^\parallel_S = \sT(\Gamma/\lambda)$.

Let $V_0=V\setminus\bigsqcup_nV_n$ be the set of nodes not in the fission product. Let $d_n$ be the primitive vector proportional to $d|_{V_n}$ and $g_n=\gcd(d|_{V_n})$, so that $d|_{V_n}=g_nd_n$. Define the \emph{contracted quiver} $\Gamma/\lambda$ as follows. Its nodes are $V'=V_0\sqcup\{v_1,\dots,v_k\}$, with one node $v_n$ for each $V_n$. Its edges are the edges of $\Gamma$ not in $S$, an endpoint in $V_n$ being moved to $v_n$, with labels
\begin{equation}
\ell'_i=\ell_i\,(d_n)_{s(i)}\ \ \text{if } s(i)\in V_n\,,\qquad k'_i=k_i\,(d_n)_{t(i)}\ \ \text{if } t(i)\in V_n\,,
\end{equation}
and unchanged otherwise. It is symmetrizable with $d'=(d|_{V_0},g_1,\dots,g_k)$, since $\ell'_i\,d'_{v_n}=\ell_i\,d_{s(i)}$; there are no loops, because an edge with both ends in $V_n$ belongs to $S$. Then
\begin{equation}
\sT^\parallel_S=\sT_{\Gamma/\lambda}\,,
\end{equation}
including the global form. Indeed $\Lambda_{G_S}=\big(\bZ^{V_0}\oplus\bigoplus_n\bZ\,d_n\big)/\bZ d$, and the map $\bZ^{V'}\to\bZ^V$ sending $e_{v_n}$ to $d_n$ identifies it with $\bZ^{V'}/\bZ d'$. Under this identification, an edge $i\notin S$ has charge $Q^i(e_{v_n})=\ell_i(d_n)_{s(i)}$ if $s(i)\in V_n$ (and similarly at its target), which is its charge in $\Gamma/\lambda$. 

For simply-laced quivers, $d_n=\mathbf 1_{V_n}$ and $\Gamma/\lambda$ is obtained by contracting each $\Gamma_n$ to a point and deleting its internal edges. By property (iii) of Section~\ref{sec:Hasse_diagram}, $\overline{\mathcal L_\lambda}\simeq\cM_C(\Gamma/\lambda)$. This is the abelian version of quiver subtraction \cite{Cabrera:2018ann,Bourget:2019aer}: each slice quiver $\Gamma_n$ is removed and replaced by a single $\rU(1)$ node.

\paragraph{Example.} Consider the following quiver:
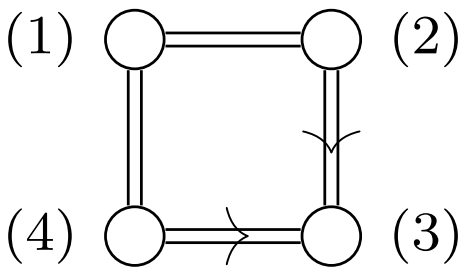
\begin{equation} \label{eq:example_quiver} \Gamma= 
\raisebox{-.4\height}{\scalebox{1.3}{
\begin{tikzpicture}
\node[gauge] (1) at (0,1) {};
\node[gauge] (2) at (1,1) {};
\node[gauge] (3) at (1,0) {};
\node[gauge] (4) at (0,0) {};
\draw[double distance=1.5pt,scaling nfold=2,decoration={markings, mark=at position 0.65 with {\arrow[scale=0.7]{>}}}, postaction={decorate}] (4) to (3);
\draw[double distance=1.5pt,scaling nfold=2,decoration={markings, mark=at position 0.65 with {\arrow[scale=0.7]{>}}}, postaction={decorate}] (2) to (3);
\draw[double distance=1.5pt,scaling nfold=2] (1) to (2);
\draw[double distance=1.5pt,scaling nfold=2] (1) to (4);
\node[left=0pt of 1] {$\scriptstyle(1)$};
\node[left=0pt of 4] {$\scriptstyle(4)$};
\node[right=0pt of 2] {$\scriptstyle(2)$};
\node[right=0pt of 3] {$\scriptstyle (3)$};
\end{tikzpicture}}}
\end{equation}
Between nodes $(1)-(2)$, and $(1)-(4)$, one finds pairs of simply laced edges. Between nodes $(2)- (3)$, one finds a single doubly-laced edge, of charge $2m_2 - m_3$. Likewise, there is one edge $(3)-(4)$ of charge $2m_4 - m_3$.

The decay product $\{ 1,2,3\}$ does not correspond to a leaf, as the edge $(2) -(3)$ is a bridge that has GCD $1$ in \eqref{eq:bridge_condition}. Likewise $\{ 1,3,4\}$, $\{2,3\}$ and  $ \{3,4\}$ are not leaves. A direct application of the algorithms gives us the symplectic leaves and their transverse slices, as summarized in Table~\ref{tab:Hasse_example_1}.

\begin{table}[h]
\centering
\def\arraystretch{2.5}
\begin{tabular}{ccccc}
\multicolumn{2}{c}{Fission product $\lambda$} &\renewcommand{\arraystretch}{1} \begin{tabular}{c} Slice  \\ $\cS_\lambda=\cM_C(\lambda)$\end{tabular} & Contraction $\Gamma/\lambda$ & \renewcommand{\arraystretch}{1} \begin{tabular}{c} Leaf closure  \\ $\overline{\cL_\lambda}=\cM_C(\Gamma/\lambda)$\end{tabular} \\ \hline\hline
$\scriptstyle\{1,2,3,4\}$ & \raisebox{-.25\height}{\scalebox{.6}

{
	\begin{tikzpicture}
		\node[gauge] (1) at (0,1) {};
		\node[gauge] (2) at (1,1) {};
		\node[gauge] (3) at (1,0) {};
		\node[gauge] (4) at (0,0) {};
		\draw[double distance=1.5pt,scaling nfold=2] (1) to (2);
		\draw[double distance=1.5pt,scaling nfold=2] (1) to (4);		
		\draw[double distance=1.5pt,scaling nfold=2,decoration={markings, mark=at position 0.65 with {\arrow[scale=0.7]{>}}}, postaction={decorate}] (4) to (3);
		\draw[double distance=1.5pt,scaling nfold=2,decoration={markings, mark=at position 0.65 with {\arrow[scale=0.7]{>}}}, postaction={decorate}] (2) to (3);		
	\end{tikzpicture}}} & $\cM_C$  & $\emptyset$ & $\{o\}$\\\hline
$\scriptstyle\{1,2,4 \}$ &  \raisebox{-.25\height}{\scalebox{.6}

{	\begin{tikzpicture}
		\node[gauge] (1) at (0,1) {};
		\node[gauge] (2) at (1,1) {};
		\node[gauge,gray,dotted] (3) at (1,0) {};
		\node[gauge] (4) at (0,0) {};		
		\draw[double distance=1.5pt,scaling nfold=2] (1) to (2);
		\draw[double distance=1.5pt,scaling nfold=2] (1) to (4);	
	\end{tikzpicture} }} & $A_1\times A_1$& \raisebox{-.25\height}{\scalebox{.6}

{ 	\begin{tikzpicture}
		\node[gauge] (1) at (0,1) {};
		\node[gauge] (2) at (1,0) {};
		\draw[double distance=1.5pt,bend left,scaling nfold=2,decoration={markings, mark=at position 0.65 with {\arrow[scale=0.7]{>}}}, postaction={decorate}] (1) to (2);	
		\draw[double distance=1.5pt,bend right,scaling nfold=2,decoration={markings, mark=at position 0.65 with {\arrow[scale=0.7]{>}}}, postaction={decorate}] (1) to (2);	
	\end{tikzpicture}}} & $A_1$ \\\hline
$\scriptstyle\{2,3,4\}$ &  \raisebox{-.25\height}{\scalebox{.6}






{\begin{tikzpicture}
		\node[gauge,gray,dotted] (1) at (0,1) {};
		\node[gauge] (2) at (1,1) {};
		\node[gauge] (3) at (1,0) {};
		\node[gauge] (4) at (0,0) {};
		\draw[double distance=1.5pt,scaling nfold=2,decoration={markings, mark=at position 0.65 with {\arrow[scale=0.7]{>}}}, postaction={decorate}] (4) to (3);
		\draw[double distance=1.5pt,scaling nfold=2,decoration={markings, mark=at position 0.65 with {\arrow[scale=0.7]{>}}}, postaction={decorate}] (2) to (3);		
	\end{tikzpicture}}}& $c_2 =\bC^4 / \bZ_2$ &  \raisebox{-.25\height}{\scalebox{.6}{
	\begin{tikzpicture}
		\node[gauge] (1) at (0,1) {};
		\node[gauge] (2) at (1,0) {};
		\draw[double distance=1.5pt,scaling nfold=4] (1) to (2);		
	\end{tikzpicture}}} & $A_3$ \\\hline
$\scriptstyle\{ 1,2\}$ &  \raisebox{-.25\height}{\scalebox{.6}{\begin{tikzpicture}
		\node[gauge] (1) at (0,1) {};
		\node[gauge] (2) at (1,1) {};
		\node[gauge,gray,dotted] (3) at (1,0) {};
		\node[gauge,gray,dotted] (4) at (0,0) {};		
		\draw[double distance=1.5pt,scaling nfold=2] (1) to (2);
	\end{tikzpicture} }} & $A_1$ & \raisebox{-.25\height}{\scalebox{.6}{\begin{tikzpicture}
		\node[gauge] (2) at (.5,1) {};
		\node[gauge] (3) at (1,0) {};
		\node[gauge] (4) at (0,0) {};
		\draw[double distance=1.5pt,scaling nfold=2] (2) to (4);		
		\draw[double distance=1.5pt,scaling nfold=2,decoration={markings, mark=at position 0.65 with {\arrow[scale=0.7]{>}}}, postaction={decorate}] (4) to (3);
		\draw[double distance=1.5pt,scaling nfold=2,decoration={markings, mark=at position 0.65 with {\arrow[scale=0.7]{>}}}, postaction={decorate}] (2) to (3);		
	\end{tikzpicture} }} & -- \\\hline
$\scriptstyle\{ 1,4 \}$& \raisebox{-.25\height}{\scalebox{.6}{\begin{tikzpicture}
		\node[gauge] (1) at (0,1) {};
		\node[gauge,gray,dotted] (2) at (1,1) {};
		\node[gauge,gray,dotted] (3) at (1,0) {};
		\node[gauge] (4) at (0,0) {};		
		\draw[double distance=1.5pt,scaling nfold=2] (1) to (4);		
	\end{tikzpicture} }} & $A_1$ & \raisebox{-.25\height}{\scalebox{.6}{ \begin{tikzpicture}
		\node[gauge] (2) at (1,1) {};
		\node[gauge] (3) at (1,0) {};
		\node[gauge] (4) at (0,.5) {};
		\draw[double distance=1.5pt,scaling nfold=2] (2) to (4);		
		\draw[double distance=1.5pt,scaling nfold=2,decoration={markings, mark=at position 0.65 with {\arrow[scale=0.7]{>}}}, postaction={decorate}] (4) to (3);
		\draw[double distance=1.5pt,scaling nfold=2,decoration={markings, mark=at position 0.65 with {\arrow[scale=0.7]{>}}}, postaction={decorate}] (2) to (3);		
	\end{tikzpicture}}} & -- \\\hline
$\scriptstyle\{\}$ & $\emptyset$ & $\{o\}$& \raisebox{-.3\height}{\scalebox{.6}{
	\begin{tikzpicture}
		\node[gauge] (1) at (0,1) {};
		\node[gauge] (2) at (1,1) {};
		\node[gauge] (3) at (1,0) {};
		\node[gauge] (4) at (0,0) {};
		\draw[double distance=1.5pt,scaling nfold=2] (1) to (2);
		\draw[double distance=1.5pt,scaling nfold=2] (1) to (4);		
		\draw[double distance=1.5pt,scaling nfold=2,decoration={markings, mark=at position 0.65 with {\arrow[scale=0.7]{>}}}, postaction={decorate}] (4) to (3);
		\draw[double distance=1.5pt,scaling nfold=2,decoration={markings, mark=at position 0.65 with {\arrow[scale=0.7]{>}}}, postaction={decorate}] (2) to (3);		
	\end{tikzpicture}}} & $\cM_C$
\end{tabular}
\caption{Fission products, symplectic leaves and their transverse slices for the quiver \eqref{eq:example_quiver}. $A_N$ is the Kleinian singularity $\bC^2 / \bZ_{N+1}$. $c_2$ is the closure of the minimal nilpotent orbit of $\mathfrak{sp}_4$, isomorphic to $\bC^4/\bZ_2$.}
\label{tab:Hasse_example_1}
\end{table}

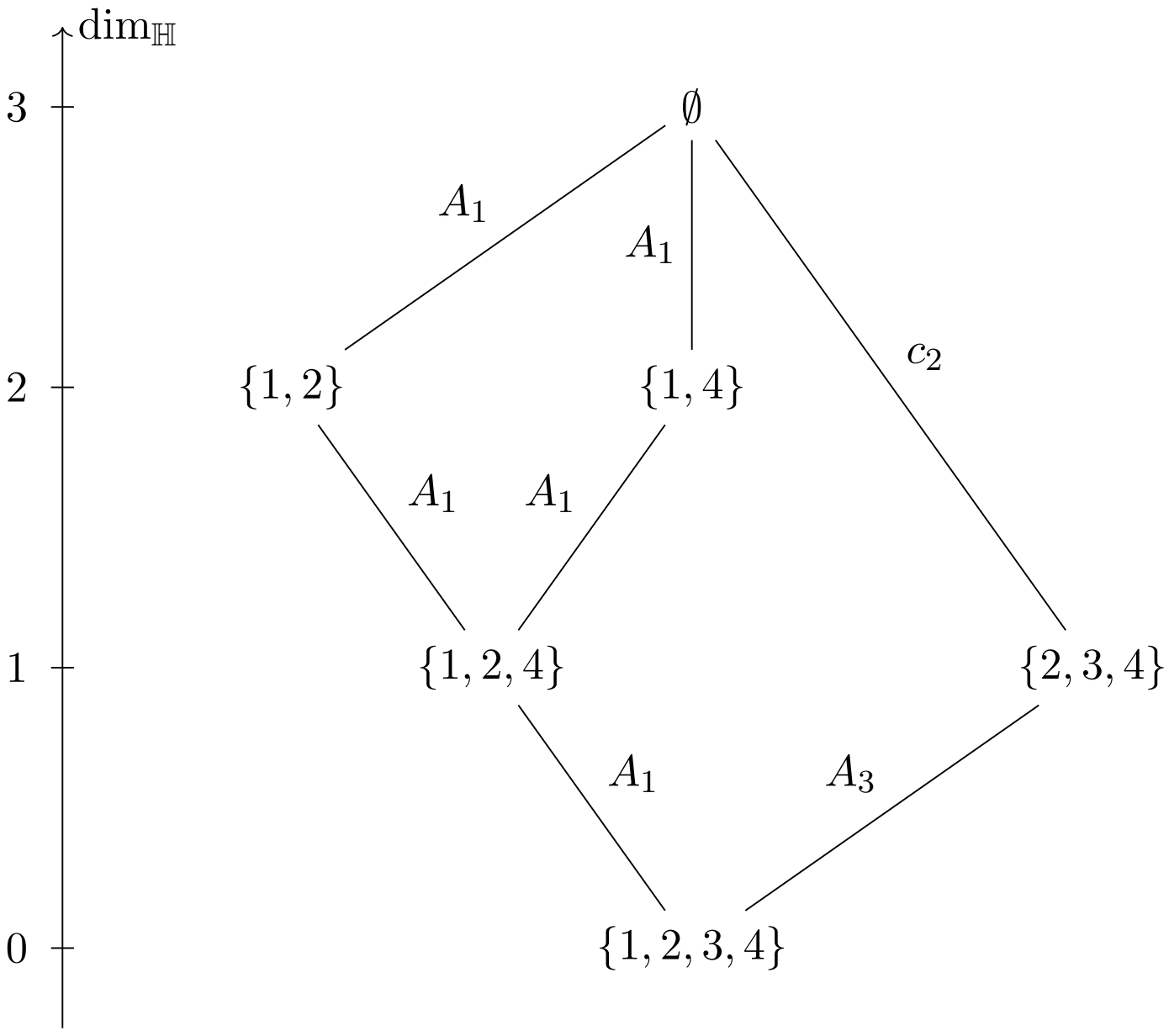
\begin{figure}[h]
\begin{center}
\scalebox{.9}{
\begin{tikzpicture}[yscale=.7]	
	\tikzmath{\x=3.5;\y=2;}
\node (empty) at (0,3*\x) {$\emptyset$};
	
\node (12) at (-\x,2*\x) {$\{1,2\}$};
	
\node (14) at (0,2*\x) {$\{1,4\}$};
	
\node (124) at (-.5*\x,\x) {$\{1,2,4\}$};
	
\node (234) at (\x,\x) {$\{2,3,4\}$};
	
\node (1234) at (0,0) {$\{1,2,3,4\}$};
\draw (1234) --node[pos=.5,above left] {$A_3$} (234);
	
\draw (1234) -- node[pos=.5,above right] {$A_1$}  (124);

\draw (124) -- node[pos=.5,above right] {$A_1$}  (12);

\draw (124) -- node[pos=.5,above left] {$A_1$}  (14);

\draw (12) -- node[pos=.5,above left] {$A_1$} (empty);

\draw (14) -- node[pos=.5,left] {$A_1$} (empty);

\draw (234) -- node[pos=.5,above right] {$c_2$} (empty);
\draw[->] (-\x-\y,-1) -- node[pos=1,right] {$\dim_\bH$} (-\x-\y,3*\x+1);
\foreach \n/\mylabel in {0/$0$,1/$1$,2/$2$,3/$3$} {
	\draw (-\x-\y-.1,\n*\x) -- (-\x-\y+.1,\n*\x);
	\node at (-\x-\y-.4,\n*\x) {\mylabel};
	}
\end{tikzpicture}}
\end{center}
\caption{Hasse diagram for the quiver \eqref{eq:example_quiver}. The nodes are labeled by the corresponding decay products. Minimal degenerations are labeled by their geometry. The scale on the left shows the quaternionic dimension of the leaves.}
\label{fig:Hasse_example_1}
\end{figure}

To identify the geometries of all the minimal degenerations, to label the edges of the Hasse diagram, we still need to find the transverse slice of $\cL_{\{ 1,2,4\}}$ inside $\overline{\cL_{\{ 1,2\}}}$ and $\overline{\cL_{\{ 1,4\}}}$. We can do this by applying decay and fission to the contracted quivers $\Gamma/\{1,2\}$ and $\Gamma/\{1,4\}$ or by applying quiver contraction to the decay product $ \{1,2,4\}$. Either way, we find that the two slices are of type $A_1$. We draw the Hasse diagram in Figure~\ref{fig:Hasse_example_1}.

\FloatBarrier

\section{\texorpdfstring{Isolated singularities, local fundamental groups and $1$-form symmetries}{Isolated singularities, local fundamental groups and 1-form symmetries}}
\label{sec:ISS_localP1}

The Hasse diagram allows us to decompose a symplectic singularity into symplectic singularities with an isolated singularity. However, the class of isolated symplectic singularities is still too rich to hope for a full classification, as it contains many quotient singularities $V/\Gamma$, where $V$ is a complex symplectic vector space and $\Gamma$ is a finite group that preserves the symplectic structure. More generally, we can consider quotients of symplectic singularities by finite groups. One can detect singularities that arise in this way by computing their local fundamental group\footnote{In general, the local fundamental group is the fundamental group of a small enough punctured neighborhood. As our Coulomb branches are conical, this simplifies to \eqref{eq:pi1_loc_def}.}:
\begin{equation}\label{eq:pi1_loc_def}
\pi_1^{\mathrm{loc}}(\cM) = \pi_1(\cM\backslash \{ o\})
\end{equation}
This group is finite \cite{Namikawa:2013,Braun:2020}. If it is non-trivial, $\cM$ can be obtained by taking a quotient of a covering space $\widetilde{\cM}$, branched at the origin. $\widetilde{\cM}$ has symplectic singularities (it may be smooth) and its local fundamental group is trivial.

Beauville's problem \cite{Beauville:1999} was to find examples of, and ultimately to classify, isolated symplectic singularities with a trivial local fundamental group. Recent works in mathematics and theoretical physics provided answers to this problem \cite{Bellamy:2021,Namikawa:2023,Berry:2025,Bourget_2026}.
In the dialog between mathematics and theoretical physics, it is therefore important to compute and understand the local fundamental group of Higgs and Coulomb branches.

Let us see how this works in the case of Coulomb branches of abelian gauge theories.
As in Section~\ref{sec:foliation}, $\sT = (G,\rho)$ with $G$ a torus of rank $r$, $\rho$ with a finite kernel, all hypermultiplets charged and all masses set to zero.

\subsection{Isolated Coulomb branch singularities}
\label{sec:ISS}

$\cM_C(\sT)$ has an isolated singularity if and only if $\sT$ is good and its Hasse diagram contains exactly two leaves. 
Concretely, by Section~\ref{sec:Hasse_diagram}, $\cM_C(\sT)$ has an isolated singularity iff
\begin{enumerate}[(a)]
\item $B_E=\emptyset$, i.e.\ $\sT$ is good, and
\item $B_S\neq\emptyset$ for every flat $S\neq\emptyset,E$, i.e.\ every intermediate transverse theory is ugly.
\end{enumerate}

In terms of the charges $(Q^i)_{i=1,\ldots,N} \in \Lambda_G^*$ of the hypermultiplets, the conditions (a) and (b) are equivalent to:
\begin{enumerate}[(i)]
	\item any $r$ of the charges $Q^i$ are linearly independent, 
	\item if $S$ is a set of $r-1$ hypermultiplets, then the $(r-1)\times(r-1)$ minors of the matrix $(Q^i)_{i\in S}$ have greatest common divisor $1$, and
	\item if $N=r$, then $|\det(Q)|\geq 2$.
\end{enumerate}

We can prove this in three steps.

\emph{Step 1: (b) implies (i)}. To this end, define $W_S = \operatorname{Span}(Q^i)_{i\in S}$ for $S$ a flat and call its dimension the rank of $S$. 
Under (b), any flat of rank $0<k<r$ has $B_S\neq \emptyset$. If we pick $i\in B_S$, then $S\backslash \{i\}$ is also a flat, of rank $k-1$, and $Q^i$ does not belong to $W_{S-\{i\}}$. We can proceed by induction on $k$:
\begin{itemize}
\item For $k=1$: removing $i\in B_S$ leaves a flat of rank $0$, which is empty since there are no neutral hypermultiplets. Hence $S=\{i\}$, a single non-zero charge.
\item For $k>1$: if $i\in B_S$, then $S\setminus\{i\}$ is a flat of rank $k-1$, so it is a set of $k-1$ linearly independent  charges by induction, and the same holds for $S$.
\end{itemize}
If a set $S$ of $r$ charges spanned a subspace of rank $<r$, its closure $\overline{S}$ would be a flat of rank $<r$, so it would contain fewer than $r$ charges, which is a contradiction.

\emph{Step 2: under (i), (b) is equivalent to (ii).} Under (i), the flats of rank $0<k<r$ are exactly the subsets $S$ with $0 < |S|<r$. For such flats, the quotient lattice $\Lambda_G/\Lambda_{G_S}$ has rank $|S|$.

If (i) and (ii) hold, then $Q_S:\Lambda_G\to \bZ^S$ is surjective for any nonempty proper flat, and $B_S= S \neq \emptyset$. Conversely, if (i) and (b) hold, we can show by induction on $|S|$ that $Q_S$ is surjective. For $|S| =1$, (b) implies that $Q^i$ is primitive (with $S= \{i\}$). For $|S|>1$, we pick $i\in B_S$ and $m_i\in\Lambda_G$ with $Q_S(m_i)=e_i$. For each $j\in S\setminus\{i\}$, choose a lift $n_j$ with $Q_{S-\{i\}}(n_j)=e_j$. Then $n'_j=n_j-Q^i(n_j)m_i$ satisfies $Q_S(n'_j)=e_j$.
Together with $m_i$, these elements lift every standard basis vector of $\bZ^S$, proving surjectivity.

\emph{Step 3: under (i) and (ii), (a) is equivalent to (iii).}  Suppose $e_{(i)}=Q(m)$ for some $m$. Then $Q^j(m)=0$ for all $j\neq i$. If $N>r$, these charges span $\fg^*$ by (i), so $m=0$, a contradiction. If $N=r$, then $Q_{E\setminus\{i\}}$ is onto by (ii), and as in Step~2, $Q$ is onto $\bZ^N$, i.e.\ $|\det Q|=1$, which (iii) excludes. Conversely, if $N=r$ and $|\det Q|=1$, every $e_{(i)}$ lies in $\Im Q$.

In the mirror, conditions (i) and (ii) ensure that $G^!$ acts freely on $\vec\mu^{-1}(0)\backslash \{0\}$: in every vacuum but the origin, the theory is completely Higgsed. Condition (iii) excludes the case $\cM_C =\bH^r$. When the dual gauge group is a torus, these conditions are equivalent to the conditions (*) and (**) in Section~2 of \cite{Namikawa:2023}.

\paragraph{Examples.} We can organize the theories by $d= N-r$.
\begin{itemize}
\item $d=0$: $\sT=\rU(1)^r$ with $r$ hypermultiplets, $|\det Q|=n\geq2$. The mirror gauge group $\bZ_n$ acts on $\bH^r$ with weights coprime to $n$, and $\cM_C=\bH^r/\bZ_n$; this is the family $h_{r,n,\sigma}$ of \cite{Bourget:2024asp}. 
\item For $d=1$ and $r\geq2$, write $\widehat{G^!}\simeq\bZ\oplus\bZ_m$ with hypermultiplet characters $\chi_i=(a_i,b_i)$. The isolated-singularity conditions become $a_i\ne0$, $\gcd(a_i,a_j)=1$, and $a_ib_j-a_jb_i$ invertible modulo $m$ for all $i\ne j$. For $m=1$ this gives $\bH^{r+1}\ssslash_0\rU(1)$ with pairwise coprime weights \cite{Bourget:2024asp,Namikawa:2023}. For $m>1$ it gives finite cyclic quotients of these spaces, with action free away from the apex and local fundamental group $\bZ_m$. The rank-one case is treated separately below.
\item $d\geq2$: such theories exist only for $r\leq4$.\footnote{By (ii), any $r-1$ charges remain linearly independent modulo $2$. Take $r+2$ of the charges. The kernel of the $r\times(r+2)$ matrix they form over $\mathbb F_2$ has dimension at least $2$. If $u,v$ are independent kernel vectors, then $u$, $v$ and $u+v$ have Hamming weight at least $r$, while each coordinate contributes $0$ or $2$ to the sum of their Hamming weights. Hence $3r\leq2(r+2)$. For $r=3$, condition (ii) makes the reductions of the charges distinct nonzero vectors in $\mathbb F_2^3$, hence $N\leq7$. For $r=4$, their set $A\subset\mathbb F_2^4$ contains no dependent triple. For any $a\in A$, the sets $A$ and $a+A$ are disjoint, so $2N\leq16$ and $N\leq8$. (The Hamming weight of a binary vector is the number of its nonzero coordinates.)} For $r=2$, any $N\geq4$ pairwise non-collinear primitive charges satisfy (i)--(iii), for instance $G=\rU(1)^2$ with
\begin{equation}
Q^1=(1,0)\,,\quad Q^2=(0,1)\,,\quad Q^3=(1,1)\,,\quad Q^4=(1,-1)\,.
\end{equation}
For $r=3,4$ only finitely many $N$ are possible. Examples are
\begin{gather}
r=3:\quad e_1,\ e_2,\ e_3,\ (1,-1,-1),\ (1,-2,1)\,,\nonumber\\
r=4:\quad e_1,\ \dots,\ e_4,\ (1,-2,-1,-1),\ (1,-1,1,2)\,,
\end{gather}
and one can add $(1,1,2)$ and $(2,1,-1)$ to the first one ($N=7$). All these examples have $\cE=1$, since their charges contain a basis of $\Lambda_G^*$.
\end{itemize}

The examples with $d=0$ and $d=1,m=1$ are quiver gauge theories \cite{Bourget:2024asp}. One can show, using the theory of matroids\footnote{For a quiver gauge theory, rescaling node $a$ by $d_a$ maps every edge charge to a multiple of $e_s-e_t$, so their matroid is graphic. For $r\geq2$ and $d\geq2$, the matroid is the uniform matroid $U_{r,N}$, which has a $U_{2,4}$ minor, so it is not graphic (not even binary).}, that the theories with $d\geq 2$ are not quiver gauge theories.  This is compatible with the fact that they do not appear in the classification of \cite{Bourget:2024asp}.

\subsection{The local fundamental group}

Consider a theory $\sT$ and $\Gamma$ a finite subgroup of the magnetic $0$-form symmetry group $G^\vee$. $\Gamma$ acts on the Coulomb branch $\cM_C$  by hyperkähler isometries. Assume that it does so freely on the regular locus.
Gauging the $0$-form symmetry changes the global form of the gauge group $G$ \cite{Nawata:2023rdx,Bhardwaj:2023zix}. The gauged theory $\sT/\Gamma$ has a ``quantum" $1$-form symmetry $\widehat\Gamma$ and its Coulomb branch is  the quotient $\cM_C/\Gamma$ whose local fundamental group is an extension of $\Gamma$ by $\pi_1^{\mathrm{loc}}(\cM_C)$. Gauging the quantum $1$-form symmetry recovers the original theory and takes a $|\Gamma|$-fold covering of the Coulomb branch.

\emph{Case 1: $r=1$.} 

We have $\cM_C = \bC^2 / \bZ_h$, with $h = \sum_i |q_i|$ the sum of the absolute charges of the hypermultiplets. Therefore:
\begin{subequations}
\begin{align}
\pi_1^{\text{loc}}(\cM_C) &= \bZ_h \\
\cE &= \bZ_\delta \,, \qquad \delta = \operatorname{GCD}(q_i)
\end{align}
\end{subequations}

Thus $\pi_1^{\mathrm{loc}}(\cM_C)$ and $\cE$ match only when the theory contains one hypermultiplet and $h=  \delta = |q_1|$.

\emph{Case 2: $r\geq 2$}. 

Assume that $\cM_C(\sT)$ has an isolated singularity. We have:
\begin{equation}
\pi_1^{\mathrm{loc}}(\cM_C) = \coker(\rho^*) \simeq \widehat{\cE}\,
\end{equation}
where $\rho^*:\bZ^N \to \Lambda_G^*$ is the transpose of the charge matrix and $\cE$ is the electric $1$-form symmetry group.

This follows from an algebraic topology calculation along the lines proposed in \cite[Remark~6.6]{Nagaoka:2022}. We extend the argument to arbitrary integral charges, computing the fundamental group of the regular locus and evaluating the boundary map explicitly using the Dirac monopole connection (see below).

Consider $X=X_\emptyset^{\circ}$, the locus of $\fg\otimes\bR^3$ where all hypermultiplets are massive, and let $Z = \pi^{-1}(X_\emptyset^\circ)$. The restriction of the hyperkähler moment map $\pi:Z \to X_\emptyset^{\circ}$ is a principal $G^\vee$-bundle. Its connection is $\Theta_a=\dd \psi_a + \vec\Omega_{ab}\cdot \dd \vec x^b$ as in \eqref{eq:Cb_metric}.

The first step is to show that $\pi_1(\cM_C\backslash\{o\}) = \pi_1(Z)$. The complement of $Z$ in the smooth manifold $\cM_C\backslash\{o\}$ is the union of the strata $\pi^{-1}(X_S^\circ)$ with $S$ a flat, different from $\emptyset$ and $E$. They are smooth submanifolds of dimension $4r_S$ with $0<r_S<r$, so they have codimension $\geq 4$. Removing from a manifold a closed finite union of submanifolds of codimension at least three does not change its fundamental group: loops and homotopies between them can be made transverse to, hence disjoint from, the removed set. The same argument generalizes to non-isolated singularities, proving that $\pi_1(Z)  = \pi_1(\cM_C^{\mathrm{reg}})$. In that case one removes from $\cM_C^{\mathrm{reg}}$ only the strata it contains (those with $\sT_S^{\perp}$ IR free), which have real codimension $\geq 4$.

We can compute $\pi_1(Z)$ using the long homotopy exact sequence of the fibration $G^\vee \to Z\to X$, which contains:
\begin{equation}
\begin{tikzcd}
\cdots \ar[r] & \pi_2(X) \ar[r,"\partial_*"]&\pi_1(G^\vee) \ar[r] &  \pi_1(Z)\ar[r] & \pi_1(X)\ar[r] &\cdots
\end{tikzcd}
\end{equation}

$X$ is the complement in $\fg\otimes \bR^3$ of the codimension $3$ subspaces $X_S$ with $S$ rank $1$ flats. It is simply connected, $\pi_1(X) = 0$ so by the Hurewicz theorem its second homotopy group is isomorphic to its second homology group. By \cite{GoreskyMacPherson:1988}, we have 
\begin{equation}
\pi_2(X) \simeq  H_2(X,\bZ) \simeq \bZ^{\{\text{rank $1$ flats}\}} \,.
\end{equation}
A set of generators is given by small spheres $\Sigma_S$, labeled by rank $1$ flats, linking $X_S$ once.

$\pi_1(G^\vee)$ is simply $\Lambda_G^*$. As $\pi:Z\to X$ is a principal torus bundle, given $[\Sigma]\in \pi_2(X)$, $\partial_*[\Sigma]$ is the homotopy class of the transition function relating trivializations of $\pi$ on the two hemispheres of $\Sigma$. Equivalently, it is the first Chern class of the restriction of $\pi$ to $\Sigma$:
\begin{equation}
\partial_*[\Sigma ] = \frac{1}{2\pi} \int_\Sigma \dd \Theta \in \Lambda^*_G
\end{equation}
We can evaluate this on the generators  $[\Sigma_S]$.
Choose $\vec x_0\in X_S^\circ$ and $v\in\fg$ with $\langle u_S,v\rangle=1$, where $u_S$ is a primitive element of $\Lambda_G^*$ such that $Q^i \in \bZ u_S$ for $i\in S$, and take $\Sigma_S=\{\vec x_0+\varepsilon\,v\otimes\hat n\,:\,\hat n\in S^2\}$. For $i\in S$, write $Q^i=c_iu_S$ with $c_i\in\bZ\setminus\{0\}$, and set $h_S=\sum_{i\in S}|c_i|$. By \eqref{eq:Cb_connection}, $\vec\Omega_{ab}\cdot\dd\vec x^b=\sum_iQ^i{}_a\,(Q^i)^*(\vec\omega_D\cdot\dd\vec x)$, where $(Q^i)^*(\vec\omega_D\cdot\dd\vec x)$ is  the pull-back along $\vec x\mapsto Q^i{}_b\vec x^b$. For $i\notin S$, $Q^i(\vec x)$ does not vanish on a ball bounded by $\Sigma_S$, so this term is exact there and does not contribute. For $i\in S$, the map $\Sigma_S\to\bR^3\setminus\{0\}$, $\vec x\mapsto Q^i(\vec x)=c_i\varepsilon\hat n$, has degree $\operatorname{sign}(c_i)$, and $\frac1{2\pi}\int_{S^2}\dd\omega_D=-1$. Hence
\begin{equation}
\partial_*[\Sigma_S]=-\sum_{i\in S}\operatorname{sign}(c_i)\,c_i\,u_S=-h_S\,u_S\,.
\end{equation}

Therefore, we find:
\begin{equation}
\pi_1(Z) = \Lambda_G^* / \langle h_S u_S: S\, \text{a rank $1$ flat}\rangle
\end{equation}

If $\cM_C$ has an isolated singularity, rank $1$ flats are simply the singletons $\{i\}$ and $h_S=1$, $u_{\{i\}} = Q^i$. Therefore, we can put all our results together to find 
\begin{equation}
\pi_1^{\mathrm{loc}}(\cM_C) = \coker(\rho^*) \simeq \widehat{\cE}
\end{equation}
and that $\coker(\rho^*)$ is cyclic of order $n$,  the greatest common divisor of the $r\times r$ minors of $Q$ if $r\geq 2$. Indeed, by (ii), any $r-1$ charges span a saturated sublattice, so  $\coker(\rho^*)$ is a quotient of $\Lambda_G^*/\langle Q^1,\dots,Q^{r-1}\rangle\simeq\bZ$.

We see that the local fundamental group encodes exactly the electric $1$-form symmetry of the theory $\cE \simeq \Ker(\rho)$. If we gauge this symmetry, replacing $\rho$ by an injective morphism, we obtain a theory with no electric $1$-form symmetry and a Coulomb branch which is smooth or has an isolated singularity and has a trivial local fundamental group. Its magnetic $0$-form symmetry is an extension of $G^\vee$ by $\widehat{\Ker(\rho)}$ (equivalently a $|\Ker(\rho)|$-fold covering of $G^\vee$). $\cM_C(\sT/\cE)\to\cM_C(\sT)$ is the universal cover of $\cM_C\setminus\{o\}$, branched at $o$, with deck group $\widehat\cE\subset(G/\cE)^\vee$.

More generally, $\pi_1(\cM_C^{\mathrm{reg}})$ is  (the Pontryagin dual of) the electric $1$-form symmetry if no two distinct hypermultiplets have collinear charges. If this is not the case, one has to replace the theory $\sT$ by a modified $\sT'$, where all groups of hypermultiplets with collinear charges are merged: all the hypermultiplets in a rank $1$ flat $S$ are replaced by  one hyper of charge $h_S u_S$. This operation changes the flavor symmetry and the Higgs branch, but not the Coulomb branch when masses are set to zero. For this merged theory, we have:
\begin{equation}
\pi_1(\cM_C^{\mathrm{reg}}) = \widehat{\cE(\sT')}
\end{equation}
The electric $1$-form symmetry of the original theory is only a subgroup $\cE(\sT)\subset \cE(\sT')$.

\emph{Comparison with \cite{Nagaoka:2022}.} Nagaoka computed the fundamental group of the regular locus of the affine hypertoric varieties defined by a unimodular matrix, and showed that their universal covers are again hypertoric \cite{Nagaoka:2022}. In our language, unimodularity means that all the $r\times r$ minors of $Q$ lie in $\{0,\pm1\}$. Then the primitive vectors $u_S$ generate $\Lambda_G^*$, $\cE=1$, and $h_S$ is the number of hypermultiplets in the rank-one flat $S$. The formula above then reads $\pi_1(\cM_C^{\rm reg})=\big(\bigoplus_S\bZ_{h_S}\big)/q(K)$, where $K$ is the lattice of linear relations among the $u_S$ and $q$ is the reduction modulo $(h_S)_S$. This is the form of Nagaoka's result. Our derivation extends it to arbitrary integral charges and non-effective actions, and identifies the boundary map explicitly through the Dirac monopole connection.

\paragraph{Classification.} Let $\sT$ be an abelian theory of rank $r\geq2$ whose Coulomb branch has an isolated singularity, and let $n=|\cE|$. Gauging $\cE$ does not change the charges $Q^i$, only the lattice: $\Lambda^*_{G/\cE}\subset\Lambda_G^*$ is the sublattice generated by the $Q^i$.
\begin{itemize}
\item If $N=r$, then $|\det Q|=n$ and the charge matrix of $\sT/\cE$ is unimodular. Hence $\cM_C(\sT/\cE)=\bH^r$ and $\cM_C(\sT)=\bH^r/\bZ_n$, with $\bZ_n$ acting freely on $\bH^r\setminus\{0\}$.
\item If $N>r$, the charges of $\sT/\cE$ still satisfy (i)--(iii): (i) and (iii) are unchanged, and a set of $r-1$ charges which spans a saturated sublattice of $\Lambda_G^*$ also spans a saturated sublattice of $\Lambda^*_{G/\cE}$. So $\cM_C(\sT/\cE)$ has an isolated singularity, with trivial local fundamental group. The mirror of $\sT/\cE$ has a connected gauge group, a torus acting freely on $\vec \mu^{-1}(0)\setminus\{0\}$: these are conditions (*) and (**) of \cite{Namikawa:2023}. Therefore $\cM_C(\sT/\cE)=\cM_H((\sT/\cE)^!)$ is one of Namikawa's toric hyperk\"ahler varieties $Y(A,0)$, and $\cM_C(\sT)=Y(A,0)/\bZ_n$, where $\bZ_n\simeq\widehat\cE\subset(G/\cE)^\vee$ acts freely away from the origin.
\end{itemize}

Together with the $r=1$ Kleinian singularities $\bC^2/\bZ_k$, we obtain the following classification:
\begin{itemize}
\item every abelian Coulomb branch with an isolated singularity is a cyclic quotient $\bH^r/\bZ_n$ or $Y(A,0)/\bZ_n$.
\item every abelian Coulomb branch with an isolated singularity and trivial local fundamental group is one of Namikawa's $Y(A,0)$ \cite{Namikawa:2023}. They arise from quiver gauge theories only if $N= r+1$ and go beyond the classification of \cite{Bourget:2024asp} if $N\geq r+2$. The latter exist only for $r\leq 4$.
\end{itemize}

\section{Conclusion}

We have studied the global structure of the Coulomb branches of 3d $\mathcal N=4$ abelian gauge theories, using their one-loop exact hyperk\"ahler metric. Each piece of this structure has a direct interpretation in field theory.

\paragraph{Summary.}
\begin{itemize}
\item \emph{Global form of the mirror.} Matching the periodicities of the dual photons with the hyperk\"ahler quotient fixes the global form of the mirror gauge group. It is disconnected when the theory has an electric one-form symmetry, and the Pontryagin dual of its group of components realizes the magnetic one-form symmetry of the mirror. For an arbitrary compact abelian gauge group, the characters of the mirror gauge group are the topological classes of vortex lines of $\sT$, i.e.\ the components of the fibered product \eqref{eq:fibered_construction}, and the mirror gauge group is the group of Wilson lines of $\sT$ with real flavor charges, up to junctions with matter \eqref{eq:mirror_group}.
\item \emph{Leaves and slices.} A point of $\cM_C$ lies on the stratum labeled by the flat $S$ of hypermultiplets which are massless there. Near a point of this stratum, the low-energy theory is the transverse theory $\sT^\perp_S$ together with free twisted hypermultiplets. Each symplectic leaf is a union of strata with the same core, and contains exactly one stratum whose transverse theory is good, i.e.\ has no hidden $\mathrm{SQED}_1$ sector. Leaf closures are the Coulomb branches of the parallel theories, with their induced metrics. Transverse slices are, as complex Poisson germs, the Coulomb branches of the transverse theories, and their metric is recovered on the tangent cone. For abelian quiver gauge theories, flats are fission products, goodness of the transverse theory becomes the bridge condition, and leaf closures are Coulomb branches of contracted quivers. This derives decay and fission and quiver subtraction for abelian quivers, including non-simply laced ones.
\item \emph{Local fundamental groups.} The fundamental group of the regular locus is the quotient of the lattice of electric charges by the charges of the hypermultiplets, after merging those with collinear charges. For an isolated singularity of quaternionic dimension $r\geq2$, it is the Pontryagin dual of the electric one-form symmetry $\cE$, which is cyclic, and the universal cover is the Coulomb branch of $\sT/\cE$. As a consequence, abelian Coulomb branches with an isolated singularity are $\bC^2/\bZ_k$, $\bH^r/\bZ_n$ or $Y(A,0)/\bZ_n$. Those with a trivial local fundamental group are exactly Namikawa's toric hyperk\"ahler varieties $Y(A,0)$ \cite{Namikawa:2023}, and those with $N\geq r+2$, which exist only for $r\leq 4$, are not realized by quiver gauge theories.
\item \emph{Complex structure.} In Appendix~\ref{app:complex_structures}, we wrote the dressed monopole operators explicitly in terms of the moment maps and the dual photons, derived the abelian chiral ring relations and Poisson brackets of \cite{Bullimore:2015lsa} from the metric, and recovered the leaf criterion from the Poisson structure.
\end{itemize}

\paragraph{Outlook.}

\emph{Non-abelian gauge theories.} For non-abelian gauge groups, the one-loop metric is not exact. It receives instanton corrections, and the exact metric is known only in a few cases. For $G=\SU(2)$ without matter, it is the Atiyah--Hitchin metric \cite{Atiyah:1988jp,Seiberg_1996,seibergWitten1996,Dorey_1997}. With fundamental flavors, and for ADE quivers, the Coulomb branches are moduli spaces of (singular) monopoles \cite{Hanany:1996ie,Cherkis:1997aa,Tong_1999}. On the other hand, the symplectic leaves and transverse slices of non-abelian Coulomb branches have been described algebraically in many cases \cite{Braverman:2016wma,Weekes:2020,Bellamy:2023,Webster:2026}, in agreement with decay and fission \cite{Bourget:2023dkj,Bourget:2024mgn}. The open question is therefore about the metric: can one extract enough qualitative properties of the exact metric (its behaviour near the strata, the induced metrics on the leaves, the tangent cones) to rederive these results, and to compute local fundamental groups ? A natural starting point is abelianization \cite{Bullimore:2015lsa}. Far from the walls of the Weyl chamber, the one-loop metric is again of the form \eqref{eq:hypertoric_metric}, with W-bosons contributing with the opposite sign to hypermultiplets. This gives, for instance, the negative-mass Taub--NUT asymptotics of the Atiyah--Hitchin metric \cite{seibergWitten1996}.

\emph{One-form symmetries.} For an isolated singularity of quaternionic dimension $r\geq 2$, the identification $\pi_1^{\rm loc}(\cM_C)\simeq\widehat\cE$ has a natural interpretation in the infrared. In a three-dimensional sigma model with target $X$, characters of $H_1(X,\bZ)$ define topological line observables and hence an invertible one-form symmetry $\Hom(H_1(X, \bZ), \rU(1))$ \cite{Gaiotto:2014kfa}. Our result says that, for the sigma model on $\cM_C$ with the singular point removed, this emergent one-form symmetry is the electric one-form symmetry $\cE$ of the gauge theory. It would be interesting to derive this matching directly and see how it extends to non-abelian gauge theories, where the natural comparison is with $H_1(\cM_C^{\rm reg},\bZ)$, the abelianization of $\pi_1$. Gauging the electric one-form symmetry $\cE$ produces a cover with deck group $\widehat \cE$ \cite{Nawata:2023rdx,Bhardwaj:2023zix}, suggesting a relation between $\widehat \cE$ and $H_1$ that remains to be understood.

\emph{Masses and resolutions.} With generic real (resp.\ complex) masses, the Coulomb branch is a partial resolution (resp.\ a deformation) of $\cM_C$. Its strata are labeled by the flats of the affine arrangement defined by the masses, and near each stratum the analysis of Section~\ref{sec:foliation} applies with the same transverse theories. It would be interesting to use this to study the topology of resolved abelian Coulomb branches \cite{Bielawski:2000,Hausel:2002,Proudfoot:2007} from the field theory point of view.

\appendix

\section{Mirror symmetry for an arbitrary compact abelian group}
\label{app:general_mirror_symmetry}

In this Appendix, we extend the results of Section~\ref{sec:mirror} to theories $\sT= (G,\rho)$ where $G$ is an arbitrary compact abelian Lie group, possibly disconnected. As before, the mirror theory $\sT^!$ depends on the global structure of $G$ and, accordingly, on the $1$-form symmetries of $\sT$. 

In \cite{Grimminger:2025fgj}, the mirror $\sT^!$ is constructed by embedding $\sT$ in a larger theory $\sT'$ with a connected gauge group. The mirror can then be computed using the cokernel method \cite{Bourget:2024asp} of Section~\ref{sec:mirror}. Mathematically, this is Gale duality with torsion \cite{Borisov:2005,Jiang:2005}, which can be formulated using an $\operatorname{Ext}$ functor and computed in practice using a free resolution of the character group $\widehat{G}$. This means that the mirror can equivalently be computed using an injective resolution  of the other argument. We show that this can be interpreted physically by considering two spaces $V_\sT$ and $W_\sT$ of refined line operator data for the theory $\sT$ and showing that they are exchanged under mirror symmetry.
We then show that the construction is involutive, and that it reduces to the cokernel construction of Section~\ref{sec:mirror} when $G$ is connected, and to its inverse, the kernel construction, when $\rho$ is injective. This proves that it exchanges the Higgs and Coulomb branches. Mirrors of abelian theories with discrete gauge factors and one-form symmetries were also studied in \cite{Nawata:2023rdx,Bhardwaj:2023zix}.

\paragraph{Conventions.} Throughout, $\rho:G\to\rU(1)^N$ has a finite kernel, so that there are no vector multiplets without charged matter. We do not need to exclude neutral hypermultiplets (see footnote~\ref{ft:neutral_hypers} in the proof of  Proposition~\ref{prop:branches} below). We denote by $G_0$  the identity component of $G$ and  $\Gamma=\pi_0(G)$.

Since $G_0$ is a torus, hence divisible, the extension $1\to G_0\to G\to\Gamma\to 1$ splits: we can choose a homomorphism $\sigma:\Gamma\to G$ such that $G\simeq G_0\times\Gamma$, but this splitting is not canonical. We parametrize $\rU(1)^N$ by $e^{2\pi iw}$, $w\in\bR^N$ and keep the conventions $G_0=\fg/2\pi\Lambda_G$ and $\rho(\exp X)=e^{i\,\dd\rho(X)}$. Then $\rho_*:\Lambda_G\to\bZ^N$ is the restriction of $\dd\rho$. For a character $\lambda\in\widehat G$, we define $\dd\lambda\in\fg^*$ by $\lambda(\exp X)=e^{i\,\dd\lambda(X)}$. The image of $\dd:\widehat G\to\fg^*$ is $\Lambda_G^*$, its kernel is $\widehat{\pi_0(G)}$, and $\dd(\rho^*n)=(\dd\rho)^*n$ for $n\in\bZ^N$, where $(\dd\rho)^*:\bR^N\to\fg^*$ is the transpose of $\dd\rho$. We write $\mathfrak f=\bR^N/\dd\rho(\fg)$, and, as in Table~\ref{tab:symmetries}, $\cF=\rU(1)^N/\rho(G)$, $\cE=\Ker(\rho)$, $\cI=G^\vee=\Hom(\Lambda_G,\rU(1))$ and $\cM=\widehat{\pi_0(G)}$.

While Chern--Simons terms for  the connected part $G_0$ would reduce the amount of supersymmetry, our set-up would be compatible with Dijkgraaf--Witten terms for the discrete part $\Gamma$ as well as mixed terms between $G_0$ and $\Gamma$. For simplicity and as in the rest of the paper, we only consider theories where these topological terms are absent.

\subsection{Constructions of the mirror}
\label{app:mirror_constructions}

\paragraph{Embedding in a torus theory.}
The cokernel construction of Section~\ref{sec:mirror} uses the fact that, for a torus, the character group $\widehat G=\Lambda_G^*$ is free and $\rho_*$ is injective. For a general $G$, we can reduce  to this situation by embedding $G$ in a torus \cite{Grimminger:2025fgj}. Explicitly, we choose a free resolution of the character group
\begin{equation}\label{eq:resolution}
\begin{tikzcd}
0 \ar[r] & \bZ^k \ar[r,"R"] & \bZ^s \ar[r,"p"] & \widehat{G} \ar[r] & 0
\end{tikzcd}
\end{equation}
and a lift $P:\bZ^N\to\bZ^s$ of $\rho^*$, i.e.\ $p\circ P=\rho^*$. Dually, this embeds $G$ in $\rU(1)^s$ through $\iota=\widehat p$, as the kernel of $\widehat R:\rU(1)^s\to\rU(1)^k$, and $\rho=\widehat P\circ\iota$. The mirror is then defined by
\begin{equation}\label{eq:resolution_construction}
\widehat{G^!} = \coker\left(\left[\begin{smallmatrix}
P^T\\ R^T
\end{smallmatrix} \right]: \bZ^{s}\to \bZ^{N+k}\right)\,,\qquad \rho^{!*}(n)=[n,0]\,.
\end{equation}
 Taking the Pontryagin dual of \eqref{eq:resolution_construction}, we get the following expression for the mirror gauge group
\begin{equation}\label{eq:resolution_dual}
G^!=\big\{(x,y)\in\bR^{N+k}\,\big|\,Px+Ry\in\bZ^s\big\}/\bZ^{N+k}\,,\qquad \rho^![x,y]=e^{2\pi ix}\,.
\end{equation}

Mathematically, this is known as Gale duality with torsion \cite{Borisov:2005,Jiang:2005}. Physically, $\sT$ is embedded in the torus theory with gauge group $\rU(1)^s$ and $N+k$ hypermultiplets, whose cocharacter map is $\left[\begin{smallmatrix}P^T\\R^T\end{smallmatrix}\right]:\bZ^s\to\bZ^{N+k}$. Restricted to $G$, the first $N$ hypermultiplets have the charges $\rho^*$, and the last $k$ are neutral. FI parameters for $\rU(1)^s$ give expectation values to these $k$ hypermultiplets, which break $\rU(1)^s$ to $G$. In this vacuum, the IR effective theory is $\sT$. In the mirror, the corresponding masses lift $k$ hypermultiplets and the effective theory is $\sT^!$. As the larger theory has a connected gauge group, we can apply the cokernel construction, which gives Equation~\eqref{eq:resolution_construction}. When $G$ itself is connected, one can take $k=0$, $s=r$ and $p$ an isomorphism. Then $P^T$ is the matrix of $\rho_*$, and \eqref{eq:resolution_construction} is the cokernel construction \eqref{eq:cokernel_construction}.

The construction involves the choice of a resolution and of a lift. We now show that the result does not depend on these choices, and give a description of it which does not involve them.

\paragraph{With a derived functor.}

The free-resolution construction computes a derived functor \cite{GeraschenkoSatriano2015}. Let $\Cone(\rho^*)=[\bZ^N\xrightarrow{\rho^*}\widehat G]$, in degrees $-1$ and $0$, in the derived category of abelian groups. The triangle $\bZ^N\to\widehat G\to\Cone(\rho^*)\to\bZ^N[1]$ induces a homomorphism
\begin{equation}\label{eq:derived_construction}
\bZ^N=\operatorname{Ext}^1_{\bZ}(\bZ^N[1],\bZ)\longrightarrow\operatorname{Ext}^1_{\bZ}(\Cone(\rho^*),\bZ)\,.
\end{equation}

As we will see below, the mirror character group $\widehat{G^!}$ is $\operatorname{Ext}^1_{\bZ}(\Cone(\rho^*),\bZ)$ and the representation on hypermultiplets is induced by \eqref{eq:derived_construction}. Like any derived functor, $\operatorname{Ext}^1$ can be computed with a projective resolution of its first argument or with an injective resolution of its second argument. The former reproduces the construction above. The latter provides a new construction of the mirror theory.

\paragraph{Projective resolution.} The complex $[\bZ^N\oplus\bZ^k\xrightarrow{(P,R)}\bZ^s]$, in degrees $-1$ and $0$, maps to $\Cone(\rho^*)$ by the projection onto $\bZ^N$ in degree $-1$ and by $p$ in degree $0$. This map is onto in each degree, and its kernel $[\bZ^k\xrightarrow{R}\Ker p]$ is acyclic, so it is a projective resolution of $\Cone(\rho^*)$. Applying $\Hom(-,\bZ)$ gives the complex $\bZ^s\to\bZ^{N+k}$, in degrees $0$ and $1$, with differential $\left[\begin{smallmatrix}P^T\\R^T\end{smallmatrix}\right]$. Its first cohomology is \eqref{eq:resolution_construction}, and \eqref{eq:derived_construction} sends $n$ to $[n,0]$. Hence, as claimed above,
\begin{equation}\label{eq:mirror_ext}
\widehat{G^!}=\operatorname{Ext}^1_{\bZ}\big(\Cone(\rho^*),\bZ\big)\,,
\end{equation}
with $\rho^{!*}$ given by \eqref{eq:derived_construction}. In particular, the free-resolution construction does not depend on the choices of the resolution and of the lift, up to canonical isomorphism.

Note that the cohomology in degree $0$ vanishes: an element of the kernel of $\left[\begin{smallmatrix}P^T\\R^T\end{smallmatrix}\right]$ defines a cocharacter $m\in\Hom(\widehat G,\bZ)=\Lambda_G$ with $\rho_*(m)=0$, hence $m=0$. Thus $\operatorname{RHom}(\Cone(\rho^*),\bZ)=\widehat{G^!}[-1]$.

\paragraph{Injective resolution.} The same group is the first cohomology of $\Hom(\Cone(\rho^*),[\bR\to\bR/\bZ])$, where $0\to\bZ\to\bR\to\bR/\bZ\to0$ is the injective resolution of $\bZ$. We identify $\Hom(\widehat G,\bR/\bZ)=G$ by Pontryagin duality, $\Hom(\widehat G,\bR)=\fg$, with $X\in\fg$ acting as $\lambda\mapsto\frac1{2\pi}\dd\lambda(X)$, $\Hom(\bZ^N,\bR)=\bR^N$ and $\Hom(\bZ^N,\bR/\bZ)=\rU(1)^N$. The complex then reads
\begin{equation}\label{eq:injective_complex}
0\longrightarrow\fg\xrightarrow{\ \delta_0\ }\bR^N\times G\xrightarrow{\ \delta_1\ }\rU(1)^N\longrightarrow0\,,
\end{equation}
in degrees $0$, $1$ and $2$, with $\delta_0(X)=\big(\tfrac1{2\pi}\dd\rho(X),\exp X\big)$ and $\delta_1(w,g)=e^{2\pi iw}\rho(g)^{-1}$. The cocycles in degree $1$ form the fibered product
\begin{equation}\label{eq:fibered_construction}
V_\sT=\bR^N\underset{\rU(1)^N}{\times}G=\big\{(w,g)\in\bR^N\times G\,\big|\,e^{2\pi i w}=\rho(g)\big\}\,.
\end{equation}
It is an abelian Lie group of dimension $r$, which covers $G$ with fiber $\bZ^N$ through $(w,g)\mapsto g$. The coboundaries form $V_\sT^0=\delta_0(\fg)\simeq\fg$, a connected subgroup of dimension $r$, i.e.\ the identity component of $V_\sT$. Hence
\begin{equation}\label{eq:mirror_characters}
\widehat{G^!}\simeq\pi_0(V_\sT)\,,\qquad \rho^{!*}(n)=[(n,1)]\,.
\end{equation}

The second formula holds because the projection $\Cone(\rho^*)\to\bZ^N[1]$ pulls back $n\in\Hom(\bZ^N,\bR)$, a cocycle of the complex computing $\operatorname{Ext}^1(\bZ^N[1],\bZ)$, to $(n,1)$. Since $\delta_0$ is injective and $\delta_1$ is onto, the cohomology in degrees $0$ and $2$ vanishes, in agreement with the projective resolution.

The two computations are related explicitly by the isomorphism $\coker\left[\begin{smallmatrix}P^T\\R^T\end{smallmatrix}\right]\to\pi_0(V_\sT)$ which sends $[a,b]$ to the class of $\big(a-\tfrac1{2\pi}P^TY,\iota^{-1}(e^{-iY})\big)$, where $Y\in\bR^s$ satisfies $R^TY=2\pi b$. This pair lies in $V_\sT$, because $e^{-iY}\in\Ker\widehat R=\iota(G)$ and $\rho(\iota^{-1}(e^{-iY}))=e^{-iP^TY}$. Changing $Y$, or the representative of $[a,b]$, changes it by an element of $V_\sT^0$.

To see that this is indeed an isomorphism, take $(w,g)\in V_\sT$ and choose $Y\in\bR^s$ with $e^{-iY}=\iota(g)$. Then $b=R^TY/(2\pi)\in\bZ^k$ and $a=w+P^TY/(2\pi)\in\bZ^N$, and the class of $(a,b)$ maps to $[(w,g)]$. For injectivity, suppose its image is $\delta_0(X)$. Then $Y+\dd\iota(X)=2\pi c$ for some $c\in\bZ^s$. Using $P^T\dd\iota=\dd\rho$ and $R^T\dd\iota=0$ gives $(a,b)=(P^Tc,R^Tc)$, which is zero in the cokernel. Thus the free-resolution map and the fibered product construction give the same mirror character group and the same map $\rho^{!*}$.

Equation~\eqref{eq:mirror_characters} describes the mirror without any choice: the characters of $G^!$ are the components of the Lie group $V_\sT$, and $G^!$ is the Pontryagin dual of $\pi_0(V_\sT)$. We now explain its physical meaning.

\subsection{Line operators}
\label{app:line_moduli}

We use $V_\sT$ as a space of refined vortex line data which motivate the mirror construction. Likewise, we introduce $W_\sT$ for Wilson lines. They retain continuous choices and lifts of background couplings that may become invisible after passing to a protected sector or to equivalence under screening. The relation with supersymmetric vortex boundary conditions is supported by \cite{Kapustin:2012iw,Drukker:2012sr,Dimofte:2019zzj,Hosomichi_2022}, but we do not need a classification of all genuine line operators by these spaces. The construction of Section~\ref{app:mirror_constructions} and the algebraic identifications below are independent of this physical interpretation.

\paragraph{A lightning review of line operators.}
Half-BPS line operators of 3d $\mathcal N=4$ gauge theories come in two classes, which preserve different one-dimensional subalgebras and are exchanged by mirror symmetry \cite{Assel:2015oxa,Dimofte:2019zzj}. \emph{Wilson lines} are labeled by characters $\lambda\in\widehat G$. They can end on local operators built from the hypermultiplets if and only if $\lambda\in\rho^*(\bZ^N)$, and the classes in $\widehat G/\rho^*(\bZ^N)\simeq\widehat{\Ker(\rho)}$ are their charges under $\cE$ \cite{Gaiotto:2014kfa}.

\emph{Vortex lines} are disorder operators, defined by a connection which is singular along the line, with a prescribed holonomy around it \cite{Kapustin:2012iw,Drukker:2012sr,Assel:2015oxa,Dimofte:2019zzj}, in the spirit of \cite{Gukov:2006jk}. The connection is either the dynamical gauge field or a background field for a flavor symmetry. For a gauge vortex line with holonomy $g=\exp X\in G_0$, the gauge field near the line is $A\simeq\frac{X}{2\pi}\,\dd\theta$, with $\theta$ the angle around the line. The line is labeled by the real parameter $X\in\fg$, which also fixes how the hypermultiplets wind around it. Likewise, flavor vortex lines are labeled by a real parameter in $\mathfrak f$. For the vortex-loop prescriptions used in \cite{Kapustin:2012iw,Drukker:2012sr}, localization on $S^3$ reduces the insertion of an abelian gauge vortex loop to an FI-dependent factor, while flavor vortex loops act by imaginary mass shifts and are exchanged with Wilson loops under mirror symmetry. This statement depends on the boundary conditions defining the defect; see \cite[Appendix~A]{Hosomichi_2022}. In the twisted theory, \cite{Dimofte:2019zzj} describe abelian vortex lines by the allowed singularities $X_i\in z^{-k_i}\bC[\![z]\!]$ and $Y_i\in z^{k_i}\bC[\![z]\!]$ of the hypermultiplet scalars, with $k\in\bZ^N$. Variations of real parameters are exact for the twisted supercharge, and singular gauge transformations identify $k$ with $k+\rho_*(m)$, $m\in\Lambda_G$, which is called screening. For connected $G$ and injective $\rho$, the screening classes $[k] \in \bZ^N /\rho_*(\Lambda_G)$ label gauge Wilson lines of the mirror theory. Screenable gauge vortices instead
correspond to flavor Wilson lines, which are trivial in the local protected category when
background couplings are suppressed \cite{Dimofte:2019zzj}. A similar behavior can be observed in two dimensions, where a vortex defect is specified by a holonomy $\eta$ and by a boundary condition for each chiral multiplet, which fixes its allowed singular behaviour through an integer $\kappa_i\in\{\lfloor e_i\eta\rfloor,\lceil e_i\eta\rceil\}$, where $e_i$ is its charge \cite{Okuda:2015yea,Hosomichi:2017dbc}.

Finally, vortex lines with holonomy in $\Ker(\rho)$, which impose no singularity on the hypermultiplets, are the Gukov--Witten operators generating $\cE$ \cite{Heidenreich:2021xpr}.

\paragraph{Vortex lines.}
To motivate $V_\sT$, let us describe the data associated with a vortex line. First, choose the gauge holonomy $g\in G$ around a small circle linking the line. The hypermultiplets then see the phases $\rho(g)\in\rU(1)^N$. These phases determine their monodromy, but do not retain integer shifts of the exponents describing their behaviour near the line. Such shifts enter the boundary conditions in the examples discussed above. We therefore also retain a real lift $w_i$ of each phase, writing
\begin{equation}
e^{2\pi i w_i}=\rho_i(g) \,.
\end{equation}
For fixed $g$, the possible lifts differ by $\bZ^N$. The choice of lift records additional defect data, although it need not specify the full supersymmetric boundary condition.

Requiring the lifted phases to agree with the chosen gauge holonomy gives precisely the fibered product \eqref{eq:fibered_construction}. Thus $V_\sT$ records a gauge holonomy together with compatible real lifts of the matter monodromies, with no additional matter twist relative to that holonomy. Keeping both entries is important: $g$ retains information invisible to matter when $\Ker(\rho)$ is nontrivial, while $w$ retains the integer lift information invisible to the phases.

Combining these data gives the group law $(w,g)+(w',g')=(w+w',gg')$, suggesting their interpretation as labels that add under fusion. Passing to $\pi_0(V_\sT)$ further identifies data related by continuous gauge-generated deformations. This provides the physical motivation for the discrete labels entering our mirror construction, without requiring a complete classification of vortex boundary conditions.

Let us list some properties of $V_\sT$ which will be useful later.
\begin{itemize}
\item The integer windings $\bZ^N\subset V_\sT$, $n\mapsto(n,1)$, are pure flavor vortices. For connected $G$ and injective $\rho$, they are the lines of \cite{Dimofte:2019zzj} with $k=n$, up to an orientation convention. Moreover, $V_\sT/\bZ^N\simeq G$.
\item The identity component $V_\sT^0=\delta_0(\fg)$ records continuous gauge-vortex data. For the prescriptions just discussed, the corresponding loop insertions contribute only a background-dependent factor to the localized partition function \cite{Kapustin:2012iw,Drukker:2012sr}. The path $t\mapsto(t\rho_*(m),\exp(2\pi tm))$, $m\in\Lambda_G$, joins the trivial line to the pure flavor vortex $\rho_*(m)$: this is screening.
\item The covering $V_\sT\to G$, with fiber $\bZ^N$, gives the exact sequence
\begin{equation}\label{eq:pi0V_row}
0\to\coker\rho_*\to\pi_0(V_\sT)\to\pi_0(G)\to0\,,
\end{equation}
where $n$ is sent to the class of $(n,1)$. Thus $\pi_0(V_\sT)$ contains the flavor vortices up to screening, and maps onto the twist sectors of the discrete gauge group.
\item The class $[w]\in\mathfrak f$ of the windings, modulo those induced by $G_0$, is the flavor vorticity. It is constant on components, and lies in the cocharacter lattice $\Lambda_\cF=\{[w]\,|\,e^{2\pi iw}\in\rho(G)\}$ of the flavor torus. This gives the exact sequence
\begin{equation}\label{eq:pi0V_column}
0\to\Ker(\rho)\to\pi_0(V_\sT)\to\Lambda_\cF\to0\,,
\end{equation}
where $\eta$ is sent to the class of $(0,\eta)$. Indeed, if $[w]=0$, then $w=\frac1{2\pi}\dd\rho(X)$ for some $X\in\fg$, and $(w,g)$ lies in the component of $(0,g\exp(-X))$, with $g\exp(-X)\in\Ker(\rho)$; injectivity follows from that of $\dd\rho$. The kernel consists of components admitting a representative $(0,\eta)$ with $\eta\in\Ker(\rho)$, corresponding to the topological lines generating $\cE$. The relevant condition is $[w]=0$ in $\mathfrak f$: a nonzero lift $w$ may still satisfy this condition if it is induced by a continuous gauge transformation.
\item Two vortex lines which differ by a pure flavor vortex can be joined by a flavor monopole operator \cite{Dimofte:2019zzj}. Hence $V_\sT/\bZ^N=G$ labels vortex lines up to such junctions, and $\pi_0(G)$ gives their charges under $\cM$.
\end{itemize}
A useful two-dimensional analogy is provided by the vortex defects of \cite{Hosomichi:2017dbc}. For a $\rU(1)$ gauge theory with charges $e_i$, choose a vorticity $\eta$ and a normal or flipped boundary condition for each chiral multiplet. These choices determine integers $\kappa_i(\eta)=\lceil e_i\eta\rceil$ or $\lfloor e_i\eta\rfloor$, respectively. The associated data
\begin{equation}
g=e^{2\pi i\eta} \, , \qquad w_i=e_i\eta-\kappa_i(\eta)
\end{equation}
satisfy $e^{2\pi iw}=\rho(g)$ and therefore define a point of the same fibered product. Including the classical contribution, the mirror insertion is proportional to $\exp(\sum_i w_iY_i)$, up to a background-dependent normalization.

Between consecutive walls $e_i\eta\in\bZ$, the integers $\kappa_i$ are constant and varying $\eta$ moves the point continuously within one component. At a wall, the chosen normal or flipped prescription changes some $\kappa_i$, allowing the component and the defect to jump. The simultaneous shift $\eta\mapsto\eta+1$, $\kappa_i\mapsto\kappa_i+e_i$ leaves $(w,g)$ unchanged, consistently with the defect shift relation up to its known normalization factor. 
This example illustrates the role of integer lifts; it does not assert that every point of $V_\sT$ is realized by these particular boundary conditions.

\paragraph{Wilson lines.}
An ordinary gauge Wilson line is labeled by a character $\lambda\in\widehat G$. To motivate $W_\sT$, we supplement this charge by data describing its coupling to a flavor background.
Locally, the hypermultiplets couple to the connection $\dd\rho(A)+B$, where $A$ is the dynamical gauge field and $B$ is a background connection for $\rU(1)^N$. We retain a real lift $b\in\bR^N$ of the background holonomy along the line, so that $e^{ib}\in\rU(1)^N$ is its ordinary holonomy. With this additional choice, we can consider
\begin{equation}\label{eq:Wilson_product}
W_{\mu,\lambda}
=W_\lambda(A)\,\exp(i\mu\cdot b),
\qquad
\lambda\in\widehat G,\quad \mu\in\bR^N.
\end{equation}
The lift is essential for arbitrary real $\mu$: replacing $b$ by $b+2\pi n$, with $n\in\bZ^N$, multiplies this expression by $e^{2\pi i\mu\cdot n}$. Thus these are refined, background-dependent line data. An ordinary Wilson coupling to the $\rU(1)^N$ background, independent of the lift, instead requires $\mu\in\bZ^N$.

The decomposition of the matter connection into gauge and background parts is not canonical. A local change of splitting $(A,B)\longmapsto(A+c,B-\dd\rho(c))$ leaves $\dd\rho(A)+B$ unchanged. Requiring \eqref{eq:Wilson_product} to be invariant under this change gives $(\dd\rho)^*\mu=\dd\lambda$. This is a compatibility condition on the line data; it does not by itself assert invariance of the full theory, including its topological couplings, under a change of splitting.
The compatible pairs form the fibered product
\begin{equation}\label{eq:Wilson_moduli}
W_\sT
=\bR^N\underset{\fg^*}{\times}\widehat G
=\bigl\{(\mu,\lambda)\in\bR^N\times\widehat G
 \,\big|\,(\dd\rho)^*\mu=\dd\lambda\bigr\}.
\end{equation}
The character $\lambda$ remains independent data: its differential does not determine its values on disconnected components of $G$. For the trivial background with lift $b=0$, all pairs with the same $\lambda$ give the same gauge Wilson line.

For $\lambda=0$, the compatibility condition places $\mu$ in $\Ker((\dd\rho)^*)\simeq\mathfrak f^*$. The pairing \eqref{eq:line_pairing} below associates to such a background dressing and a vortex of flavor vorticity $[w]$ the phase $e^{2\pi i\langle\mu,[w]\rangle}$. Ordinary flavor characters form the lattice $\Ker(\rho^*)=\Hom(\Lambda_\cF,\bZ)$ and give trivial phases. Consequently, these phases depend on the class of $\mu$ in $\mathfrak f^*/\Ker(\rho^*)$, the torus dual to $\Lambda_\cF$.

The following properties parallel those of $V_\sT$:
\begin{itemize}
\item The integer map
$n\mapsto(n,\rho^*n)$ records the charges of hypermultiplet monomials. Such monomials provide junctions between the corresponding Wilson lines \cite{Dimofte:2019zzj}. At the level of refined data, quotienting by these shifts gives $W_\sT/\bZ^N$. Its component group is
$\widehat G/\rho^*(\bZ^N)\simeq\widehat{\Ker(\rho)}$, which records the charges under $\cE$.
\item The projection $(\mu,\lambda)\mapsto\lambda$ is onto and has connected affine fibers, so
$\pi_0(W_\sT)\simeq\widehat G$. Thus the components recover the ordinary gauge Wilson charges.
\item The identity component is $W_\sT^0=\Ker((\dd\rho)^*)\times\{0\} \simeq\mathfrak f^*$. Its elements change only the background dressing and reduce to the identity insertion when the background lift vanishes.
\end{itemize}

\paragraph{Mirror symmetry of line operators.} Mirror symmetry exchanges the vortex lines of $\sT$ with the Wilson lines of $\sT^!$, and vice versa \cite{Assel:2015oxa,Dimofte:2019zzj,Drukker:2012sr}. The two theories have $N$ hypermultiplets labeled by the same index, and the windings in one theory are exchanged with the charges in the other. We therefore expect isomorphisms
\begin{equation}\label{eq:mirror_exchange}
V_{\sT^!}\simeq W_\sT\,,\qquad W_{\sT^!}\simeq V_\sT\,,
\end{equation}
compatible with the projections to $\bR^N$ and with the inclusions of $\bZ^N$.

\paragraph{Pairings of line data.}
The two spaces carry natural bilinear pairings which encode the evaluation of charges on holonomies. Their restrictions to symmetry generators have the usual interpretation as symmetry-action phases. For general line data, we use them as algebraic pairings, without assuming that arbitrary half-BPS lines admit topological braiding.

The first is the evaluation pairing
\begin{equation}
\big((w,g),(\mu,\lambda)\big)_\sT
=\lambda(g)\in\rU(1).
\end{equation}
It is trivial on $\bZ^N\times W_\sT$ and on $V_\sT\times W_\sT^0$, and therefore descends to the
Pontryagin pairing $G\times\widehat G\longrightarrow\rU(1)$. Here and below, the integer subgroups are embedded by $n\mapsto(n,1)$ in $V_\sT$ and $n\mapsto(n,\rho^*n)$ in $W_\sT$.

The second pairing combines the real lifts with the gauge-holonomy contribution: 
\begin{equation}\label{eq:line_pairing}
\big\langle(w,g),(\mu,\lambda)\big\rangle_\sT =e^{2\pi i\,\mu\cdot w}\lambda(g)^{-1} \in\rU(1) \, .
\end{equation}
On the topological lines $(0,\eta)$, with $\eta\in\Ker(\rho)$, it gives $\lambda(\eta)^{-1}$, encoding the electric one-form symmetry charge of a Wilson line. On the Wilson lines $(0,\lambda)$, with $\lambda\in\widehat{\pi_0(G)}$, it gives $\lambda(g)^{-1}$, encoding the magnetic symmetry charge of a twist line.

This second pairing is trivial on $V_\sT^0\times W_\sT$ and $V_\sT\times\bZ^N$, so it descends to
\begin{equation}\label{eq:descended_pairing}
\pi_0(V_\sT)\times \bigl(W_\sT/\bZ^N\bigr) \longrightarrow\rU(1).
\end{equation}
This is the pairing used below to identify $W_\sT/\bZ^N$ with $G^!$.

The product of the two pairings is $e^{2\pi i\mu\cdot w}$, which depends only on the projections to $\bR^N$. We show in Section~\ref{app:mirror_definition} that mirror symmetry exchanges the two pairings.

\subsection{Properties of the mirror}
\label{app:mirror_definition}

Let us see how all of these structures behave under mirror symmetry. First, we use \eqref{eq:descended_pairing} to obtain another description of $G^!$. Then, after studying the structure of $G^!$, we show that the spaces of refined Wilson and vortex line data are exchanged under mirror symmetry. Finally, we show that this construction reduces to the usual ones when $G$ is connected or when $\rho$ is injective.

\paragraph{An expression for $G^!$.} 
The pairing \eqref{eq:descended_pairing} defines a homomorphism from $W_\sT/\bZ^N$ to $\widehat{\pi_0(V_\sT)}=G^!$.

\begin{proposition}\label{prop:mirror_group}
This homomorphism is an isomorphism:
\begin{equation}\label{eq:mirror_group}
G^!\simeq W_\sT/\bZ^N=\frac{\big\{(\mu,\lambda)\in\bR^N\times\widehat G\,\big|\,(\dd\rho)^*\mu=\dd\lambda\big\}}{\big\{(n,\rho^*n)\,\big|\,n\in\bZ^N\big\}}\,,\qquad \rho^![\mu,\lambda]=e^{2\pi i\mu}\,.
\end{equation}
\end{proposition}

\begin{proof}
Let $r_!:W_\sT/\bZ^N\to\rU(1)^N$ send $[\mu,\lambda]$ to $e^{2\pi i\mu}$. Its kernel consists of the classes with $\mu\in\bZ^N$, and subtracting $(\mu,\rho^*\mu)$, each of them has a unique representative $[0,\lambda']$ with $\lambda'\in\widehat{\pi_0(G)}$. Its image is $\{e^{2\pi i\mu}\,|\,(\dd\rho)^*\mu\in\Lambda_G^*\}=\Hom(\coker\rho_*,\rU(1))$, since every element of $\Lambda_G^*$ is the differential of a character of $G$. This gives an exact sequence
\begin{equation}\label{eq:mirror_group_sequence}
1\to\widehat{\pi_0(G)}\to W_\sT/\bZ^N\xrightarrow{\ r_!\ }\Hom\big(\coker\rho_*,\rU(1)\big)\to1\,,
\end{equation}
which the pairing maps to the Pontryagin dual of \eqref{eq:pi0V_row}. On $\widehat{\pi_0(G)}$, $[0,\lambda']$ is sent to the character $[(w,g)]\mapsto\lambda'(g)^{-1}$, which factors through $\pi_0(G)$. On the quotient, $[\mu,\lambda]$ is sent to the character $n\mapsto e^{2\pi i\mu\cdot n}$ of $\coker\rho_*$. Both maps are isomorphisms, so the five lemma gives $W_\sT/\bZ^N\simeq G^!$. Finally, $\rho^{!*}(e_i)=[(e_i,1)]$ takes the value $e^{2\pi i\mu_i}$ on $[\mu,\lambda]$, so $\rho^!=r_!$.
\end{proof}

Comparing with \eqref{eq:resolution_dual}, the isomorphism is $[x,y]\mapsto[x,p(Px+Ry)]$. Indeed, the character $p(c)$ has differential $(\dd\iota)^*c$, and $(\dd\iota)^*P=(\dd\rho)^*$, $(\dd\iota)^*R=0$, so $(x,p(Px+Ry))\in W_\sT$, and integer points are sent to $\bZ^N$. Conversely, $(\mu,\lambda)$ comes from $[\mu,y]$, where $c\in\bZ^s$ is a lift of $\lambda$ and $y$ is the unique solution of $c=P\mu+Ry$.

\paragraph{Structure of $G^!$.} The identity component $\Ker(\dd\rho)^*$ of $W_\sT$ meets $\bZ^N$ in $\Ker(\rho^*)$, a lattice of rank $N-r$. Hence $(G^!)_0=\Ker(\dd\rho)^*/\Ker(\rho^*)$ is a torus of dimension $N-r$, with Lie algebra $\fg^!=\Ker(\dd\rho)^*\simeq\mathfrak f^*$ and cocharacter lattice $\Lambda_{G^!}=\Ker(\rho^*)$. Moreover, $\pi_0(G^!)=\coker\rho^*\simeq\widehat{\Ker(\rho)}$, and by \eqref{eq:mirror_group_sequence}, $\Ker(\rho^!)\simeq\widehat{\pi_0(G)}$ and $\rho^!(G^!)=\Hom(\coker\rho_*,\rU(1))$. In particular, $G^!$ is a compact abelian Lie group and $\rho^!$ has a finite kernel.

\paragraph{Exchange of line operators and involutivity.} We can now prove the isomorphisms in \eqref{eq:mirror_exchange}. The first one holds by construction: $(w',[\mu,\lambda])\in V_{\sT^!}$ has $w'-\mu\in\bZ^N$, and is sent to $(w',\lambda+\rho^*(w'-\mu))\in W_\sT$. This sends the pure flavor vortices  $(n,1)$ in $V_{\sT^!}$ to the integer charges $(n,\rho^*n)$ of $W_{\sT}$.  

The second isomorphism in \eqref{eq:mirror_exchange} gives the involutivity of the construction. By \eqref{eq:mirror_characters}, a character $\chi$ of $G^!$ is a class $[(w,g)]\in\pi_0(V_\sT)$. We take $\fg^!=\Ker(\dd\rho)^*$ and $\exp(Y)=[\tfrac{Y}{2\pi},0]$, so that $\rho^!(\exp Y)=e^{iY}$ and $\dd\rho^!$ is the inclusion. Then $\chi(\exp Y)=e^{iY\cdot w}$, so $\dd \chi=[w]\in(\fg^!)^*=\mathfrak f$. The map $(\dd\rho^!)^*:\bR^N\to\mathfrak f$ is the projection, and the charge $\rho^{!*}(n)$ is $[(n,1)]$. Hence
\begin{equation}
W_{\sT^!}=\big\{(\mu',[(w,g)])\in\bR^N\times\pi_0(V_\sT)\,\big|\,[\mu']=[w]\in\mathfrak f\big\}\,,
\end{equation}
with $\bZ^N\subset W_{\sT^!}$ given by $n\mapsto(n,[(n,1)])$. Define $\Phi:W_{\sT^!}\to V_\sT$ by
\begin{equation}
\Phi\big(\mu',[(w,g)]\big)=\big(\mu',\exp(X)\,g\big)\,,\quad\text{where}\quad \dd\rho(X)=2\pi(\mu'-w)\,.
\end{equation}
Such an $X$ exists and is unique since $[\mu']=[w]$ and $\dd\rho$ is injective. Changing the representative $(w,g)$ to $(w+\tfrac1{2\pi}\dd\rho(Z),g\exp Z)$ replaces $X$ by $X-Z$, so $\Phi$ is well defined. It is a homomorphism, and it lands in $V_\sT$ because $\rho(\exp(X)g)=e^{2\pi i(\mu'-w)}e^{2\pi iw}=e^{2\pi i\mu'}$. Its inverse is $(w,g)\mapsto(w,[(w,g)])$, and $\Phi(n,[(n,1)])=(n,1)$. Hence $\Phi$ is an isomorphism $W_{\sT^!}\simeq V_\sT$, compatible with the projections to $\bR^N$ and with the inclusions of $\bZ^N$. Taking the quotient by $\bZ^N$,
\begin{equation}
G^{!!}=W_{\sT^!}/\bZ^N\simeq V_\sT/\bZ^N=G\,,\qquad \rho^{!!}=\rho\,.
\end{equation}
The mirror of $\sT^!$ is $\sT$.

The isomorphisms \eqref{eq:mirror_exchange} send $(\mu,\lambda)\in W_\sT$ to $(\mu,[\mu,\lambda])\in V_{\sT^!}$, and $(w,g)\in V_\sT$ to $(w,[(w,g)])\in W_{\sT^!}$. By Proposition~\ref{prop:mirror_group}, the character $[(w,g)]$ of $G^!$ takes the value $\langle(w,g),(\mu,\lambda)\rangle_\sT$ on $[\mu,\lambda]$. Hence
\begin{equation}
\begin{aligned}
\big((\mu,\lambda),(w,g)\big)_{\sT^!}&=\big\langle(w,g),(\mu,\lambda)\big\rangle_\sT\,,\\
\big\langle(\mu,\lambda),(w,g)\big\rangle_{\sT^!}&=\big((w,g),(\mu,\lambda)\big)_\sT=\lambda(g)\,,
\end{aligned}
\end{equation}
where the second identity follows from the first, since in both theories the product of the two pairings is $e^{2\pi i\mu\cdot w}$. Mirror symmetry exchanges the two pairings. In particular, the descent of $\langle\cdot,\cdot\rangle_{\sT^!}$ is the Pontryagin pairing $\widehat G\times G\to\rU(1)$, so the isomorphism $G^{!!}\simeq G$ above is the canonical isomorphism $G\simeq\widehat{\widehat G}$.

\paragraph{Reduction to the cokernel and kernel constructions.}
If $G$ is connected, then \eqref{eq:pi0V_row} or \eqref{eq:mirror_group_sequence} show that our construction reproduces the cokernel construction of Section~\ref{sec:mirror}: $G^!=\Hom(\coker\rho_*,\rU(1))$, and $\rho^!$ is injective.

If $\rho$ is injective,  $\rho^*:\bZ^N \to \widehat{G}$ is onto, so every class in \eqref{eq:mirror_group} has a representative $[\mu,0]$ with $(\dd\rho)^*\mu=0$, and $[\mu,0]=[\mu',0]$ if and only if $\mu-\mu'\in\Ker(\rho^*)$. Hence $G^!=\Ker(\dd\rho)^*/\Ker(\rho^*)$ is a torus. With $\exp(Y)=[\tfrac Y{2\pi},0]$, its cocharacter lattice is $\Ker(\rho^*)$, and $\rho^!(\exp Y)=e^{iY}$, so $\rho^!_*$ is the inclusion $\Ker(\rho^*)\subset\bZ^N$. This is the kernel construction \cite{deBoer:1996mp}.

Since $\Ker(\rho^!)\simeq\widehat{\pi_0(G)}$ and $\pi_0(G^!)\simeq\widehat{\Ker(\rho)}$, the construction exchanges the theories with connected gauge group and the theories with injective $\rho$, i.e.\ the theories without magnetic and without electric one-form symmetry. By involutivity, the cokernel and kernel constructions are inverse to each other on these theories. This can also be checked directly: for injective $\rho$, $G$ is the annihilator of $\Ker(\rho^*)$ in $\rU(1)^N$ by Pontryagin duality, i.e.\ the cokernel mirror of the torus with cocharacter lattice $\Ker(\rho^*)$. In particular, the construction agrees with the mirror symmetry of Section~\ref{sec:mirror} whenever one of the two one-form symmetries vanishes.

\subsection{Mirror symmetry and the Higgs and Coulomb branches}

\begin{proposition}\label{prop:branches}
Under the standing assumptions on $\sT=(G,\rho)$, set all masses and FI parameters to zero and take the IR Coulomb branch metrics of Section~\ref{sec:mirror}, with the constant gauge-kinetic term removed. There are isomorphisms of hyperkähler spaces
\begin{equation}
\cM_C(\sT)\simeq\cM_H(\sT^!), \qquad \cM_H(\sT)\simeq\cM_C(\sT^!),
\end{equation}
preserving these metrics and equivariant under the identifications $\cI(\sT)\simeq\cF(\sT^!)$ and $\cF(\sT)\simeq\cI(\sT^!)$.
\end{proposition}

\begin{proof}
Let $\sT_A=(G_0,\rho|_{G_0})$ and $\sT_B=(G/\Ker(\rho),\tilde\rho)$, where $\tilde\rho$ is induced by $\rho$.
\begin{enumerate}
\item $\cM_C(\sT)=\cM_C(\sT_A)$. The theory $\sT$ is $\sT_A$ with the finite group $\Gamma$ gauged, and $\Gamma$ acts on $\sT_A$ through its flavor symmetry $\cF(\sT_A)$. The flavor symmetry acts trivially on the Coulomb branch: the bare monopole operators are neutral, since the charges induced by the two fermions of each hypermultiplet cancel. The Coulomb branch and its metric only depend on $\pi_1(G)=\Lambda_G$ and on the charges of $\rho|_{G_0}$, and $\cI(\sT)=\cI(\sT_A)$.
\item $\cM_H(\sT)=\cM_H(\sT_B)$. The group $G$ acts on $\bH^N$ through $\rho(G)\simeq G/\Ker(\rho)$, with the same moment maps, so the hyperkähler quotients agree, and $\cF(\sT)=\cF(\sT_B)$.
\item $(\sT^!)_B$ is the cokernel mirror of $\sT_A$. Indeed, by \eqref{eq:mirror_group_sequence}, $(\sT^!)_B$ is the group
\begin{equation*}
\rho^!(G^!)=\Hom(\coker\rho_*,\rU(1))\subset\rU(1)^N
\end{equation*}
with its inclusion, and $\coker\rho_*$ only depends on $\Lambda_{G_0}=\Lambda_G$.
\item Section~\ref{sec:mirror} gives an equivariant isomorphism $\cM_C(\sT_A)\simeq\cM_H((\sT_A)^!)$. It assumes that there are no neutral hypermultiplets. The theory $\sT_A$ may have some, on which only $\Gamma$ acts. They do not contribute to $\cM_C(\sT_A)$, and they correspond to $\mathrm{SQED}_1$ factors of $(\sT_A)^!$, whose Higgs branch is a point\footnote{\label{ft:neutral_hypers} Conversely, the $i$-th hypermultiplet of $\sT^!$ has charge $\rho^{!*}(e_i)$, the class of $(e_i,1)$ in $\pi_0(V_\sT)$. It is neutral if and only if this class vanishes, i.e.\ if and only if $e_i\in\rho_*(\Lambda_G)$. Then a $\rU(1)$ subgroup of $G_0$ acts on the $i$-th hypermultiplet only, with charge $1$. Changing $\sigma$, one can make $\Gamma$ act trivially on this hypermultiplet, and $\sT$ is the product of $\mathrm{SQED}_1$ with another abelian theory. Its mirror contains a free hypermultiplet, as expected.}, so the isomorphism still holds. Hence
\begin{equation}
\cM_C(\sT)=\cM_C(\sT_A)\simeq\cM_H\big((\sT^!)_B\big)=\cM_H(\sT^!)\,.
\end{equation}
\item Applying this to $\sT^!$ and using involutivity, $\cM_C(\sT^!)\simeq\cM_H(\sT^{!!})=\cM_H(\sT)$.
\end{enumerate}
The identification $\cI(\sT_A)\simeq\cF((\sT_A)^!)$ used in Section~\ref{sec:mirror} is induced by the dual of $\rho_*$, as in the paragraph on generalized symmetries below, and the second one follows by involutivity.
\end{proof}

The reductions to $\sT_A$ and $\sT_B$ change the theory, and preserve only the indicated branch. For instance, gauging the one-form symmetry $\Ker(\rho)\simeq\bZ_k$ of $\rU(1)$ with one hypermultiplet of charge $k$ turns the Coulomb branch $\bC^2/\bZ_k$ into $\bC^2$. Together with the algebraic exchange of the refined line data, and the matching of the symmetry groups and their mixed anomaly described below, Proposition~\ref{prop:branches} supports the identification of $\sT^!$ as the mirror of $\sT$.

\paragraph{Generalized symmetries.} The flavor symmetry of $\sT^!$ is
\begin{equation}
\rU(1)^N/\rho^!(G^!)\simeq\Hom\big(\rho_*(\Lambda_G),\rU(1)\big)\simeq\Hom(\Lambda_G,\rU(1))=\cI\,,
\end{equation}
the topological symmetry of $\sT$. The topological symmetry of $\sT^!$ is $\Hom(\Lambda_{G^!},\rU(1))=\Hom(\Ker\rho^*,\rU(1))\simeq\cF$, since $\Ker(\rho^*)$ is the character group of $\cF$. The electric one-form symmetry of $\sT^!$ is $\Ker(\rho^!)\simeq\widehat{\pi_0(G)}=\cM$, and its magnetic one-form symmetry is $\widehat{\pi_0(G^!)}\simeq\Ker(\rho)=\cE$. The two columns of Table~\ref{tab:symmetries} are therefore exchanged. The mixed anomaly between the one-form symmetries of $\sT$ is given by the natural map $\Ker(\rho)\to\pi_0(G)$ \cite{Gaiotto:2014kfa,Hsin:2018vcg}. To compare with the mirror, we use the identifications
\begin{equation}
\begin{aligned}
\widehat{\pi_0(G)}\longrightarrow\Ker(\rho^!), \qquad \lambda'\longmapsto[0,\lambda'] \, ,\\
\pi_0(G^!)\simeq\coker\rho^* \longrightarrow\widehat{\Ker(\rho)}, \qquad [\lambda]\longmapsto\lambda|_{\Ker(\rho)} \, .
\end{aligned}
\end{equation}

Writing $a:\Ker(\rho)\to\pi_0(G)$ for the natural map, the mirror map $\Ker(\rho^!)\to\pi_0(G^!)$ then becomes the Pontryagin transpose of $a$, as required for the exchange of the two one-form symmetries and their mixed anomaly.

These identifications use the character labels themselves. The pairing \eqref{eq:line_pairing} instead gives the inverse evaluations $\lambda'(g)^{-1}$ and $\lambda(\eta)^{-1}$, for $\eta\in\Ker(\rho)$. Thus the identifications induced directly by that pairing differ by inversion on both sides; using them consistently gives the same transpose relation.

\section{The Coulomb branch as a complex Poisson variety}
\label{app:complex_structures}

In this appendix we fix a complex structure and describe $\cM_C$ as a complex Poisson variety. We give the monopole operators explicitly in terms of the coordinates $(\vec x^a,\psi_a)$ of Section~\ref{sec:mirror}, derive their product relations and Poisson brackets, and use them to determine which closed subvarieties $\pi^{-1}(X_S)$ are Poisson. The resulting calculation derives the leaf criterion of Section~\ref{sec:Hasse_diagram} directly from the Coulomb branch chiral ring. The results agree with the abelian case of \cite{Bullimore:2015lsa}.

Throughout, $\sT=(G,\rho)$ with $G$ a torus and $\Ker(\rho)$ finite. We omit neutral hypermultiplets, which do not affect the Coulomb branch. We use the IR metric, with its constant gauge-kinetic term removed, but initially allow mass parameters. For convenience, we absorb the factors of $2\pi$ into the moment-map coordinates.\footnote{Relative to the main text, $\vec x=\vec x_{\rm main}/(2\pi)$ and $\vec m^i=\vec m^i_{\rm main}/(2\pi)$, while $\psi=\psi_{\rm main}$ and $\Theta$ is the pullback of $\Theta_{\rm main}$. The metric matrix is $\Phi(\vec x;\vec m)=4\pi^2\Phi_{\rm main}(2\pi\vec x;2\pi\vec m)$, so the metric itself is unchanged and the photon periods remain $2\pi\Lambda_G^*$. A constant term $\overline\kappa$ in the main-text matrix becomes $K=4\pi^2\overline\kappa$ here.} We write
\begin{equation}\label{eq:appB_y}
\vec y^{\,i}=\tensor{Q}{^i_a}\vec x^a+\vec m^i\in\bR^3\,,\qquad r_i=\norm{\vec y^{\,i}}\,,\qquad Q^i(m)=\tensor{Q}{^i_a}m^a\quad(m\in\Lambda_G)\,,
\end{equation}
and $[q]_\pm=\max(\pm q,0)$, so that $q=[q]_+-[q]_-$ and $|q|=[q]_++[q]_-$. In these conventions,
\begin{equation}\label{eq:appB_metric_matrix}
\Phi_{ab}=\frac12\sum_i\frac{Q^i_aQ^i_b}{r_i}\,,\qquad \Theta_a=\dd\psi_a+\vec\Omega_{ab}\cdot\dd\vec x^b\,.
\end{equation}

\subsection{Complex structure and holomorphic coordinates}

\paragraph{Complex structure.} We use the complex structure $I_3$ that singles out the third component of the $\SU(2)_C$ triplets, and set
\begin{equation}\label{eq:appB_z}
z^a=x^a_1+ix^a_2\,,\qquad M_i=y^i_1+iy^i_2=\tensor{Q}{^i_a}z^a+m^i_\bC\,,\qquad \vartheta_a=\Phi_{ab}\,\dd x^b_3+i\,\Theta_a\,.
\end{equation}
The $z^a$ are the complex moment maps of the topological symmetry $\cI=G^\vee$, and the $M_i$ are the complex masses of the hypermultiplets at a point of $\cM_C$. With the conventions above, the metric \eqref{eq:Cb_metric} becomes
\begin{equation}\label{eq:appB_hermitian}
\dd s^2=\Phi_{ab}\,\dd z^a\,\dd\bar z^b+(\Phi^{-1})^{ab}\,\vartheta_a\,\bar\vartheta_b\,.
\end{equation}

The forms $\dd z^a$ and $\vartheta_a$ span the space of $(1,0)$-forms for $I_3$ and the metric is Hermitian. We show below that these forms are spanned by the differentials of holomorphic coordinates, so this almost complex structure is integrable \cite{hitchin_hyperkahler_1987,pedersen_hyper-kahler_1988}. In the mirror description of Section~\ref{sec:mirror}, it is the complex structure in which the hypermultiplet scalars $q_i,\tilde q_i$ are holomorphic (see \eqref{eq:appB_q}).

\paragraph{Gauge choice.} The dual photons $\psi_a$ are only defined once a gauge is chosen for the Dirac connections in $\vec\Omega$. We use
\begin{equation}\label{eq:appB_gauge}
\vec\omega_D(\vec y)\cdot\dd\vec y=\tfrac12(\cos\theta-1)\,\dd\chi\,,\qquad \vec\Omega_{ab}\cdot\dd\vec x^b=\sum_i\tensor{Q}{^i_a}\;\vec\omega_D(\vec y^{\,i})\cdot\dd\vec y^{\,i}\,,
\end{equation}
where $(r,\theta,\chi)$ are spherical coordinates of $\vec y$, so that
\begin{equation}\label{eq:appB_spherical_coords}
\begin{aligned}
y_1+iy_2&=r\sin\theta\,e^{i\chi} \,,\\
y_3&=r\cos\theta\,.
\end{aligned}
\end{equation}
This connection is smooth away from the half-line $\{y_1=y_2=0,\ y_3 \leq 0\}$, and $\dd(\vec\omega_D\cdot\dd\vec y)=-\frac12\sin\theta\,\dd\theta\wedge\dd\chi=\star\,\dd\frac1{2r}$, as required. Hence the angular coordinates $\psi$ are defined, modulo their periods, on the dense open set
\begin{equation}
U=\{M_i\neq0\ \text{ for all } i\}\subset\cM_C\,,
\end{equation}
the complement of the hypersurfaces $M_i=0$. The gauge $\frac12(\cos\theta+1)\dd\chi$ for the hypermultiplet $i$ would shift $\psi_a\to\psi_a-\tensor{Q}{^i_a}\chi_i$.

\paragraph{Abelianized coordinates.} For $m\in\Lambda_G$, define\footnote{The reader should not confuse the magnetic charge $m$ labeling monopole operators with the masses $\vec m^i, m^i_{\bC}$.} on $U$
\begin{equation}\label{eq:appB_u}
u^m=e^{im^a\psi_a}\prod_{i=1}^N\big(r_i+y^i_3\big)^{Q^i(m)/2}\,.
\end{equation}
It is single valued, because $\psi\simeq\psi+2\pi\Lambda_G^*$ and $m\in\Lambda_G$, and $r_i+y^i_3>0$ on $U$. It satisfies $u^mu^{m'}=u^{m+m'}$ and $u^0=1$. In a basis $(e_a)$ of $\Lambda_G$, set $u_a=u^{e_a}$, so that $u^m=\prod_au_a^{m^a}$.

To see that $u^m$ is holomorphic, consider first a single hypermultiplet, with $\vec y\in\bR^3$, $r=|\vec y|$ and $\mu=y_1+iy_2$. In spherical coordinates one checks
\begin{equation}\label{eq:appB_single}
\tfrac12\,\dd\log(r+y_3)-\frac{\dd y_3}{2r}-i\,\vec\omega_D\cdot\dd\vec y=\tfrac12\Big(1-\frac{y_3}{r}\Big)\frac{\dd\mu}{\mu}\,.
\end{equation}
Now take the logarithmic derivative of \eqref{eq:appB_u}, use $m^a\Phi_{ab}\dd x^b_3=\sum_iQ^i(m)\,\frac{\dd y^i_3}{2r_i}$ and $m^a\Theta_a=m^a\dd\psi_a+\sum_iQ^i(m)\,\vec\omega_D(\vec y^{\,i})\cdot\dd\vec y^{\,i}$, and apply \eqref{eq:appB_single} to each hypermultiplet. This gives
\begin{equation}\label{eq:appB_dlogu}
\dd\log u^m=m^a\,\vartheta_a+\sum_{i=1}^N\frac{Q^i(m)}2\Big(1-\frac{y^i_3}{r_i}\Big)\frac{\dd M_i}{M_i}\,.
\end{equation}
Since $\dd M_i=\tensor{Q}{^i_a}\dd z^a$, the right-hand side is a combination of the $(1,0)$-forms $\vartheta_a$ and $\dd z^a$, so $u^m$ is holomorphic on $U$. Conversely, \eqref{eq:appB_dlogu} shows that $\dd z^a$ and $\dd\log u_a$ span the same space as $\dd z^a$ and $\vartheta_a$. Hence $(z^a,u_a)$ are holomorphic coordinates on $U$, which proves integrability.

\paragraph{Holomorphic symplectic form.} The holomorphic symplectic form of $I_3$ is, up to an overall constant that we fix below,
\begin{equation}\label{eq:appB_Omega}
\Omega_\bC=\sum_a\vartheta_a\wedge\dd z^a=\sum_a\dd\log u_a\wedge\dd z^a\,.
\end{equation}
The second equality follows from \eqref{eq:appB_dlogu}: the extra terms give $\sum_i\frac12(1-\frac{y^i_3}{r_i})\frac{\dd M_i\wedge\dd M_i}{M_i}=0$. Thus $(z^a,\log u_a)$ are Darboux coordinates on $U$. We normalize the Poisson bracket by
\begin{equation}\label{eq:appB_darboux}
\{z^a,z^b\}=0\,,\qquad\{z^a,u^m\}=m^a\,u^m\,,\qquad\{u^m,u^{m'}\}=0\,.
\end{equation}
Thus $\{z^a,\cdot\}$ generates the action of the complexified topological torus $G^\vee_{\bC}$. With our angular conventions, its compact generator acts on holomorphic functions as $\partial_{\psi_a}=i\{z^a,\cdot\}$.

\paragraph{Mirror description.} Under the isometry of Section~\ref{sec:mirror}, $\cM_C$ is the hyperk\"ahler quotient of $\bH^N$, with coordinates $(q_i,\tilde q_i)$, by $G^!$, at the FI parameters corresponding to the masses. The angles of Section~\ref{sec:mirror} are $\varphi_i=\arg q_i$, i.e.
\begin{equation}\label{eq:appB_q}
q_i=\big(r_i+y^i_3\big)^{1/2}e^{i\varphi_i}\,,\qquad \tilde q_i=\big(r_i-y^i_3\big)^{1/2}e^{i(\chi_i-\varphi_i)}\,,\qquad \psi_a=\tensor{Q}{^i_a}\varphi_i\,.
\end{equation}
These satisfy $q_i\tilde q_i=M_i$ and $\frac12(|q_i|^2-|\tilde q_i|^2)=y^i_3$, and the flat metric is
\begin{equation}
|\dd q_i|^2+|\dd\tilde q_i|^2=\frac1{2r_i}\,\dd\vec y^{\,i}\cdot\dd\vec y^{\,i}+2r_i\big(\dd\varphi_i+\vec\omega_D(\vec y^{\,i})\cdot\dd\vec y^{\,i}\big)^2
\end{equation}
in the gauge \eqref{eq:appB_gauge}. The abelianized coordinates are then the Laurent monomials
\begin{equation}
u^m=\prod_iq_i^{\,Q^i(m)}\,,
\end{equation}
which are $G^!$-invariant because $\rho^!$ is dual to $\bZ^N\to\coker\rho_*$ and $Q(m)\in\Im\rho_*$. Moreover, $\sum_i\dd q_i\wedge\dd\tilde q_i=\sum_i\dd\log q_i\wedge\dd M_i=\sum_a\dd\log u_a\wedge\dd z^a$. So \eqref{eq:appB_Omega} is the reduction of the flat holomorphic symplectic form, and \eqref{eq:appB_darboux} corresponds to $\{\tilde q_i,q_j\}=\delta_{ij}$.

\paragraph{Semiclassical interpretation.} At finite gauge coupling, adding a constant matrix $K_{ab}$ to $\Phi_{ab}$ replaces the holomorphic coordinate $u^m$ by
\begin{equation}
u_K^m=e^{m^aK_{ab}x_3^b}\,u^m\,.
\end{equation}
Its exponential factor $e^{m^aK_{ab}x_3^b+im^a\psi_a}$ is the semiclassical monopole coordinate, while the factors involving $r_i+y^i_3$ incorporate the one-loop correction. We return to $K=0$ below. The abelianized coordinates may fail to extend regularly across components of the complex discriminant $M_i=0$. This is distinct from the physical massless locus, which requires the full triplet $\vec y^{\,i}$ to vanish, or equivalently $r_i=0$. The dressed monopoles below extend to global regular functions.

\subsection{Monopole operators}

For $m\in\Lambda_G$, define the dressed monopole operator
\begin{equation}\label{eq:appB_vA}
v_m=u^m\prod_{i=1}^NM_i^{[Q^i(m)]_-}\,.
\end{equation}
Explicitly, in terms of the moment map coordinates $\vec x^a$ and the dual photons $\psi_a$ (in the gauge \eqref{eq:appB_gauge}),
\begin{equation}\label{eq:appB_vA_explicit}
v_m=e^{im^a\psi_a}\prod_{i\,:\,Q^i(m)>0}\big(r_i+y^i_3\big)^{\frac{Q^i(m)}2}\prod_{i\,:\,Q^i(m)<0}\Big(\big(r_i-y^i_3\big)^{\frac12}e^{i\chi_i}\Big)^{|Q^i(m)|}\,,
\end{equation}
where $\vec y^{\,i}=\tensor{Q}{^i_a}\vec x^a+\vec m^i$, $r_i=|\vec y^{\,i}|$ and $\chi_i=\arg M_i$.

In the mirror variables \eqref{eq:appB_q},
\begin{equation}\label{eq:appB_vA_mirror}
v_m=\prod_{i=1}^Nq_i^{\,[Q^i(m)]_+}\,\tilde q_i^{\,[Q^i(m)]_-}\,.
\end{equation}
These are the $G^!$-invariant monomials of lowest degree with magnetic charge $m$.

The main properties of $v_m$ are the following.
\begin{itemize}
\item \emph{Charge.} Under the topological symmetry $\psi\to\psi+c$, $v_m\to e^{im^ac_a}v_m$: $v_m$ has magnetic charge $m$.
\item \emph{Regularity.} $v_m$ is holomorphic on $U$, and its modulus
\begin{equation}
|v_m|=\prod_{Q^i(m)>0}\big(r_i+y^i_3\big)^{\frac{Q^i(m)}2}\prod_{Q^i(m)<0}\big(r_i-y^i_3\big)^{\frac{|Q^i(m)|}2}
\end{equation}
is continuous and locally bounded on $\cM_C$. Normality therefore gives a holomorphic extension across the complement of $U$. Its regularity is also manifest in the invariant polynomial \eqref{eq:appB_vA_mirror}. In \eqref{eq:appB_vA_explicit}, the phases combine with the transition functions of the dual photons to remove the apparent Dirac-string singularities. The corresponding extension need not exist for the undressed coordinate $u^m$.
\item \emph{Scaling and R-charge.} At zero masses, under $\vec x\to\lambda\vec x$ (with $\psi$ fixed), $z^a$ has weight $1$ and $v_m$ has weight
\begin{equation}\label{eq:appB_Delta}
\Delta(m)=\sum_i\Big(\frac{Q^i(m)}2+[Q^i(m)]_-\Big)=\frac12\sum_i|Q^i(m)|\,,
\end{equation}
the R-charge of the monopole operator of charge $m$ \cite{Borokhov:2002cg,Gaiotto:2008ak}. In the normalization of Section~\ref{sec:minimal_leaf}, where linear functions on $\bC^{2N}$ have degree $1$, $v_m$ has degree $2\Delta(m)$.
\item \emph{Generators.} At zero real masses, the affine coordinate ring $\bC[\cM_C]$ of algebraic regular functions is generated by the $z^a$ and the $v_m$, $m\in\Lambda_G$. In the mirror description, $\bC[\cM_C]=(\bC[q,\tilde q]/J_{\rm mm})^{G^!_\bC}$, where $J_{\rm mm}$ imposes the complex moment-map equations at the chosen level. Reductivity allows us to take invariant representatives. A monomial $\prod q_i^{\alpha_i}\tilde q_i^{\beta_i}$ is invariant iff $\alpha-\beta=Q(m)$ for some (unique) $m\in\Lambda_G$, in which case it equals $v_m\prod_i(q_i\tilde q_i)^{\min(\alpha_i,\beta_i)}=v_m\prod_iM_i^{\min(\alpha_i,\beta_i)}$. The distinct magnetic charges give the direct-sum decomposition
\begin{equation}\label{eq:appB_charge_decomposition}
\bC[\cM_C]=\bigoplus_{m\in\Lambda_G}v_m\,\bC[z]\,.
\end{equation}
There are no polynomial relations within a summand, as can be checked on $U$, where the $u_a$ are invertible coordinates. For nonzero real masses the same functions describe the affinization; we set the real masses to zero when discussing the affine variety below.
\end{itemize}

\subsection{The Poisson algebra structure}

\paragraph{Product relations.}

Since $u^mu^{m'}=u^{m+m'}$, \eqref{eq:appB_vA} gives
\begin{equation}
\frac{v_m\,v_{m'}}{v_{m+m'}}=\prod_iM_i^{[Q^i(m)]_-+[Q^i(m')]_--[Q^i(m+m')]_-}\,.
\end{equation}
Using $[q]_-=\frac12(|q|-q)$ and the linearity of $Q^i$, the exponent is
\begin{equation}
d_i(m,m')=\tfrac12\big(|Q^i(m)|+|Q^i(m')|-|Q^i(m+m')|\big)\,,
\end{equation}
which equals $\min(|Q^i(m)|,|Q^i(m')|)$ if $Q^i(m)\,Q^i(m')<0$ and vanishes otherwise. Hence
\begin{equation}\label{eq:appB_product}
v_m\,v_{m'}=v_{m+m'}\prod_{i=1}^N M_i^{\,d_i(m,m')}\,,\qquad M_i=\tensor{Q}{^i_a}z^a+m^i_\bC\,,
\end{equation}
which is the abelian chiral ring relation of \cite{Bullimore:2015lsa}. A hypermultiplet contributes a factor of its complex mass whenever the two fluxes have opposite charges under it. At zero masses, the total weights match: $\Delta(m)+\Delta(m')=\Delta(m+m')+\sum_id_i(m,m')$. In particular,
\begin{equation}\label{eq:appB_PA}
v_m\,v_{-m}=P_m(z):=\prod_iM_i^{\,|Q^i(m)|}\,.
\end{equation}
\emph{Example.} For $G=\rU(1)$ with charges $Q^i\in\bZ$, set $v_\pm=v_{\pm1}$. Then $v_+v_-=\prod_i(Q^i z+m^i_\bC)^{|q_i|}$. At zero masses this is $z^k$ with $k=\sum_i|Q^i|$, up to a constant that can be absorbed in $v_\pm$: the surface $\bC^2/\bZ_k$. For generic complex masses, the roots $z=-m^i_\bC/Q^i$ are distinct, and the surface has an $A_{|Q^i|-1}$ singularity at each root with $|Q^i|>1$; a simple root is smooth. This agrees with Section~\ref{sec:mirror}.

\paragraph{Poisson brackets.}

Write $v_m=u^mg_m(z)$ with $g_m=\prod_iM_i^{[Q^i(m)]_-}$, and $\partial_{m'}={m'}^a\partial/\partial z^a$, so that $\partial_{m'}M_i=Q^i(m')$. By \eqref{eq:appB_darboux} and the Leibniz rule, $\{g_m,u^{m'}\}=(\partial_{m'}g_m)\,u^{m'}$. Therefore
\begin{equation}
\begin{split}
\{v_m,v_{m'}\}&=u^{m+m'}\big(g_{m'}\,\partial_{m'}g_m-g_m\,\partial_mg_{m'}\big)\\
&=v_mv_{m'}\sum_i\frac{[Q^i(m)]_-\,Q^i(m')-[Q^i(m')]_-\,Q^i(m)}{M_i}\,.
\end{split}
\end{equation}
The numerator equals $\epsilon_i(m,m')=\frac12\big(|Q^i(m)|\,Q^i(m')-Q^i(m)\,|Q^i(m')|\big)$, which vanishes unless $Q^i(m)\,Q^i(m')<0$, i.e.\ unless $d_i(m,m')\geq1$. Using \eqref{eq:appB_product}, the Poisson brackets of the chiral ring are
\begin{gather}
\{z^a,z^b\}=0\,,\qquad\{z^a,v_m\}=m^a\,v_m\,,\nonumber\\
\{v_m,v_{m'}\}=v_{m+m'}\sum_{\substack{i\\\epsilon_i(m,m')\ne0}}\epsilon_i(m,m')\,M_i^{\,d_i(m,m')-1}\prod_{j\neq i}M_j^{\,d_j(m,m')}\,,\label{eq:appB_brackets}
\end{gather}
where terms with zero coefficient are omitted, so every displayed exponent is nonnegative. These brackets are therefore polynomial on the whole affine Coulomb branch. In particular,
\begin{equation}\label{eq:appB_bracket_AmA}
\{v_m,v_{-m}\}=-\sum_{i:\,Q^i(m)\ne0}Q^i(m)\,|Q^i(m)|\,M_i^{\,|Q^i(m)|-1}\prod_{j\neq i}M_j^{\,|Q^j(m)|}=-\partial_mP_m\,.
\end{equation}
At zero masses the bracket lowers the weight \eqref{eq:appB_Delta} by one, since $d_i\geq1$ when $\epsilon_i\neq0$. This is the statement used in Section~\ref{sec:minimal_leaf} that the Poisson bracket has degree $-2$. For $\mathrm{SQED}_1$ ($G=\rU(1)$, one hypermultiplet of charge $1$), $v_+=q$, $v_-=\tilde q$ and $z=q\tilde q$, with $\{v_+,v_-\}=-1$: a free twisted hypermultiplet.

\subsection{Poisson subvarieties and symplectic leaves}

We now set all masses to zero. Let $S$ be a flat, and recall that $\Lambda_{G_S}=\Ker Q_S\subset\Lambda_G$. Write $R=\bC[\cM_C]$ and consider the ideal
\begin{equation}\label{eq:appB_flat_ideal}
I_S=\big\langle M_i\ (i\in S)\,,\ v_m\ (m\notin\Lambda_{G_S})\big\rangle\subset R\,.
\end{equation}
We first identify its zero set and coordinate ring, and then ask when it is a Poisson ideal.

\paragraph{The subvariety associated with a flat.} On $\pi^{-1}(X_S)$, the triplets $\vec y^{\,i}$ vanish for $i\in S$. If $m\notin\Lambda_{G_S}$, some $i\in S$ has $Q^i(m)\ne0$, so the corresponding factor in the modulus of \eqref{eq:appB_vA_explicit} vanishes. Hence all generators of $I_S$ vanish on $\pi^{-1}(X_S)$.

Conversely, suppose that $M_i(p)=0$ for every $i\in S$, but $p\notin\pi^{-1}(X_S)$. Then $Q^i(x_3(p))\ne0$ for some $i\in S$. Let $T$ be the flat of hypermultiplets whose full triplets vanish at $p$, and let $J$ consist of the indices $j\notin T$ for which $M_j(p)=0$. The vector $x_3(p)$ belongs to the nonempty open cone
\begin{equation}
\big\{X\in\fg_T\,\big|\,\operatorname{sign}Q^j(X)=\operatorname{sign}y^j_3(p)\text{ for every }j\in J\big\}\,.
\end{equation}
Since $\fg_T$ is rational and the cone is invariant under positive rescaling, it contains a lattice point $m\in\Lambda_{G_T}$. Formula~\eqref{eq:appB_vA_explicit} then gives $v_m(p)\ne0$: charges on $T$ vanish, and for $j\in J$ the chosen sign selects the nonzero factor $r_j\pm y^j_3$. Moreover $m\notin\Lambda_{G_S}$ because the index $i$ above belongs to $J$. Thus $p$ is not in the zero set of $I_S$, proving
\begin{equation}
V(I_S)=\pi^{-1}(X_S)\,.
\end{equation}

The coordinate ring is that of the parallel theory $\sT_S^\parallel$. Indeed, restrict polynomials in $z$ to $(\fg_S)_\bC$, and define
\begin{equation}\label{eq:appB_restriction}
\mathrm{res}_S(v_m)=\begin{cases}
v_m^\parallel\,,&m\in\Lambda_{G_S}\,,\\
0\,,&m\notin\Lambda_{G_S}\,.
\end{cases}
\end{equation}
For surviving charges, the factors with $i\in S$ are absent from \eqref{eq:appB_vA_explicit}, and this is precisely the monopole of the parallel theory. The product relations show that $\mathrm{res}_S$ is a homomorphism of commutative rings. The only potentially problematic case is the product of two killed monopoles whose total charge lies in $\Lambda_{G_S}$. Then $Q^i(m')=-Q^i(m)\ne0$ for some $i\in S$, and their product contains a positive power of $M_i$, which vanishes under restriction.

The surviving product relations are exactly those of the parallel theory. Using \eqref{eq:appB_charge_decomposition}, we obtain
\begin{equation}\label{eq:appB_parallel_ring}
R/I_S\simeq\bigoplus_{m\in\Lambda_{G_S}}v_m^\parallel\,\bC[(\fg_S)_\bC]=\bC[\cM_C(\sT_S^\parallel)]\,.
\end{equation}
The last ring is a domain, so $I_S$ is prime. In particular, $I_S$ is the full ideal of $\pi^{-1}(X_S)$, and
\begin{equation}\label{eq:appB_parallel_variety}
\pi^{-1}(X_S)\simeq\cM_C(\sT_S^\parallel)
\end{equation}
as affine varieties for every flat $S$.

\paragraph{When restriction is Poisson.} Recall that
\begin{equation}
B_S=\big\{i\in S\,\big|\,e_{(i)}\in Q_S(\Lambda_G)\big\}\,.
\end{equation}
We claim that $I_S$ is Poisson precisely when $B_S=\emptyset$. To check this, it suffices to bracket its generators with $z^a$ and $v_{m'}$. The brackets with $z^a$ preserve $I_S$, and
\begin{equation}
\{M_i,v_{m'}\}=Q^i(m')\,v_{m'}\in I_S\qquad(i\in S)\,,
\end{equation}
since either $m'\notin\Lambda_{G_S}$ or $Q^i(m')=0$.

Now take $m\notin\Lambda_{G_S}$. If $m+m'\notin\Lambda_{G_S}$, every term of \eqref{eq:appB_brackets} is a multiple of $v_{m+m'}\in I_S$. Otherwise, for $k\in S$ we have $Q^k(m')=-Q^k(m)$ and $d_k(m,m')=|Q^k(m)|$. A nonzero term indexed by $i\notin S$ still contains a positive power of some $M_k$ with $k\in S$. A term indexed by $i\in S$ can survive modulo $I_S$ only if
\begin{equation}
|Q^k(m)|=\delta_{ik}\qquad(k\in S)\,,
\end{equation}
or equivalently $Q_S(m)=\pm e_{(i)}$. Such a charge exists only when $i\in B_S$. Thus $B_S=\emptyset$ implies that $I_S$ is Poisson.

Conversely, if $i\in B_S$, choose $m$ with $Q_S(m)=e_{(i)}$. Both $v_m$ and $v_{-m}$ lie in $I_S$, but \eqref{eq:appB_bracket_AmA} gives
\begin{equation}\label{eq:appB_poisson_obstruction}
\{v_m,v_{-m}\}\equiv-\prod_{j\notin S}M_j^{\,|Q^j(m)|}\pmod{I_S}\,.
\end{equation}
Because $S$ is a flat, each $M_j$ with $j\notin S$ restricts to a nonzero linear function on $(\fg_S)_\bC$. The displayed product is therefore nonzero in \eqref{eq:appB_parallel_ring}. This proves
\begin{equation}\label{eq:appB_poisson_criterion}
\pi^{-1}(X_S)\text{ is a Poisson subvariety}\quad\Longleftrightarrow\quad B_S=\emptyset\,.
\end{equation}

When $B_S=\emptyset$, the surviving brackets in \eqref{eq:appB_brackets} are those of the parallel theory, so \eqref{eq:appB_parallel_variety} is an isomorphism of Poisson varieties. When $B_S\ne\emptyset$, the parallel theory still supplies an intrinsic Poisson structure, but restriction from the ambient Coulomb branch is not Poisson. For example, restriction to the origin of $\mathrm{SQED}_1$ kills $v_+$ and $v_-$, whereas $\{v_+,v_-\}=-1$.

\paragraph{Relation to the symplectic leaves.} For $S=E$, the criterion says that the origin is a zero-dimensional symplectic leaf precisely when $B(\sT)=\emptyset$. The obstruction is a pair of monopoles with $Q(m)=e_{(i)}$, R-charge $\Delta(m)=\tfrac12$ and $\{v_m,v_{-m}\}=-1$, describing a free twisted hypermultiplet. Since $Q$ is injective on the cocharacter lattice, every nonzero magnetic charge has $\Delta(m)\ge\tfrac12$, with equality exactly for these unit charge vectors and their negatives. This recovers the abelian good/ugly criterion of \cite{Gaiotto:2008ak}.

More generally, for a flat $F$ with $B_F=\emptyset$, the irreducible subvariety $\pi^{-1}(X_F)$ is Poisson and its regular locus is symplectic. Hamiltonian flows preserve this Poisson subvariety and its singular locus. Surjectivity of the Poisson restriction map implies that the ambient Hamiltonian vector fields span its tangent space at every regular point. Its connected regular locus is therefore a single ambient symplectic leaf.
 As identified in Section~\ref{sec:Hasse_diagram}, this is
\begin{equation}
\cL_F=\bigcup_{\operatorname{c}(S)=F}\pi^{-1}(X_S^\circ)\,,\qquad \overline{\cL_F}=\pi^{-1}(X_F)\simeq\cM_C(\sT_F^\parallel)\,.
\end{equation}
The calculation above supplies the coordinate-ring and Poisson justification for that identification. Since the criterion $B_F=\emptyset$ depends only on the integral charges, the resulting leaf decomposition is independent of the chosen complex structure.

\bibliographystyle{JHEP}
\bibliography{bibliography}
\end{document}